\documentclass[11pt,letterpaper]{article}
\usepackage[margin=1in,footskip=30pt]{geometry}
\usepackage[T1]{fontenc}
\usepackage[utf8]{inputenc}
\usepackage[english]{babel}
\usepackage{amsmath,amsthm,mathtools}
\usepackage{newtxtext,newtxmath}
\usepackage{bm}
\usepackage{microtype}
\usepackage{booktabs,tabularx,array,enumitem,graphicx,placeins,setspace}
\usepackage{tikz}
\usetikzlibrary{arrows.meta,backgrounds,calc,fit,positioning}
\usepackage{listings}
\usepackage{caption}
\usepackage[numbers,sort&compress]{natbib}
\usepackage{xurl}
\usepackage[unicode,hidelinks,bookmarksnumbered,bookmarksdepth=3,hypertexnames=false]{hyperref}
\usepackage{bookmark}
\newcommand{\ind}{\mathbf{1}}
\newcommand{\runinhead}[1]{\par\smallskip\noindent\textit{#1}\enspace}
\newtheorem{theorem}{Theorem}[section]

\allowdisplaybreaks[2]
\hypersetup{pdftitle={A Flexible Multiple Imputation Approach to Reduce Assessment Schedule Bias in Clinical Trial and Real-World Progression-Free Survival Data},
  pdfauthor={Se Yoon Lee, Jieying Jiang, Yulei He, Weili He, Dai Feng},
  pdfkeywords={external controls; disease assessment schedules; progression-free survival; interval censoring; multiple imputation; Bayesian inference}}
\renewenvironment{abstract}{\begin{center}\small\bfseries Abstract\end{center}\small\begin{list}{}{\setlength{\leftmargin}{19pt}\setlength{\rightmargin}{19pt}}\item[]}{\end{list}}

\begin{document}
\pdfbookmark[1]{Title and abstract}{front}
\begingroup
\renewcommand{\thefootnote}{\fnsymbol{footnote}}
\begin{center}
{\fontsize{20}{23}\selectfont\bfseries
A Flexible Multiple Imputation Approach to Reduce\\
Assessment Schedule Bias in Clinical Trial and\\
Real-World Progression-Free Survival Data\footnote{This work received the second-place award in the Biopharmaceutical Section Poster Awards competition at the 2026 Joint Statistical Meetings in Boston, USA.}\par}
\vspace{14pt}
{\large Se Yoon Lee\quad Jieying Jiang\quad Yulei He\quad Weili He\quad Dai Feng\par}
\vspace{6pt}
{\normalsize Data and Statistical Sciences, AbbVie Inc., North Chicago, IL, U.S.A.\par}
\end{center}
\endgroup
\setcounter{footnote}{0}
\begin{abstract}
\noindent The use of external control data from real-world sources or historical trials is increasing for comparisons with clinical trial data. A key challenge in this setting is the absence of randomization and the resulting systematic differences across data sources. While existing work has primarily focused on balancing baseline covariates, comparability of time-to-event (TTE) endpoints---such as progression-free survival (PFS)---may require additional attention due to inconsistencies in disease assessment schedules (DAS). Such mismatches can introduce bias into comparative analyses. A further challenge is prespecifying a hazard model in the protocol when the underlying hazard shape remains uncertain, highlighting the need for flexible models that can accommodate diverse event-time distributions. We propose a flexible multiple imputation framework to harmonize DAS-based TTE data using a piecewise exponential model that allows hazards to vary across time intervals. Fully Bayesian multiple imputation also propagates uncertainty in the component-model parameters without relying on a Gaussian approximation to their posterior distribution. We further extend the framework by incorporating baseline covariates into the imputation models and combining endpoint harmonization with propensity-score weighting to mitigate confounding bias from measured baseline covariates. Simulations evaluate the restricted mean survival time difference, the hazard ratio, the landmark probability difference, and, in settings with baseline covariates, the marginal hazard ratio in the treated population. Compared with unadjusted analyses, our framework reduced schedule-related bias in the evaluated settings. Two case studies highlight endpoint harmonization as an essential step for comparing PFS between clinical trial and real-world cohorts assessed under different DAS.
\end{abstract}

\section{Introduction}\label{sec:Introduction}

\subsection{An emerging trend in oncology clinical trials and real-world studies:\texorpdfstring{\newline}{} externally controlled comparisons}
\label{sec:An emerging trend}

Randomized controlled trials (RCTs) remain the cornerstone of evidence generation for oncology therapeutics because randomization provides strong protection against confounding and supports high internal validity under carefully controlled conditions. However, RCTs are often expensive, time-consuming, and operationally demanding. Oncology trials typically require long follow-up periods, intensive monitoring, and complex logistical coordination, which can impose substantial burdens on sponsors, investigators, and patients.

In response to these limitations, there has been growing interest in the use of real-world data (RWD) and real-world evidence (RWE) in oncology. RWD are routinely collected health-related data derived from a variety of sources, including electronic health records, medical claims, billing databases, disease registries, and patient-generated data. Analyses of RWD can generate RWE, namely clinical evidence regarding the use, safety, and effectiveness of medical products under real-world conditions. RWE has the potential to accelerate evidence generation, reduce trial costs and patient burden, and provide insights into patient populations that are underrepresented in conventional clinical trials \citep{RWD2020EMEAGuidance,registrybasedstudies2017EMEAGuidance,FDA2023RWD,FDARWD2021}.

One emerging application of RWD in oncology is the use of externally controlled comparisons, in which a trial cohort from an RCT or a single-arm trial is compared with an external control cohort assembled from RWD sources or previously completed clinical trials \citep{ECT2023FDAGuidance}. Such comparisons are increasingly considered when concurrent randomized control enrollment is infeasible, ethically challenging, or operationally inefficient, particularly in rare diseases, molecularly defined oncology subgroups, or settings with substantial unmet medical need.

The construction of synthetic control arms \citep{mishra2022external,yap2022application} is particularly promising in this context. The glossary in the white paper by Friends of Cancer Research \citep{friends2019characterizing} provides a formal definition. Broadly speaking, the goal is to use statistical methods, such as propensity score methods, multiple imputation (MI), and related approaches, to make trial-treated patients and patients in the external control group as comparable as possible, thereby enabling fair comparisons. Synthetic control arms can augment or partially replace randomized control arms in hybrid designs, support comparative-effectiveness evaluations such as label expansions and health technology assessment (HTA) submissions, and provide benchmarks for ongoing RCTs when concurrent enrollment is infeasible \citep{mishra2022external,thorlund2020synthetic,popat2022addressing}.

\subsection{Unique challenges in externally controlled comparisons of real-world and clinical-trial progression-free survival data}
\label{sec:unique-challenges-externally-controlled-comparisons}
\runinhead{\textbf{Detection bias.}} Although the use of external control-arm data can reduce costs and improve efficiency by lessening reliance on randomized control arms, it also introduces important inferential challenges due to the lack of randomization and potential inconsistencies across data sources \citep{he2023real}. Sponsors therefore need to address several potential sources of bias \citep{ECT2023FDAGuidance}. Table~1 of the Friends of Cancer Research white paper \citep{friends2019characterizing} highlights several important forms of bias, including confounding bias, selection bias, performance bias, detection bias, attrition bias, and time-trend bias.

Among these sources of bias, externally controlled comparisons may be particularly susceptible to `detection bias' when the endpoint of interest depends on the disease assessment schedule (DAS); that is, \emph{systematic differences in outcome determination arising when outcome assessment differs by treatment group or data source}. A typical example in oncology is progression-free survival (PFS), which is commonly used as a primary or key secondary endpoint in oncology trials \citep{robson2017olaparib,soria2018osimertinib,strosberg2017phase,hortobagyi2016ribociclib}. Because disease progression is usually documented only at scheduled or routine tumor assessments rather than observed continuously, the timing and frequency of assessments can directly affect the derived PFS endpoint \cite{panageas2007you}.

\runinhead{\textbf{Illustrative simulation.}} We consider a simulated comparison of real-world progression-free survival (rwPFS) and clinical-trial progression-free survival (ctPFS) to demonstrate how differences in assessment schedules can introduce detection bias. We simulate a two-cohort setting in which the clinical-trial (CT) cohort ($n = 200$) is assessed under a protocol-defined schedule, whereas the real-world (RW) external-control cohort ($n = 600$) is assessed under a different schedule. The latent disease progression process is generated so that the true hazard ratio (HR) comparing the CT cohort with the RW cohort is $\mathrm{HR}_{\mathrm{true}} = 0.75$, favoring the CT cohort. Specifically, we simulate latent continuous time to progression (TTP), loss to follow-up (LOF), and overall survival (OS) independently from exponential distributions in each cohort, and then construct the conventionally observed PFS in each data source using right-endpoint imputation according to its own DAS; see Subsection~\ref{subsec:conventional_practice_for_PFS_analysis} for details on right-endpoint imputation.

\begin{figure}[htbp]
  \centering
  \includegraphics[width=\textwidth]{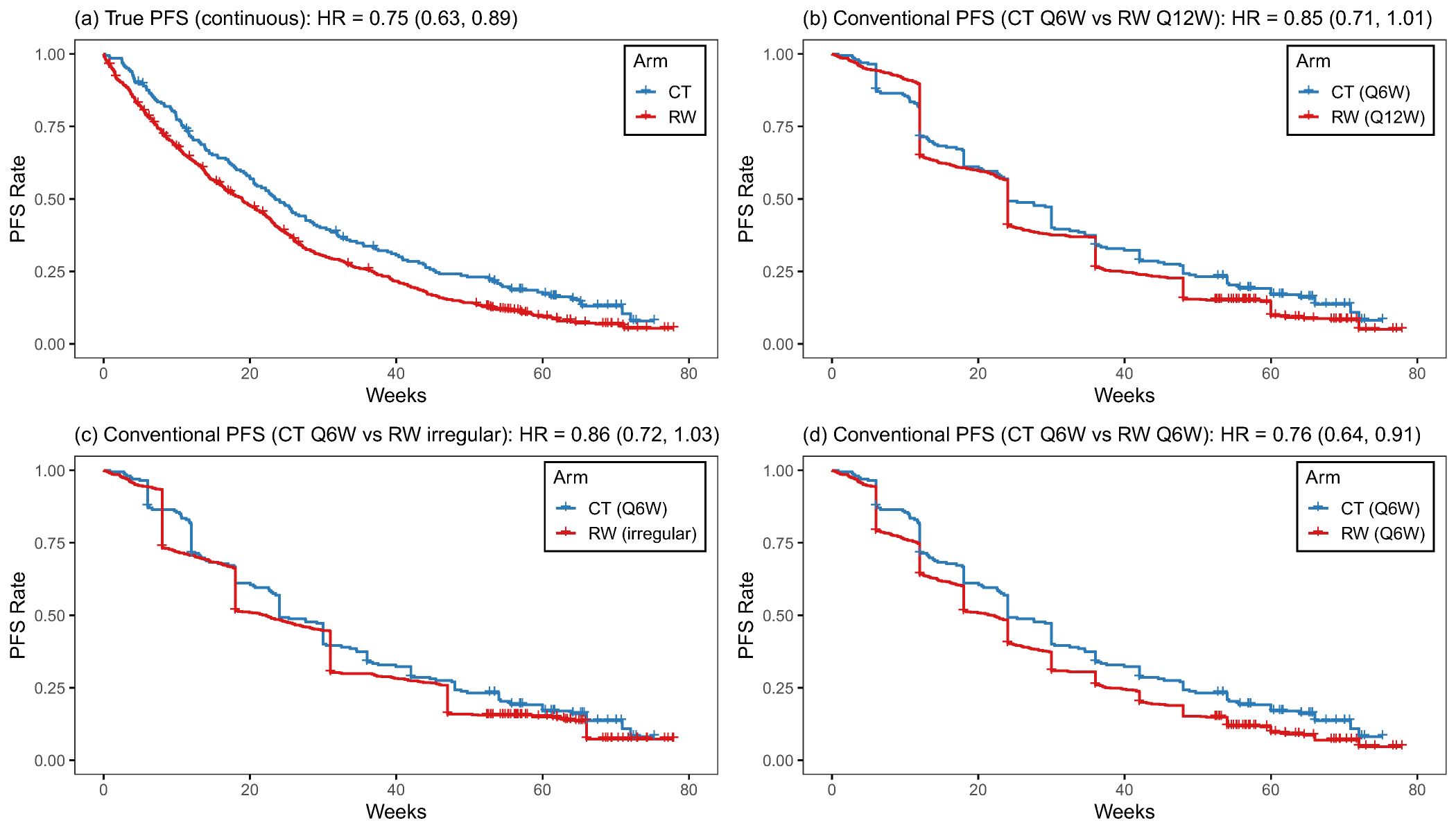}
  \caption{Motivating example of bias due to DAS
  when comparing ctPFS and rwPFS,
  with a true HR of 0.75.
  Panel~(a) shows the latent continuous-time PFS comparison. Panel~(b) shows the
  conventional PFS analysis under regular but mismatched DASs, with the
  CT cohort assessed Q6W and the
  RW cohort Q12W. Panel~(c) shows the conventional PFS analysis under CT
  assessment Q6W versus an irregular RW assessment schedule.
  Panel~(d) shows the conventional PFS analysis when both cohorts are assessed
  Q6W.}
  \label{fig:motivating-example}
\end{figure}

Figure~\ref{fig:motivating-example} shows the simulation results for one representative dataset. Panel~(a) shows the latent ``true'' PFS comparison, where the estimated HR is $0.75$ with a 95\% confidence interval (CI) of $(0.63, 0.89)$, closely matching the target value by design. Panel~(b) shows the conventional PFS comparison when the CT arm is assessed every 6 weeks (Q6W) and the RW arm every 12 weeks (Q12W), using the same latent underlying data as in panel~(a), but with progression and LOF documented according to the respective assessment schedules. In this setting, the less frequent RW assessments delay the documentation of progression and inflate the observed rwPFS, yielding an estimated HR of $0.85$ with 95\% CI $(0.71, 1.01)$, which is biased toward the null. Panel~(c) shows that the same issue persists when the RW arm follows an irregular assessment schedule rather than a regular one; the estimated HR is $0.86$ with 95\% CI $(0.72, 1.03)$. Panel~(d) shows that when both arms are assessed Q6W, the estimated HR is $0.76$, closely recovering the true HR, $\mathrm{HR}_{\mathrm{true}} = 0.75$.

Panels~(b) and~(c) illustrate PFS comparisons between two data sources with different DAS, whereas panel~(d) represents an RCT with a common DAS across both arms. Importantly, the issue seen in Panels~(b) and~(c) is not a flaw of the Cox model or other standard survival-analysis methods. Rather, the problem is that these methods are naively applied, without any adjustment, to data that already embed detection bias due to discrepancies in DAS. This motivating example highlights why endpoint harmonization is necessary before comparing rwPFS and ctPFS across heterogeneous data sources.

\subsection{Covariate adjustment versus endpoint harmonization}
\label{sec:Covariate adjustment versus endpoint harmonization}
In comparative analyses involving data from different sources, establishing comparability between the trial cohort and the external cohort requires attention to at least two distinct components. The first is \emph{(baseline) covariate adjustment}, whose goal is to align the external and trial populations with respect to pre-treatment characteristics. The second is \emph{endpoint harmonization}, whose goal is to align the externally observed endpoint with the trial-defined endpoint under a common observation regime, typically the protocol-defined assessment process used in the clinical trial. Although related, covariate adjustment and endpoint harmonization address different sources of non-comparability and should not be conflated. 

Covariate adjustment concerns baseline variables such as age, Eastern Cooperative Oncology Group (ECOG) performance status, prior therapy, biomarkers, and disease stage. In the external-control literature, the main goal is to determine whether the external patients are sufficiently comparable to the trial patients with respect to these pre-treatment characteristics so that outcome comparisons are scientifically meaningful. To address this issue, a large body of work has developed methods such as propensity score matching, weighting, stratification, outcome regression, and doubly robust estimation \citep{stuart2010matching,li2018balancing,ding2017principal,bang2005doubly,colnet2024causal,cui2025matching}. When successful, these approaches improve comparability between the external and trial cohorts and reduce bias arising from imbalances in prognostic factors, selection mechanisms, and broader covariate-shift or transportability concerns. More recently, this literature has increasingly incorporated machine learning methods for flexible nuisance-function estimation and treatment-effect learning \citep{chernozhukov2018double,van2018targeted,diaz2020machine,wager2018estimation,lee2026mec}. Ultimately, the primary purpose of covariate adjustment is to mitigate \emph{confounding bias}, namely, bias that arises when baseline characteristics differ systematically across groups, potentially leading patients with better prognoses to be overrepresented in one group relative to the other.

The primary goal of endpoint harmonization is to mitigate \emph{detection bias}, as discussed in the previous subsection. Endpoint harmonization concerns how the endpoint is generated, documented, and censored, that is, how the outcome variable is observed under the underlying assessment process. This distinction is especially important for DAS-dependent endpoints, such as PFS in oncology and, more generally, endpoints arising from longitudinal patient assessments. We note that even if the external cohort is well balanced with the trial cohort with respect to baseline covariates through covariate-adjustment methods, the observed endpoint may still be non-comparable if progression and LOF are recorded under different DASs, as illustrated by the toy example in the previous subsection. Endpoint harmonization is unnecessary for endpoints whose event times do not depend on DAS, such as OS when exact death dates are recorded. 

Endpoint harmonization has only recently gained recognition as being as important as covariate adjustment. For example, in 2023, the U.S. Food and Drug Administration supported projects aimed at developing novel methods for robust comparisons of rwPFS and ctPFS in multiple myeloma; see the \href{https://www.fda.gov/drugs/science-and-research-drugs/fda-grant-awards-projects-supporting-use-real-world-data-generate-real-world-evidence-regulatory}{FDA Grant Awards for Projects Supporting the Use of Real-World Data to Generate Real-World Evidence in Regulatory Decision Making (www.fda.gov/drugs/--)}. Although the literature is growing, much of it consists of clinical papers that emphasize the conceptual importance of the problem rather than develop formal statistical methods \citep{ackerman2024measurement,panageas2007you,yap2022application,miltenberger2021progression,kapetanakis2021assessment,samaille2022impact}. Existing methodological approaches include algorithm-based assessment-schedule adjustment and Weibull MI \citep{kapetanakis2019assessment,zhu2022proper}, but further methodological development remains needed.

Our goal is to address this gap by developing a detailed MI framework for endpoint harmonization using flexible, fully Bayesian imputation to produce credible comparative evidence on treatment effects between CT and RW cohorts while accounting for differences in DAS. We formulate endpoint harmonization as a missing-data problem for comparative analyses of rwPFS and ctPFS and develop a Bayesian posterior-predictive MI approach based on a piecewise exponential model (PEM). Although our focus is on PFS, the framework can be extended, with appropriate modifications, to other endpoints that depend on the assessment schedule. We evaluate the method in two simulation experiments: one without baseline covariates covering restricted mean survival time (RMST), HR, and landmark PFS, and one comparing endpoint-only and covariate-conditional MI with average treatment effect on the treated (ATT) weighting~\citep{lee2026reliable} to address confounding bias in estimating a marginal Cox HR. Two case studies illustrate endpoint harmonization and its integration with trial-targeted baseline weighting. All analyses were implemented in R.
 

The remainder of this paper is organized as follows.
Section~\ref{sec:Conventions, notation, and setup} describes
conventional PFS derivation and the consequences of mismatched assessment
schedules. Section~\ref{sec:Methods} introduces the endpoint-harmonization
framework and its Bayesian PEM implementation.
Section~\ref{sec:simulation} presents the simulation experiments without
baseline covariates and with covariate-adjusted marginal HR estimation,
Section~\ref{sec:case-study} gives two applied illustrations, and
Section~\ref{sec:discussion} concludes with a discussion of the findings and
directions for future work.


\section{Conventional PFS analysis and its limitations}\label{sec:Conventions, notation, and setup}
\subsection{Conventional PFS endpoint derivation by right-endpoint imputation}
\label{subsec:conventional_practice_for_PFS_analysis}

In cancer clinical trials, PFS is defined as the time from randomization (or treatment initiation) to the earlier of disease progression and death from any cause, with patients otherwise censored at dropout, their last disease assessment, or study termination. Thus, PFS derivation combines TTP and OS with censoring information, including LOF \citep{george2016cancer}. The same general definition is commonly used in RW studies; however, unlike in clinical trials, the DAS in RW settings may be less standardized and more irregular, and patients are typically not monitored under the same protocol-driven oversight and data-quality procedures.

Let $T_i$ denote the continuous TTP, $W_i$ the continuous time to LOF, $O_i$ the death time, and $C_i$ the administrative censoring time. When the maximum follow-up time is common across subjects, as is often the case in clinical trials, we may write $C_i = T_{\mathrm{max}}$. A key point is that $T_i$ is not observed exactly, and the same is true for $W_i$. Disease progression is documented only at scheduled assessment visits in a clinical trial or at routine or planned visits in real-world practice. Therefore, the underlying continuous TTP is only partially observed through an interval
$
L_i^T < T_i \le R_i^T,
$
where $L_i^T$ is the time of the last progression-free assessment and $R_i^T$ is the time of the first assessment at which progression is documented. By convention, $L_i^T = 0$ if progression occurs before the first scheduled assessment, so that $(0, R_i^T]$ indicates that progression is first observed at the initial assessment visit. Similarly, $R_i^T = \infty$ if no progression is observed during follow-up, so that $(L_i^T, \infty)$ indicates that the patient remained progression-free until censoring. Analogously, LOF is only partially observed through
$
L_i^W < W_i \le R_i^W.
$ Accordingly, the observed data for subject $i$ may be written as
$
y_{\mathrm{obs},i} = \bigl( (L_i^T, R_i^T], (L_i^W, R_i^W], O_i, T_{\mathrm{max}} \bigr),
$
whereas the latent continuous event times are
$
y_{\mathrm{mis},i} = (T_i, W_i),
$
which are interval-censored through the observed intervals. The observed TTP and LOF intervals are examples of coarsened data~\citep{heitjan1991,heitjan1993}: they contain the latent event times but do not reveal their exact values.

While sponsors typically recognize this interval-censored structure, conventional analyses often replace the latent event times by the right endpoints of the observed intervals, a practice commonly referred to as \emph{right-endpoint imputation}~\citep{zeng2015bias}. Specifically, conventional right-endpoint imputation sets
$
T_i^{\mathrm{conv}} = R_i^T,
$
thereby treating progression as if it had occurred exactly at the first visit at which it was documented. Similarly, for LOF,
$
W_i^{\mathrm{conv}} = R_i^W.
$

Under this convention, the observed PFS time for subject $i$ is defined as
$PFS_i^{\mathrm{conv}} = \min \{ T_i^{\mathrm{conv}}, $ $W_i^{\mathrm{conv}}, $ $ O_i, $ $ T_{\mathrm{max}} \} $ $=
\min \{ R_i^T, R_i^W, O_i, T_{\mathrm{max}} \},
$
with event indicator
$
\delta_i^{\mathrm{conv}}
=
1\{
\min(T_i^{\mathrm{conv}}, O_i)
<
\min(W_i^{\mathrm{conv}}, T_{\mathrm{max}})
\}
=
1\{
\min(R_i^T, O_i)
<
\min(R_i^W, T_{\mathrm{max}})
\}.
$
Thus, $\delta_i^{\mathrm{conv}} = 1$ indicates progression or death, whereas $\delta_i^{\mathrm{conv}} = 0$ indicates censoring. In this formulation, $R_i^T$ and $R_i^W$ are the recorded assessment times at which progression and LOF are first documented, whereas $O_i$ is typically observed exactly and may therefore be regarded as a gold-standard component.

\begin{figure}[htbp]
    \centering
    \includegraphics[width=\linewidth]{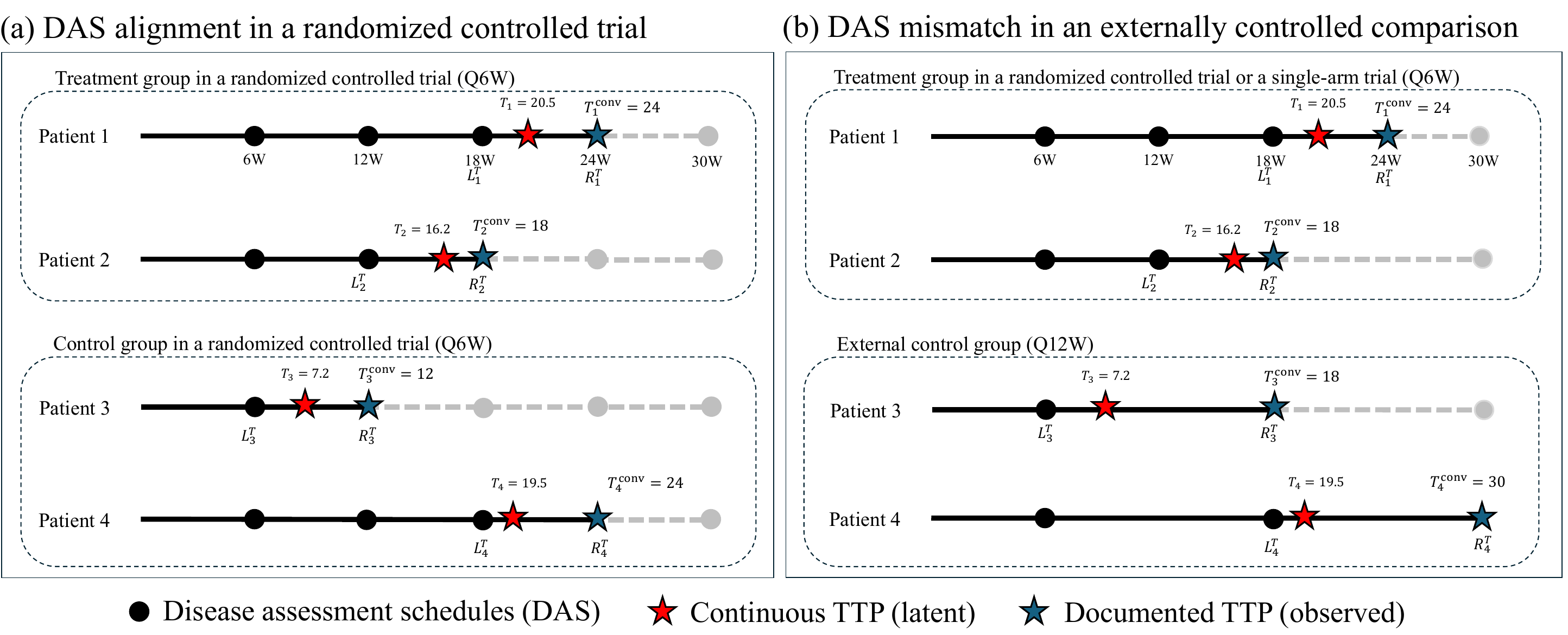}
    \caption{Schematic illustration of DAS
    alignment and mismatch in documented TTP.
    Panel~(a) shows an RCT in which the treatment
    and control groups are both assessed Q6W, so right-endpoint
    imputation is applied symmetrically. Panel~(b) shows an externally controlled
    comparison in which the treatment group is assessed Q6W and the
    external control group Q12W, causing the same latent TTP to be
    documented later because of less frequent assessment.}
    \label{fig:Pictorial_Illustration_DAS}
\end{figure}

When comparing two or more arms within an RCT, the protocol typically prespecifies a common DAS for all treatment arms, so the latent TTP and LOF components are coarsened through a shared observation process. Consequently, conventional right-endpoint imputation is applied symmetrically across arms, as illustrated in Figure~\ref{fig:Pictorial_Illustration_DAS}-(a), and standard right-censored survival-analysis methods, such as the log-rank test and Cox regression, are commonly applied to the derived $PFS^{\mathrm{conv}}$ endpoint \citep{zeng2015bias,panageas2007you,sun2013review}. In externally controlled comparisons, however, the trial cohort and external control cohort may follow different DASs. As shown in Figure~\ref{fig:Pictorial_Illustration_DAS}-(b), a less frequent external-control DAS can cause the same latent TTP to be documented at a later observed time, creating a potential source of detection bias.

\subsection{Inconsistency of Cox regression without endpoint harmonization in comparisons of rwPFS and ctPFS}
\label{subsec:Inconsistency of Cox regression}

In this subsection, we theoretically explain the phenomenon observed in the toy example in Figure~\ref{fig:motivating-example}, where detection bias arises from DAS mismatch in externally controlled comparisons. We show that Cox regression naively applied to conventional right-endpoint-imputed PFS data may yield an inconsistent HR estimator when the CT and RW cohorts follow different DASs, as illustrated in Panels~(b) and~(c) of Figure~\ref{fig:motivating-example}. We also show that, when the DASs are aligned, as illustrated in Panel~(d) and as is typical in RCTs, the same conventional right-endpoint analysis can remain consistent. 

The following theorem formalizes this result. For simplicity, we present the theoretical result under a latent null setting in which the true continuous-time HR is one.

\begin{theorem}
\label{thm:das_right_endpoint_bias}
Let $A\in\{0,1\}$ denote the cohort indicator, with $A=1$ corresponding to the CT cohort and $A=0$ corresponding to the RW cohort. Let $Y$ denote the latent continuous PFS time. We impose the following assumptions:
\begin{itemize}[leftmargin=1.5em]
    \item[] C1. On the latent continuous-time scale, $Y$ has the same distribution in the two cohorts; that is, $P(Y>t\mid A=1)=P(Y>t\mid A=0)=S(t)$. Thus, the true latent HR is $\mathrm{HR}_{\mathrm{true}}=1$.

    \item[] C2. The limiting proportion of subjects in the CT cohort is $p=P(A=1)\in(0,1)$.

    \item[] C3. For a subject in a cohort with assessment interval $\tau_A$, the conventional right-endpoint-imputed documented PFS time is defined as $\widetilde Y=\tau_A\lceil Y/\tau_A\rceil$.

    \item[] C4. Let $C$ denote a right-censoring time that is independent of $(Y,A)$ and has the same distribution in the two cohorts. The observed right-endpoint-imputed survival outcome is $Y^{\mathrm{conv}}=\min(\widetilde Y,C)$, with event indicator $\delta^{\mathrm{conv}}=I(\widetilde Y\le C)$.

    \item[] C5. The Cox proportional hazards (PH) model $h(t\mid A)=h_0(t)\exp(\beta A)$ is fit using the observed right-endpoint-imputed survival outcome $(Y^{\mathrm{conv}},\delta^{\mathrm{conv}})$ and the cohort indicator $A$, with tied documented event times handled by the Breslow convention. Let $\widehat\beta^{\mathrm{conv}}$ denote the resulting Cox partial-likelihood estimator, and define $\widehat{\mathrm{HR}}^{\mathrm{conv}}=\exp(\widehat\beta^{\mathrm{conv}})$.
\end{itemize}
\noindent Assume the usual regularity conditions for consistency, including
a positive probability of a documented event and a finite, unique root of
the population score equation. Then the following statements hold.
\begin{enumerate}[leftmargin=1.5em]
\item[] (i) If the CT cohort is assessed every $\tau$ time units, whereas the RW cohort is assessed every $2\tau$ time units, then $\widehat{\mathrm{HR}}^{\mathrm{conv}}$ need not be consistent for $\mathrm{HR}_{\mathrm{true}}=1$.

\item[] (ii) If both cohorts are assessed every $\tau$ time units, then $\widehat{\mathrm{HR}}^{\mathrm{conv}}$ is consistent for $\mathrm{HR}_{\mathrm{true}}=1$.
\end{enumerate}
\end{theorem}

A detailed proof is provided in Section~\ref{sec:Proof of Theorem} of the Supporting Information. Theorem~\ref{thm:das_right_endpoint_bias} provides intuition for the missing-data strategy developed in the next section. In practice, for comparative analyses of rwPFS and ctPFS, sponsors observe interval-censored data for TTP and LOF under potentially different DASs; these two components, together with the observed death times, are used to derive PFS. Therefore, rather than naively applying Cox regression to right-endpoint-imputed PFS data, which can lead to inconsistent estimation as shown in part~(i) of Theorem~\ref{thm:das_right_endpoint_bias}, it may be preferable to first reconstruct the latent continuous event times by treating them as missing data and then re-assemble the documented PFS endpoint under a common target DAS.

Conceptually, this strategy moves from the biased conventional analyses in Panels~(b) and~(c) of Figure~\ref{fig:motivating-example} back to the latent continuous-time scale in Panel~(a), and then maps the reconstructed latent times forward to a common DAS, as in Panel~(d). In this way, the two cohorts can be compared as if they were assessed under the same DAS, analogous to the two arms of an RCT.

While Theorem~\ref{thm:das_right_endpoint_bias} focuses on the inconsistency that can arise when Cox regression is naively applied under mismatched DASs, the implications of detection bias extend beyond the HR. This is because the bias originates in DAS differences that affect how PFS is observed across data sources, rather than in the choice of treatment-effect summary. Consequently, it can also affect comparisons of RMST and landmark PFS probabilities. Experiment~1 in Subsection~\ref{subsec:simulation-no-covariates} provides empirical support for this point.

\section{Methods}\label{sec:Methods}

\subsection{Basic setup of endpoint harmonization}\label{subsec:Basic setup}

We illustrate the basic setup underlying endpoint harmonization. One of the core ideas of endpoint harmonization is to view it as a missing-data problem \citep{rubin1976inference,he2021multiple}. For each arm, the key quantity is the posterior predictive distribution of the latent continuous event times given the observed coarsened data:
\begin{align}
\label{eq:posterior predictive distribution for y_mis}
f(\mathbf{y}_{\mathrm{mis}}\mid \mathbf{y}_{\mathrm{obs}})
=
\int
f(\mathbf{y}_{\mathrm{mis}}\mid \bm{\theta},\mathbf{y}_{\mathrm{obs}})
\pi(\bm{\theta}\mid \mathbf{y}_{\mathrm{obs}})\,d\bm{\theta}.
\end{align}

Here, $\mathbf{y}_{\mathrm{obs}}
=
\{y_{\mathrm{obs},i}\}_{i=1}^n
=
\left\{
\bigl((L_i^T,R_i^T],(L_i^W,R_i^W],O_i,T_{\mathrm{max}}\bigr)
\right\}_{i=1}^n$ denotes the full observed coarsened data, and $\mathbf{y}_{\mathrm{mis}}
=
\{y_{\mathrm{mis},i}\}_{i=1}^n
=
\{(T_i,W_i)\}_{i=1}^n$ denotes the full latent event times. The vector $\bm{\theta}$ denotes the imputation-model parameter. In \eqref{eq:posterior predictive distribution for y_mis}, $f(\mathbf{y}_{\mathrm{mis}}\mid \bm{\theta},\mathbf{y}_{\mathrm{obs}})$ denotes the conditional distribution of the latent event times given the model parameter and the observed coarsened data, whereas $\pi(\bm{\theta}\mid \mathbf{y}_{\mathrm{obs}})$ denotes the posterior distribution of the imputation-model parameter given the observed data.

For this basic setup, we impose the following assumptions:
\begin{enumerate}[leftmargin=1.5em]
\item[] \textbf{Assumption 1 (Exact observation of OS, fixed administrative censoring, and working conditional independence).}
We assume that OS, represented by $\mathbf{O}=(O_1,\ldots,O_n)$, is observed exactly, whereas the administrative censoring time $T_{\mathrm{max}}$ is fixed and common across subjects. In addition, we impose the working conditional independence assumption
\(\mathbf{y}_{\mathrm{mis}}\perp\!\!\!\perp\mathbf{O}\mid
\{((L_i^T,R_i^T],(L_i^W,R_i^W])\}_{i=1}^n\).
Therefore, the posterior predictive distribution for the latent TTP and LOF components may be written as
\(f(\mathbf{y}_{\mathrm{mis}}\mid\mathbf{y}_{\mathrm{obs}})
=f\!\left(\mathbf{y}_{\mathrm{mis}}\mid
\{((L_i^T,R_i^T],(L_i^W,R_i^W])\}_{i=1}^n\right)\),
where $T_{\mathrm{max}}$ is omitted from the conditioning set because it is deterministic and common across subjects.

\item[] \textbf{Assumption 2 (Separate reconstruction of TTP and LOF).}
We further impose a working decomposition of the joint reconstruction into two separate posterior predictive laws, one for TTP and one for LOF. That is, rather than modeling the full joint posterior predictive law for $\mathbf{y}_{\mathrm{mis}}=(\mathbf{t}_{\mathrm{mis}},\mathbf{w}_{\mathrm{mis}})$ directly, we work with separate posterior predictive distributions for the latent TTP and LOF components:
\begin{align}
\label{eq:f_T}
f_T(\mathbf{t}_{\mathrm{mis}}\mid \mathbf{t}_{\mathrm{obs}})
=
\int
f_T(\mathbf{t}_{\mathrm{mis}}\mid \bm \theta_T,\mathbf{t}_{\mathrm{obs}})
\pi_T(\bm \theta_T\mid \mathbf{t}_{\mathrm{obs}})\,d\bm\theta_T    
\end{align}
and
\begin{align}
\label{eq:f_W}
f_W(\mathbf{w}_{\mathrm{mis}}\mid \mathbf{w}_{\mathrm{obs}})
=
\int
f_W(\mathbf{w}_{\mathrm{mis}}\mid \bm \theta_W,\mathbf{w}_{\mathrm{obs}})
\pi_W(\bm  \theta_W\mid \mathbf{w}_{\mathrm{obs}})\,d\bm\theta_W.    
\end{align}
Here, $\mathbf{t}_{\mathrm{obs}}=\{(L_i^T,R_i^T]\}_{i=1}^n$ and $\mathbf{w}_{\mathrm{obs}}=\{(L_i^W,R_i^W]\}_{i=1}^n$ denote the observed interval-censoring information for TTP and LOF, respectively, while $\mathbf{t}_{\mathrm{mis}}=(T_1,\ldots,T_n)$ and $\mathbf{w}_{\mathrm{mis}}=(W_1,\ldots,W_n)$ denote the corresponding latent continuous event times.
\item[] \textbf{Assumption 3 (Non-informative interval censoring for TTP and LOF).} We assume that the interval-censoring mechanisms for TTP and LOF are non-informative. In particular, conditional on the latent event time lying within its observed interval, the interval bounds do not provide additional information about the underlying event time. Formally, for TTP,
\(P(T_i\le t\mid L_i^T=l,\;R_i^T=r,\;L_i^T<T_i\le R_i^T)
=P(T_i\le t\mid l<T_i\le r)\), and, analogously, for LOF,
\(P(W_i\le w\mid L_i^W=l,\;R_i^W=r,\;L_i^W<W_i\le R_i^W)
=P(W_i\le w\mid l<W_i\le r)\).
\end{enumerate}

Under these assumptions, one may apply standard missing-data imputation techniques for interval-censored data \citep{hsu2007multiple,lindsey1998methods,sun2006statistical} separately to the TTP and LOF components, while treating OS as a gold-standard component that does not enter the imputation step and can therefore be incorporated later in the deterministic assembly step without adjustment. Treating observed death times as exact is practically reasonable. By contrast, the second assumption is adopted primarily to simplify implementation; relaxing it would require joint modeling of the two survival processes for TTP and LOF. The third assumption is standard in the interval-censoring literature for PFS analysis \citep{sun2013review}, whereas relaxing it to allow for informative censoring \citep{yu2022regression} is beyond the scope of this paper.
\subsection{MI framework for PFS endpoint harmonization}
\label{sec:Multiple imputation framework}
Under the assumptions in Subsection~\ref{subsec:Basic setup}, we target the treatment effect on PFS under a common prespecified DAS, expressed as an RMST difference, an HR, or a difference in survival probabilities at a prespecified time point. We construct comparable PFS endpoints for the CT and RW cohorts using an MI framework \citep{he2021multiple,vanbuuren2018flexible} comprising three steps: (i) stochastic reconstruction of the latent continuous event times, (ii) deterministic assembly of the harmonized PFS endpoints under the target DAS, and (iii) analysis of each completed data set followed by pooling using Rubin's rules.

\begin{itemize}[label={},leftmargin=1.5em,itemindent=0pt,labelsep=0pt,itemsep=0.8\baselineskip,topsep=0.4\baselineskip]
\item \textit{\textbf{Step 1: stochastic reconstruction.}}
In the first step, for each arm separately, we reconstruct the latent TTP and LOF components from their posterior predictive laws in \eqref{eq:f_T} and \eqref{eq:f_W}. Specifically, for each imputation $m=1,\ldots,M$, we first draw model parameters from their posterior distributions,
\begin{align}
\label{eq:post_dist}
\bm{\theta}_T^{(m)} \sim \pi_T(\bm{\theta}_T\mid \mathbf{t}_{\mathrm{obs}}),
\qquad
\bm{\theta}_W^{(m)} \sim \pi_W(\bm{\theta}_W\mid \mathbf{w}_{\mathrm{obs}}),    
\end{align}
and then generate latent complete data subject by subject from the corresponding truncated conditional distributions:
\begin{align}
\label{eq:f_T_conditional}
T_i^{(m)}
&\sim f_T\bigl(t\mid L_i^T<t\le R_i^T,\bm{\theta}_T^{(m)}\bigr) =
\frac{
f_T(t\mid \bm{\theta}_T^{(m)})\,I(L_i^T<t\le R_i^T)
}{
F_T(R_i^T\mid \bm{\theta}_T^{(m)})-F_T(L_i^T\mid \bm{\theta}_T^{(m)})
},
\\
\label{eq:f_W_conditional}
W_i^{(m)}
&\sim f_W\bigl(w\mid L_i^W<w\le R_i^W,\bm{\theta}_W^{(m)}\bigr) =
\frac{
f_W(w\mid \bm{\theta}_W^{(m)})\,I(L_i^W<w\le R_i^W)
}{
F_W(R_i^W\mid \bm{\theta}_W^{(m)})-F_W(L_i^W\mid \bm{\theta}_W^{(m)})
},
\end{align}
for $i=1,\ldots,n$, where $F_T(\cdot\mid \bm{\theta}_T)$ and $F_W(\cdot\mid \bm{\theta}_W)$ denote the corresponding cumulative distribution functions. This produces $M$ completed versions of the latent continuous event times that are compatible with the observed coarsened data. We note that equations \eqref{eq:f_T_conditional} and \eqref{eq:f_W_conditional} are justified by the third assumption (i.e., non-informative interval censoring), under which the observed interval bounds can be treated as fixed conditioning information for the imputation step.

\item \textit{\textbf{Step 2: deterministic assembly under the target DAS.}}
In the second step, for each completed dataset, we deterministically re-assemble the harmonized PFS endpoint under the common target DAS $\tau$. For a regular target DAS with assessments every $\tau$ time units, define
\begin{align*}
n_\tau(x)=\tau\left\lceil \frac{x}{\tau}\right\rceil,   \end{align*}
which maps a latent continuous event time $x$ to the first scheduled assessment
time at or after $x$. Thus, $n_\tau(x)$ is the harmonized documented time
under the target schedule. For subject $i$ in imputed dataset $m$, define the event indicator
\[
\delta_i^{H,(m)}(\tau)
=1\!\left\{
\min\bigl(n_\tau(T_i^{(m)}),O_i\bigr)
<\min\bigl(n_\tau(W_i^{(m)}),T_{\mathrm{max}}\bigr)
\right\}.
\]
The harmonized time is
\[
PFS_i^{H,(m)}(\tau)=
\begin{cases}
\min\{n_\tau(T_i^{(m)}),O_i\}, & \delta_i^{H,(m)}(\tau)=1,\\
n_\tau(W_i^{(m)})-\tau,
 & \delta_i^{H,(m)}(\tau)=0,\ n_\tau(W_i^{(m)})\le T_{\mathrm{max}},\\
T_{\mathrm{max}}, & \text{otherwise}.
\end{cases}
\]
Thus, a death that determines the harmonized event is retained at its observed
time, whereas LOF censoring is recorded at the preceding target visit. The
strict inequality in the event indicator ensures that mapped progression--LOF
ties are treated as censoring unless an earlier death or administrative
censoring determines the record.
Eventually, the $m$th completed harmonized dataset for $n$ subjects is
\(\mathcal{D}^{H,(m)}(\tau)=
\{(PFS_i^{H,(m)}(\tau),\delta_i^{H,(m)}(\tau)):i=1,\ldots,n\}\).

\item \textit{\textbf{Step 3: complete-data analysis and pooling via Rubin's rules.}}
Once the $M$ completed harmonized datasets have been obtained, the two cohort-specific datasets are
\(\mathcal{D}_{\mathrm{CT}}^{H,(m)}(\tau)=
\{(PFS_i^{H,(m)}(\tau),\delta_i^{H,(m)}(\tau)):i=1,\ldots,n_1\}\)
and
\(\mathcal{D}_{\mathrm{RW}}^{H,(m)}(\tau)=
\{(PFS_i^{H,(m)}(\tau),\delta_i^{H,(m)}(\tau)):i=1,\ldots,n_0\}\),
for $m=1,\ldots,M$.

Standard methods for right-censored data can be applied
separately to each completed harmonized dataset, exactly as for an ordinary
right-censored dataset. After harmonization, the only remaining MI-specific
step is to combine the resulting estimates and complete-data variances across
$m=1,\ldots,M$ using Rubin's rules. Thus, familiar procedures such as RMST
analysis, Cox regression, and landmark survival estimation can be used without modification within each
completed dataset. This separation of endpoint harmonization from routine
survival analysis is a practical advantage of the MI formulation.
\end{itemize}

\begin{figure}[htbp]
\centering
\resizebox{\linewidth}{!}{%
\begin{tikzpicture}[
    scale=0.5,
    transform shape,
    node distance=12mm and 14mm,
    >=Latex,
    every node/.style={align=center},
    stepone/.style={draw, rounded corners, thick, inner sep=6pt, fill=blue!6},
    steptwo/.style={draw, rounded corners, thick, inner sep=6pt, fill=green!10},
    stepthree/.style={draw, rounded corners, thick, inner sep=6pt, fill=red!8},
    stepbox/.style={draw, dashed, rounded corners, thick}
]

\node[stepone, text width=10cm] (obs) {
\textbf{Observed coarsened data}\\[0.25em]
$
y_{\mathrm{obs},i}
=
\bigl((L_i^T,R_i^T],(L_i^W,R_i^W],O_i,T_{\mathrm{max}}\bigr),
\ (i=1,\cdots,n)
$
};

\node[stepone, text width=11cm, below left=of obs, xshift=5cm] (ttp) {
\textbf{Posterior predictive law for TTP}\\[0.35em]
$
f_T(\mathbf{t}_{\mathrm{mis}}\mid \mathbf{t}_{\mathrm{obs}})
=
\int
f_T(\mathbf{t}_{\mathrm{mis}}\mid \bm{\theta}_T,\mathbf{t}_{\mathrm{obs}})
\pi_T(\bm{\theta}_T\mid \mathbf{t}_{\mathrm{obs}})
\,d\bm{\theta}_T
$
};

\node[stepone, text width=11cm, below right=of obs, xshift=-5cm] (lof) {
\textbf{Posterior predictive law for LOF}\\[0.35em]
$
f_W(\mathbf{w}_{\mathrm{mis}}\mid \mathbf{w}_{\mathrm{obs}})
=
\int
f_W(\mathbf{w}_{\mathrm{mis}}\mid \bm{\theta}_W,\mathbf{w}_{\mathrm{obs}})
\pi_W(\bm{\theta}_W\mid \mathbf{w}_{\mathrm{obs}})
\,d\bm{\theta}_W
$
};

\node[stepone, text width=10cm, below=15mm of $(ttp)!0.5!(lof)$] (draws) {
\textbf{Impute latent continuous TTP and LOF data}\\[0.25em]
Draw $T_i^{(m)}$ and $W_i^{(m)}$, \ $(i=1,\cdots,n)$
};

\node[steptwo, text width=23cm, font=\large, below=25mm of draws] (harm) {
\textbf{Re-assemble harmonized PFS}\\[0.3em]
\mbox{$\delta_i^{H,(m)}(\tau)=
1\{\min(n_\tau(T_i^{(m)}),O_i)<\min(n_\tau(W_i^{(m)}),T_{\mathrm{max}})\}$}\\[0.3em]
\mbox{$PFS_i^{H,(m)}(\tau)=
\min\{n_\tau(T_i^{(m)}),O_i\}\ \text{if }\delta_i^{H,(m)}(\tau)=1;
\quad n_\tau(W_i^{(m)})-\tau\ \text{if }\delta_i^{H,(m)}(\tau)=0,\ n_\tau(W_i^{(m)})\le T_{\mathrm{max}};
\quad T_{\mathrm{max}}\ \text{otherwise}$}\\[0.3em]
\mbox{$\mathcal D^{H,(m)}(\tau)=
\{(PFS_i^{H,(m)}(\tau),\delta_i^{H,(m)}(\tau)):i=1,\ldots,n\}$}
};

\node[stepthree, text width=8cm, below=18mm of harm] (analysis) {
\textbf{Analyze completed dataset}\\[0.25em]
(e.g., Cox regression, landmark analysis)
};

\node[stepthree, text width=8cm, below=12mm of analysis] (rubin) {
\textbf{Pool across imputations}\\[0.25em]
Rubin's rules
};

\draw[->, thick] (obs) -- (ttp);
\draw[->, thick] (obs) -- (lof);
\draw[->, thick] (ttp) -- (draws);
\draw[->, thick] (lof) -- (draws);
\draw[->, thick] (draws) -- (harm);
\draw[->, thick] (harm) -- (analysis);
\draw[->, thick] (analysis) -- (rubin);

\coordinate (LeftEdge)  at ($(ttp.west)+(-0.9cm,0)$);
\coordinate (RightEdge) at ($(lof.east)+(0.9cm,0)$);

\coordinate (S1NW) at ($(LeftEdge |- obs.north)+(0,0.9cm)$);
\coordinate (S1SE) at ($(RightEdge |- draws.south)+(0,-0.5cm)$);

\coordinate (S2NW) at ($(LeftEdge |- harm.north)+(0,1.3cm)$);
\coordinate (S2SE) at ($(RightEdge |- harm.south)+(0,-0.5cm)$);

\coordinate (S3NW) at ($(LeftEdge |- analysis.north)+(0,0.5cm)$);
\coordinate (S3SE) at ($(RightEdge |- rubin.south)+(0,-0.5cm)$);

\begin{scope}[on background layer]
    \draw[stepbox] (S1NW) rectangle (S1SE);
    \draw[stepbox] (S2NW) rectangle (S2SE);
    \draw[stepbox] (S3NW) rectangle (S3SE);
\end{scope}

\node[
    anchor=north west,
    font=\bfseries,
    fill=white,
    inner sep=2pt
] at ($(S1NW)+(0.35cm,-0.35cm)$)
{Step 1: stochastic reconstruction \\ (for each arm)};

\node[
    anchor=north west,
    font=\bfseries,
    fill=white,
    inner sep=2pt
] at ($(S2NW)+(0.35cm,-0.35cm)$)
{Step 2: deterministic assembly \\ (for each arm)};

\node[
    anchor=north west,
    font=\bfseries,
    fill=white,
    inner sep=2pt
] at ($(S3NW)+(0.35cm,-0.35cm)$)
{Step 3: Complete-data analysis and Rubin pooling \\ (for both arms)};

\end{tikzpicture}%
}
\caption{Graphical summary of the posterior predictive MI
framework for PFS endpoint harmonization (for each
arm with sample size $n$). Observed coarsened data are used to reconstruct latent
TTP and LOF through posterior predictive
distributions, after which harmonized PFS is re-assembled under a common target
assessment schedule and analyzed using standard complete-data methods, with
inference combined across imputations using Rubin's rules.}
\label{fig:mi_framework}
\end{figure}
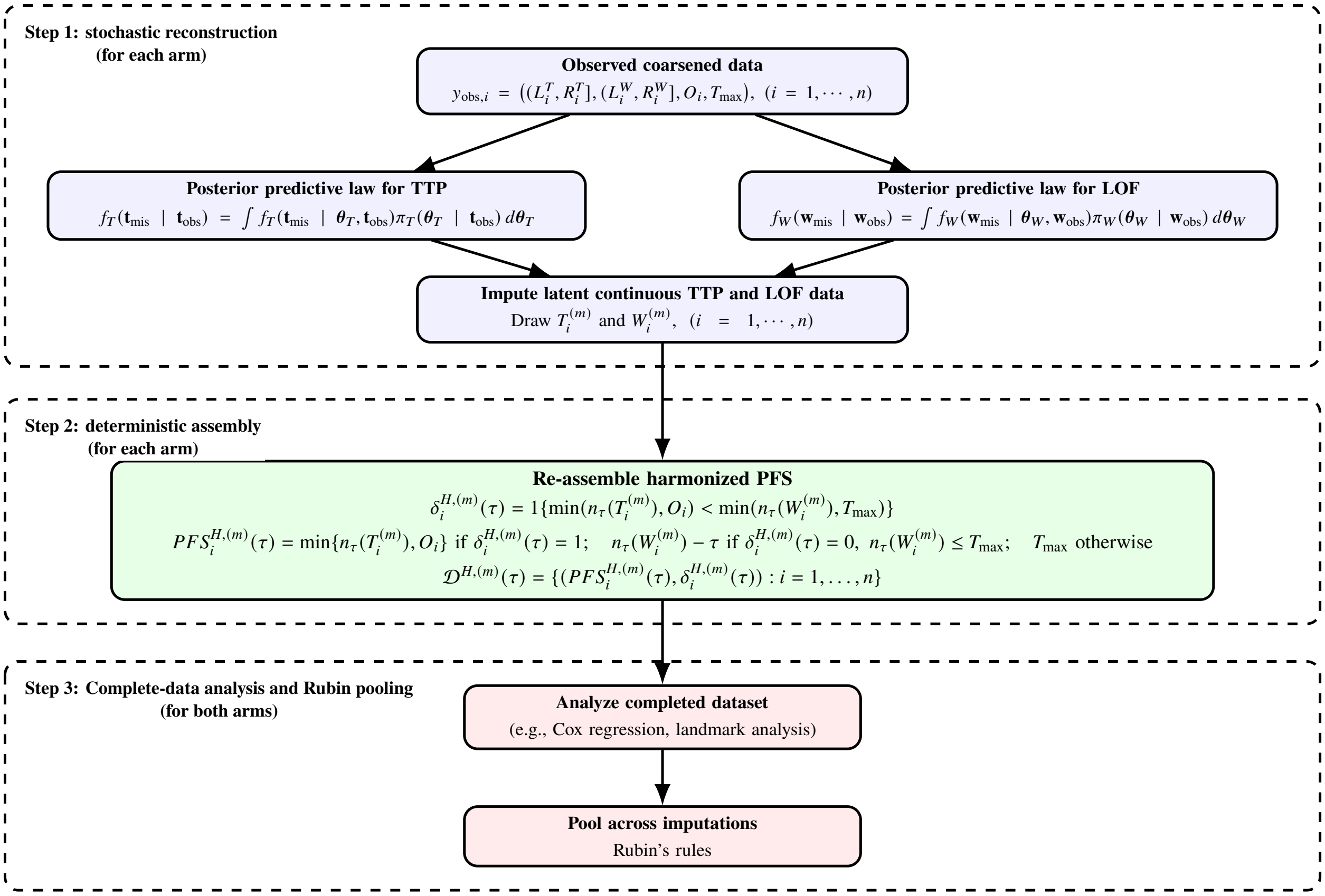

Figure~\ref{fig:mi_framework} summarizes this three-step procedure. Steps 1 and 2 are applied to both cohorts, using the trial's protocol-defined DAS or another prespecified target schedule. Rubin's pooling in Step 3 then incorporates the between-imputation variability from harmonization of both cohorts.

We illustrate the final analysis and pooling step for three estimands: the HR, the landmark PFS-probability difference, and the RMST difference.

\runinhead{\textbf{Example 1 (HR under a common target DAS).}} One may fit a Cox PH model \citep{cox1975partial,lee2026asymptotic} to the $m$th completed harmonized dataset $\left(\mathcal{D}_{\mathrm{CT}}^{H,(m)}(\tau), \mathcal{D}_{\mathrm{RW}}^{H,(m)}(\tau)\right)$: \(h^{(m)}(t\mid A)=h_0^{(m)}(t)\exp\{\beta^{(m)}A\}\), where $A$ is the arm indicator, with $A=1$ for the CT cohort and $A=0$ for the RW cohort. Let $\hat\beta^{(m)}$ and $U^{(m)}=\widehat{\mathrm{Var}}(\hat\beta^{(m)})$ denote, respectively, the estimated log-HR and its complete-data variance from the $m$th analysis. Rubin's pooled estimate is $\bar\beta = (1/M)\sum_{m=1}^M \hat\beta^{(m)},$ with within-imputation variance $\bar U = M^{-1}\sum_{m=1}^M U^{(m)}$, between-imputation variance $B = \{1/(M-1)\}\sum_{m=1}^M \bigl(\hat\beta^{(m)}-\bar\beta\bigr)^2,$ and total variance $T = \bar U + (1+1/M)B.$ Thus, the pooled HR estimate is $\widehat{HR}=\exp(\bar\beta)$, with an approximate $95\%$ CI $\exp(\bar\beta \pm t_{\nu,0.975}\sqrt{T})$, where $\nu = (M-1)(1+\bar U/\{(1+1/M)B\})^2.$ The same pooling principle applies to other estimators with an adequate normal approximation. In Subsection~\ref{subsec:conditional-mi}, we extend this framework to ATT-marginal HR estimation by combining covariate-conditional MI with ATT-weighted Cox regression.

\runinhead{\textbf{Example 2 (PFS probability at a fixed landmark under a common target DAS).}}
Another clinically interpretable estimand is the difference in PFS probabilities at a prespecified landmark time $t^\star$ under the common target DAS $\tau$. For the $m$th completed harmonized dataset $\left(\mathcal{D}_{\mathrm{CT}}^{H,(m)}(\tau), \mathcal{D}_{\mathrm{RW}}^{H,(m)}(\tau)\right)$, let $\widehat S_{1}^{(m)}(t^\star;\tau)$ and $\widehat S_{0}^{(m)}(t^\star;\tau)$ denote the usual product-limit estimates of the harmonized PFS probabilities at $t^\star$ in the CT and RW cohorts, respectively. The estimated fixed-time treatment effect is
\(\widehat\Delta^{(m)}(t^\star;\tau)=
\widehat S_{1}^{(m)}(t^\star;\tau)-\widehat S_{0}^{(m)}(t^\star;\tau)\).
The complete-data variance $U^{(m)}=\widehat{\mathrm{Var}}\{\widehat\Delta^{(m)}(t^\star;\tau)\}$ can be estimated by summing the two independent cohorts' survival-probability variances, each obtained using Greenwood's formula as given in Equation~(4) of Cantor~\citep{cantor2001projecting}. Rubin's rules are then applied to the scalar estimates $\widehat\Delta^{(1)}(t^\star;\tau),\ldots,\widehat\Delta^{(M)}(t^\star;\tau)$ and their complete-data variances $U^{(1)},\ldots,U^{(M)}$.

\runinhead{\textbf{Example 3 (RMST under a common target DAS).}}
For a prespecified restriction time $t_R$, let
$S_a^H(t;\tau)=\Pr\{\min[n_\tau(T_a),O_a]>t\}$ denote the survival function of
harmonized potential-event PFS in arm $a\in\{0,1\}$ under the common target DAS
$\tau$. The arm-specific RMST is
\(\mu_a(t_R;\tau)=\int_0^{t_R}S_a^H(t;\tau)\,dt\), and the CT-versus-RW contrast is
\(\Delta_{\mathrm{RMST}}(t_R;\tau)=\mu_1(t_R;\tau)-\mu_0(t_R;\tau)\);
positive values favor the CT cohort \citep{royston2013rmst}. We analyze each
completed data set using the \texttt{rmst2} function in the \texttt{survRM2}
package \citep{uno2022survrm2}, with RW coded as arm 0, CT coded as arm 1, and
$t_R$ supplied as the restriction time.
From each analysis, we obtain the CT-minus-RW RMST difference and its
complete-data variance and combine these quantities across the $M$
imputations using Rubin's rules.

This framework also applies to other survival estimands, including differences in median survival, differences in other prespecified survival quantiles, and differences in mean survival.

\subsection{Bayesian posterior-predictive MI}
\label{sec:bayesian-mi}

We now describe two strategies for generating the imputations required in
Step~1 of Subsection~\ref{sec:Multiple imputation framework}.  For exposition,
consider first the posterior
predictive distribution of latent TTP in \eqref{eq:f_T}, which can be written as
\begin{align}
f_T(\mathbf t_{\mathrm{mis}}\mid\mathbf t_{\mathrm{obs}})
={}&
\int
\underbrace{
f_T\!\left(
\mathbf t_{\mathrm{mis}}
\,\middle|\,
\boldsymbol\theta_T,\mathbf t_{\mathrm{obs}}
\right)
}_{\substack{\text{conditional distribution of}\\
              \text{the latent TTP times}}}
\underbrace{
\pi_T\!\left(
\boldsymbol\theta_T
\,\middle|\,
\mathbf t_{\mathrm{obs}}
\right)
}_{\substack{\text{posterior distribution of}\\
              \text{the imputation-model parameters}}}
\,d\boldsymbol\theta_T.
\label{eq:posterior-predictive-decomposition}
\end{align}

The first factor represents latent-time uncertainty conditional on the
imputation-model parameters and the observed censoring intervals, whereas the
second represents uncertainty about the parameters themselves.  A proper
MI procedure should propagate both sources of uncertainty;
fixing the unknown parameters at point estimates generally omits the second
source and can understate between-imputation variability
\citep{schafer1997analysis,little2019statistical,molenberghs2014handbook,
austin2021missing}.  Related MI methods have previously been
used to convert interval-censored event times into completed survival datasets
\citep{hsu2007multiple,brown2010imputation}.

The same
strategies can be applied to LOF, so we omit the analogous details.  The two
strategies differ in how the TTP-model parameter posterior---the second factor
in \eqref{eq:posterior-predictive-decomposition}---is represented.

\runinhead{\textbf{Bayesian posterior simulation.}}
Under the first strategy, a prior density
$p_T(\boldsymbol\theta_T)$ is combined with the observed-data likelihood to
form the parameter posterior used for the TTP parameter draw in
\eqref{eq:post_dist}:
\begin{align}
\label{eq:exact_posterior_distribution}
  \pi_T(\boldsymbol\theta_T\mid\mathbf t_{\mathrm{obs}})
  =
  \frac{
    L_T(\boldsymbol\theta_T;\mathbf t_{\mathrm{obs}})
    p_T(\boldsymbol\theta_T)
  }{
    \displaystyle
    \int
    L_T(\boldsymbol\theta_T;\mathbf t_{\mathrm{obs}})
    p_T(\boldsymbol\theta_T)
    \,d\boldsymbol\theta_T
  }.  
\end{align}

Consequently, combining the posterior parameter draw in
\eqref{eq:post_dist} with the conditional TTP imputation in
\eqref{eq:f_T_conditional} yields
$\mathbf t_{\mathrm{mis}}^{(m)}
\sim f_T(\,\cdot\mid\mathbf t_{\mathrm{obs}})$, the posterior predictive law in
\eqref{eq:f_T}.  This is the standard Bayesian posterior-predictive
construction for MI and is often described as
\emph{Bayesianly proper} under the specified imputation model
\citep{schafer1997analysis,brown2010imputation,he2023retrieved}.  The parameter
draws may be generated directly when simulation is tractable or by Markov chain
Monte Carlo (MCMC) \citep{lee2022gibbs} more generally. When MCMC is used, convergence, mixing, and effective sample size (ESS) should be
assessed so that the retained imputations adequately represent the posterior predictive distribution. See Subsection~\ref{subsec:Numerical illustration of consistency} of the Supporting Information for a numerical assessment of parameter recovery under the Bayesian PEM with five intervals (5-PEM).

\runinhead{\textbf{Gaussian approximations to the parameter posterior.}}
There are two closely related approaches to constructing a Gaussian
approximation: a posterior-based Laplace approximation and a Gaussian
approximation based on the maximum likelihood estimate (MLE). For ease of exposition, assume that
$\boldsymbol\theta_T\in\mathbb R^{d_T}$ is already expressed on an
unconstrained scale, and let
$\ell_T(\boldsymbol\theta_T)
=\log L_T(\boldsymbol\theta_T;\mathbf t_{\mathrm{obs}})$ denote the log-likelihood function.

The first one is the posterior-based Laplace approximation. Given a prior density $p_T(\boldsymbol\theta_T)$, define $q_T(\boldsymbol\theta_T)
  =
  \ell_T(\boldsymbol\theta_T)
  +
  \log p_T(\boldsymbol\theta_T).$ Let $\boldsymbol\theta_T^\star$ be the posterior mode and let
$\mathbf J_T^\star$ be the negative Hessian of the log-posterior at that mode, $\boldsymbol\theta_T^\star
  =
  \arg\max_{\boldsymbol\theta_T}q_T(\boldsymbol\theta_T)$ and $\mathbf J_T^\star
  =
  -   \nabla_{\boldsymbol\theta_T}^{2}
  q_T(\boldsymbol\theta_T)
  |_{\boldsymbol\theta_T=\boldsymbol\theta_T^\star}.$ A second-order expansion of the log-posterior around its mode gives the
Laplace approximation \citep[Section~4.4]{bishop2006pattern},
\begin{equation*}
  \boldsymbol\theta_T\mid\mathbf t_{\mathrm{obs}}
  \ \dot{\sim}\
  \mathcal N_{d_T}\!\left(
    \boldsymbol\theta_T^\star,
    (\mathbf J_T^\star)^{-1}
  \right).
\end{equation*}

The second one is the MLE-based Gaussian approximation. Let $\widehat{\boldsymbol\theta}_T
  =  \arg\max_{\boldsymbol\theta_T}
  \ell_T(\boldsymbol\theta_T)$ be the MLE, and define its model-based covariance
estimator as the inverse observed information, $\widehat{\mathbf V}_T
  =
  [
    -
        \nabla_{\boldsymbol\theta_T}^{2}
    \ell_T(\boldsymbol\theta_T)
    |_{\boldsymbol\theta_T=\widehat{\boldsymbol\theta}_T}
  ]^{-1}.$ The asymptotic normal distribution of the MLE is then used as a working
approximation to the parameter posterior:
\begin{equation*}
  \boldsymbol\theta_T\mid\mathbf t_{\mathrm{obs}}
  \ \dot{\sim}\
  \mathcal N_{d_T}\!\left(
    \widehat{\boldsymbol\theta}_T,
    \widehat{\mathbf V}_T
  \right).
\end{equation*}

Under standard regularity conditions and a prior that is locally flat near
$\widehat{\boldsymbol\theta}_T$, the posterior mode and curvature satisfy
$\boldsymbol\theta_T^\star\approx\widehat{\boldsymbol\theta}_T$ and
$(\mathbf J_T^\star)^{-1}\approx\widehat{\mathbf V}_T$. Thus, the two
approximations agree to first order. With an informative prior, however, the
posterior-based Laplace approximation generally differs from the MLE-based
Gaussian approximation.

Earlier work by Zhu and Tang~\citep{zhu2022proper} used an MLE-based Gaussian approximation as a working parameter posterior in a Weibull MI procedure, as follows. The procedure is applied separately within each cohort.
Within an arm, it fits an intercept-only Weibull model to the
interval-censored TTP data and defines the
unconstrained parameter vector
$\boldsymbol\theta_T=(\log\lambda_T,-\log k_T)^\top\in\mathbb R^2$, denoted by
$\boldsymbol\beta_T$ in the source article, where $\lambda_T$ and $k_T$ are the
Weibull scale and shape parameters, respectively. For each imputation, the
procedure draws
$\widetilde{\boldsymbol\theta}_T^{(m)}
\sim\mathcal N_2\{\widehat{\boldsymbol\theta}_T,
\widehat{\mathbf V}_T\}$, sets
$\lambda_T^{(m)}=\exp(\widetilde\theta_{T1}^{(m)})$ and
$k_T^{(m)}=\exp(-\widetilde\theta_{T2}^{(m)})$, and then generates the latent
TTP times from the corresponding Weibull distributions truncated to the
observed censoring intervals. Thus, the procedure propagates first-order
parameter-estimation uncertainty, although the resulting marginal imputation
distribution is only an approximation to the posterior predictive
distribution.
An analogous arm-specific Weibull model and truncated draw are used for LOF.
The two completed arms are then harmonized to the target DAS before the
completed-data analysis.

\subsection{Flexible fully Bayesian MI using PEMs}
\label{subsec:flexible-pem-imputation}

In oncology studies with small to modest sample sizes and limited progression events, Gaussian approximations to the parameter posterior may be inadequate, motivating fully Bayesian MI. Additionally, the need to prespecify the analysis strategy motivates an imputation model that can accommodate departures from restrictive distributional assumptions. In particular, a prespecified standard parametric model, such as an exponential, Weibull, or log-normal model, may yield biased treatment-effect estimates if its hazard shape does not adequately represent the latent TTP or LOF process. We therefore combine fully Bayesian posterior sampling with a flexible PEM for imputation to propagate parameter uncertainty and reduce sensitivity to hazard-shape misspecification within a prespecified analysis.

Let $Z\in\{T,W\}$ index TTP and LOF,
respectively. We fit a separate PEM for each
component within each arm, without sharing hazard parameters across components
or arms. We present the endpoint-only model with the arm index suppressed to avoid notational clutter; the covariate-conditional extension is described in Subsection~\ref{subsec:conditional-mi}.

Let \(0=\kappa_0<\kappa_1<\cdots<\kappa_{K-1}<\kappa_K=\infty\)
denote cutpoints selected according to a prespecified rule and defining $K$
time intervals, and let
$\boldsymbol\lambda_Z=(\lambda_{Z1},\ldots,\lambda_{ZK})^\top$ denote the
corresponding interval-specific hazards, with $\lambda_{Zj}>0$. Thus,
$\boldsymbol\theta_Z=\boldsymbol\lambda_Z$ in the notation of
Subsection~\ref{sec:bayesian-mi}. The model specifies
\begin{equation*}
  h_Z(t\mid\boldsymbol\lambda_Z)
  =\lambda_{Zj},
  \qquad
  \kappa_{j-1}\leq t<\kappa_j,
  \quad j=1,\ldots,K.
\end{equation*}
For finite $t$, define the time accumulated in interval $j$ as $e_j(t)=\left[\min\{t,\kappa_j\}-\kappa_{j-1}\right]_+$ with $[x]_+=\max(x,0)$. The cumulative hazard and survival function are
\(H_Z(t\mid\boldsymbol\lambda_Z)=\sum_{j=1}^{K}\lambda_{Zj}e_j(t)\) and
\(S_Z(t\mid\boldsymbol\lambda_Z)=\exp\{-H_Z(t\mid\boldsymbol\lambda_Z)\}\), respectively, and the corresponding density is
\(f_Z(t\mid\boldsymbol\lambda_Z)=h_Z(t\mid\boldsymbol\lambda_Z)S_Z(t\mid\boldsymbol\lambda_Z)\).
   
For subject $i$, the observed information for component $Z$ is
$Z_i\in(L_i^Z,R_i^Z]$. Under the non-informative interval-censoring
assumption in Subsection~\ref{subsec:Basic setup}, the observed-data
likelihood is
\begin{equation}
  L_Z(\boldsymbol\lambda_Z;\mathbf z_{\mathrm{obs}})
  =\prod_{i=1}^{n}
  \left\{
    S_Z(L_i^Z\mid\boldsymbol\lambda_Z)
    -S_Z(R_i^Z\mid\boldsymbol\lambda_Z)
  \right\}.
  \label{eq:pem-observed-likelihood}
\end{equation}
With the conventions $S_Z(0\mid\boldsymbol\lambda_Z)=1$ and
$S_Z(\infty\mid\boldsymbol\lambda_Z)=0$, this expression includes left- and
right-censored observations as special cases \citep{lindsey1998methods}.

We assign independent Gamma priors to the interval-specific hazards,
\begin{equation*}
  \lambda_{Zj}\sim\operatorname{Gamma}(a_Z,b_Z),
  \qquad j=1,\ldots,K,
\end{equation*}
where the Gamma distribution is parameterized by shape $a_Z$ and rate $b_Z$.
The resulting posterior distribution is
\begin{equation}
  \pi_Z(\boldsymbol\lambda_Z\mid\mathbf z_{\mathrm{obs}})
  \propto
  L_Z(\boldsymbol\lambda_Z;\mathbf z_{\mathrm{obs}})
  \prod_{j=1}^{K}
  \lambda_{Zj}^{a_Z-1}\exp(-b_Z\lambda_{Zj}).
  \label{eq:pem-posterior}
\end{equation}

In the numerical analyses, we set $a_Z=b_Z=0.1$ for both $Z=T$ and $Z=W$, so
that the piece-specific hazards have independent
$\operatorname{Gamma}(0.1,0.1)$ priors under the shape--rate
parameterization. We sample from
\eqref{eq:pem-posterior} separately for TTP and LOF within each arm using
Hamiltonian Monte Carlo as implemented in \texttt{Stan}.

For imputation $m$, let $\boldsymbol\lambda_Z^{(m)}$ denote a retained
posterior draw. Conditional on this draw, each latent component time is generated
from the piecewise exponential distribution truncated to its observed
interval, using \eqref{eq:f_T_conditional} for $Z=T$ and
\eqref{eq:f_W_conditional} for $Z=W$. Thus, the TTP and LOF posterior-predictive
draws propagate both component-specific parameter uncertainty and conditional
latent-time uncertainty.

\runinhead{\textbf{Cutpoint selection.}}
The number and placement of the cutpoints govern the trade-off between temporal
flexibility and the information available for estimating each piece-specific
hazard. When $K=1$, each component model reduces to an ordinary exponential
model. For $K=5$, we consider two rules for specifying the four finite
cutpoints:
\begin{itemize}
  \item The \emph{fixed equal-width cutpoint rule (A1)} fixes a spacing
  $\Delta>0$ in advance
  and places the cutpoints at $\kappa_j=j\Delta$, $j=1,\ldots,4$. The same
  grid is used for both components in both arms, and the fifth interval extends
  from the final cutpoint to infinity.
  \item The \emph{arm-specific endpoint-quantile cutpoint rule (A2)} places the four finite
  cutpoints at the empirical 20th, 40th, 60th, and 80th percentiles of the
  finite right endpoints $R_i^T$ of the TTP intervals
  within that arm. This TTP-derived grid is then used for both the TTP and LOF
  models in that arm.
\end{itemize}

The two rules differ in what is fixed before imputation. Under A1, the numerical
grid is fixed a priori and shared by the two components and two arms. In
practice, $\Delta$ may be
chosen with reference to the clinically relevant time scale and planned
follow-up duration so that the first four intervals retain adequate anticipated
risk-set and event support; later observations are accommodated by the terminal
exponential interval. Under A2, the selection algorithm is prespecified, whereas
the realized cutpoints are data-adaptive and may differ between arms. They are
computed once from the finite observed TTP interval endpoints before imputation
and then held fixed for both component fits within each arm across all $M$
completed data sets. LOF endpoints, imputed component times, latent component
times, and treatment-effect estimates are not used to determine the A2
cutpoints.

\subsection{Conditional MI for ATT-marginal HR estimation}
\label{subsec:conditional-mi}
We now extend the MI framework to incorporate baseline covariates. In practice,
baseline characteristics may predict latent progression and LOF times and
may also differ between cohorts. We therefore condition the imputation models
on the $p$-dimensional baseline covariate vector
$X_i=(X_{i1},\ldots,X_{ip})^\top$, focusing here on their use with ATT
weighting for marginal HR estimation. Let $A_i=1$ denote CT and $A_i=0$
denote RW. Throughout this subsection, $a\in\{0,1\}$ indexes the cohort.

We retain the three assumptions stated in Subsection~\ref{subsec:Basic setup}, now conditional on the baseline covariates $X_i$, and assume that these covariates are fully observed. Thus, no assumptions about the covariate missingness mechanism, such as missing at random, are required. A causal interpretation additionally requires three standard identification assumptions: consistency, conditional exchangeability given $X_i$, and positivity over the covariate support of the CT population \citep{hernan2020causal,austin2015moving,lee2026reliable}. To avoid notational clutter, we leave the potential-outcome notation implicit and assume that these identification assumptions hold, allowing a straightforward causal interpretation of the statistical estimand.

We use the same covariates in logistic regression for the propensity score
and in the log-linear risk score for conditional imputation. Covariates
enter both models as additive linear terms,
without standardization or model-specific transformations. More specifically, writing $e(X_i)=\Pr(A_i=1\mid X_i)$, the propensity-score model is
\begin{equation*}
  e(X_i)
    =\frac{\exp\!\left(\alpha_0+\sum_{r=1}^{p}\alpha_rX_{ir}\right)}
      {1+\exp\!\left(\alpha_0+\sum_{r=1}^{p}\alpha_rX_{ir}\right)}.
\end{equation*}

For component $Z\in\{T,W\}$ in cohort $a$, let
$\boldsymbol\lambda_{Za}=(\lambda_{Za1},\ldots,\lambda_{ZaK})^\top$
and $\boldsymbol\beta_{Za}=(\beta_{Za1},\ldots,\beta_{Zap})^\top\in\mathbb R^p$ denote the baseline hazards and
covariate coefficients, respectively. Extending the notation of
Subsection~\ref{subsec:flexible-pem-imputation}, let
$0=\kappa_{a,0}<\cdots<\kappa_{a,K}=\infty$ define the hazard intervals
for cohort $a$. The conditional hazard and survival functions are
\begin{equation*}
\begin{aligned}
  h_{Za}(t\mid\boldsymbol\lambda_{Za},\boldsymbol\beta_{Za},X_i)
    &=\lambda_{Zaj}\exp(X_i^\top\boldsymbol\beta_{Za}),
    \qquad \kappa_{a,j-1}\leq t<\kappa_{a,j},\quad j=1,\ldots,K,\\
  S_{Za}(t\mid\boldsymbol\lambda_{Za},\boldsymbol\beta_{Za},X_i)
    &=\exp\{-H_{Za}(t\mid\boldsymbol\lambda_{Za})
          \exp(X_i^\top\boldsymbol\beta_{Za})\}.
\end{aligned}
\end{equation*}

Here $H_{Za}(t\mid\boldsymbol\lambda_{Za})=\sum_{j=1}^K\lambda_{Zaj}e_{aj}(t)$
is the baseline cumulative hazard, where
$e_{aj}(t)=[\min\{t,\kappa_{a,j}\}-\kappa_{a,j-1}]_+$ is the time
accumulated in interval $j$. Baseline hazards and regression coefficients
are specific to each cohort and component, with regression coefficients
constant across hazard intervals. This formulation follows
PH regression for interval-censored data
\citep{finkelstein1986proportional,sinha1999bayesian}, with imputation
parameters estimated through the Bayesian PEM likelihood. The
propensity-score and imputation coefficients are estimated separately.

Let $\mathbf z_{\mathrm{obs},a}$ and $\mathbf x_{\mathrm{obs},a}$ collect the
observed component intervals and fully observed covariate vectors in
cohort $a$, respectively. Under an ignorable interval-observation process
conditional on the modeled information, the observed-data likelihood is
\begin{equation}
\label{eq:conditional-pem-observed-likelihood}
  L_{Za}(\boldsymbol\lambda_{Za},\boldsymbol\beta_{Za};
      \mathbf z_{\mathrm{obs},a},\mathbf x_{\mathrm{obs},a})
  =\prod_{i:A_i=a}\left\{
    S_{Za}(L_i^Z\mid\boldsymbol\lambda_{Za},\boldsymbol\beta_{Za},X_i)
    -S_{Za}(R_i^Z\mid\boldsymbol\lambda_{Za},\boldsymbol\beta_{Za},X_i)
  \right\}.
\end{equation}

The conventions $S_{Za}(0\mid\boldsymbol\lambda_{Za},\boldsymbol\beta_{Za},X_i)=1$
and $S_{Za}(\infty\mid\boldsymbol\lambda_{Za},\boldsymbol\beta_{Za},X_i)=0$
retain left- and right-censored observations as special cases. Setting
$\boldsymbol\beta_{Za}=\mathbf 0$ gives
$S_{Za}(t\mid\boldsymbol\lambda_{Za},\mathbf 0,X_i)
=S_{Za}(t\mid\boldsymbol\lambda_{Za})$ and hence
$L_{Za}(\boldsymbol\lambda_{Za},\mathbf 0;\mathbf z_{\mathrm{obs},a},\mathbf x_{\mathrm{obs},a})
=L_{Za}(\boldsymbol\lambda_{Za};\mathbf z_{\mathrm{obs},a})$, recovering
\eqref{eq:pem-observed-likelihood} within cohort $a$.
Separate component fits require the conditional component-independence and
observation-process assumptions to justify the corresponding factorization.

We retain independent Gamma priors on the baseline hazards $\lambda_{Zaj}$ and use independent normal priors $\beta_{Zar}\sim N(0,s_r^2)$, $r=1,\ldots,p$, for the covariate coefficients. The hyperparameter $s_r$ controls prior dispersion, and we set $s_r=2.5$ for all covariate coefficients in the Bayesian conditional imputation models throughout the paper. Before observing the data, this prior assigns approximately 95\% probability to HRs between $\exp(-4.9)\approx0.007$ and $\exp(4.9)\approx134$ for a one-unit increase in a covariate, holding other covariates fixed. Thus, this prior permits a broad range of effects and can be considered nearly noninformative in this context, although its informativeness depends on the covariate scale.

For each cohort and component, $\boldsymbol\lambda_{Za}$ and
$\boldsymbol\beta_{Za}$ are drawn jointly from their posterior, and each
latent time is then drawn from the corresponding covariate-conditional
distribution truncated to the observed interval. The imputed component times
are mapped to the common target DAS using the endpoint-assembly rule in
Subsection~\ref{sec:Multiple imputation framework}. Each completed data set is analyzed using a cohort-only Cox model with ATT
weights: CT participants receive weight one, and RW participants receive
$\widehat e(X_i)/\{1-\widehat e(X_i)\}$. The propensity-score model is fitted once to the pooled cohorts,
and the same estimated weights are used across imputations. ATT weights are applied in the Cox analysis of each completed data set,
but not in the component likelihoods in
\eqref{eq:conditional-pem-observed-likelihood}. The resulting log-HR estimates
and their within-imputation variance estimates are then combined using
Rubin's rules.

We emphasize that our use of MI together with propensity-score weighting differs from its typical application to missing baseline covariates. For example, Leyrat et al.~\citep{leyrat2019propensity} studied MI with propensity-score weighting to address such missingness. Here, baseline covariates are fully observed, and MI reconstructs latent TTP and LOF times to place both cohorts under a common assessment schedule. To the best of our knowledge, this integration of Bayesian endpoint harmonization with ATT weighting is novel. Extensions that accommodate nonlinear covariate effects in both the
propensity-score and imputation models are left for future research.
A more comprehensive development within a formal causal-inference framework
that accommodates missing covariates is also left for future research.

\section{Simulation Experiments}\label{sec:Simulation Experiments}\label{sec:simulation}
We conducted two complementary simulation experiments. Experiment 1 in Subsection \ref{subsec:simulation-no-covariates} evaluated endpoint harmonization without baseline covariates for the HR, RMST difference, and landmark PFS-probability difference. It assessed the inferential impact of detection bias in naive unadjusted analyses, the ability of MI to reduce this bias, and the robustness of flexible Bayesian 5-PEM MI across different data-generating mechanisms (DGMs). Experiment 2 in Subsection \ref{subsec:att-mi-validation} examined endpoint harmonization, ATT weighting, and covariate-conditional imputation for a marginal Cox HR. Its aim was to evaluate the distinct roles of covariate adjustment and endpoint harmonization in addressing confounding bias and detection bias, respectively, and the contribution of incorporating baseline covariates into the imputation models.

\subsection{Experiment 1: RMST, HR, and landmark PFS without baseline covariates}
\label{subsec:simulation-no-covariates}
\subsubsection{Setup}

Each replication contained
$n_1=300$ CT and $n_0=600$ RW participants, without baseline covariates.
We used $R = 1,000$ Monte Carlo replications per scenario and $M=30$ completed
data sets per MI analysis.
See Section~\ref{subsec:simulation-fmi} of the Supporting Information for justification of our
choice of $M=30$ based on an efficiency argument \citep{white2011multiple}.

We considered two DGMs, Weibull and 4-PEM, with null and alternative scenarios. Under the Weibull DGM, TTP, LOF, and death
were mutually independent Weibull times with shape 1.1. Under the 4-PEM DGM,
TTP and LOF had nonmonotone piecewise-constant hazards with changes at weeks
13, 26, and 39, while death remained Weibull. LOF was independent of TTP and
death and had the same distribution in both cohorts. The null used identical
component distributions across cohorts. Under the alternative, CT TTP and
death hazards were reduced by a constant factor, with fixed parameters chosen
to give a complete-data HR close to 0.70 under a target DAS with assessments every 9 weeks (Q9W). Thus, the main scenarios had PH for the latent components.
The 4-PEM hazard shapes could not be represented by a Weibull model, so these
scenarios served as a stress test of how imputation-model misspecification
affects treatment-effect estimation and inference under Weibull MI or 1-PEM MI.

We considered two RW DASs. The CT source schedule was nominally Q9W, and the RW source schedule was
regular Q12W or irregular Q12W. In the irregular setting, each nominal RW
assessment was retained independently with probability 0.70. All retained
source visits received independent Gaussian perturbations with standard deviation (SD) 0.5 week.

Both cohorts were harmonized to a deterministic Q9W target DAS, corresponding to the nominal CT assessment schedule. The analysis targets were the 52-week CT-minus-RW RMST difference, the HR comparing CT with RW, and the week-45 CT-minus-RW PFS-probability difference under the common Q9W schedule. All three summaries used the same simulated observations and completed data sets. Supplementary analyses considered smaller cohorts and a delayed-effect nonproportional-hazards (non-PH) scenario. RMST and landmark differences do not require PH; under non-PH, the fitted HR is interpreted as a working Cox summary. Enrollment, administrative follow-up, and visit generation are detailed in Section~\ref{subsec:simulation-dgm-details} of the Supporting Information.

\subsubsection{Comparison methods and performance measures}
\label{subsec:simulation-methods}

We compared five analyses: (i) unadjusted analysis of source-DAS PFS;
(ii) Weibull MI; (iii) 1-PEM MI; (iv) Bayesian 5-PEM MI with A1
cutpoints; and (v) Bayesian 5-PEM MI with A2 cutpoints.

Weibull MI fitted separate Weibull models to TTP and LOF within each cohort,
and 1-PEM MI fitted separate exponential models to the two components.
For each proposed Bayesian procedure, separate 5-PEMs were fitted to
TTP and LOF within each cohort. The two component models used the same
cohort-specific grid for a given cutpoint rule, but their hazard parameters were estimated separately and their posterior
draws were generated independently. For A1, the cutpoints $(13,26,39,52)$ weeks
($\Delta=13$ weeks) were fixed in advance and shared by both cohorts. For A2,
the grid was computed within each cohort and replication from the observed TTP right endpoints using the endpoint-quantile rule in
Subsection~\ref{subsec:flexible-pem-imputation}.

Each completed data set was assembled using the rule in Subsection~\ref{sec:Multiple imputation framework}, with subject-specific administrative censoring replacing $T_{\mathrm{max}}$. It was then analyzed using standard procedures for right-censored data. Cox models were unweighted because there were no baseline covariates, and estimates and their within-imputation model-based variances were combined using Rubin's rules. The three examples in Subsection~\ref{sec:Multiple imputation framework} provide details on analysis and pooling across the multiply imputed, harmonized data sets. 

In each replication, a complete-data oracle estimate was obtained using the generated latent TTP and LOF times under the common Q9W target DAS. The mean of these $R=1{,}000$ estimates served as the scenario-specific empirical reference for bias and root mean square error (RMSE). For every method and source-DAS setting, bias was the mean deviation of its estimates from this reference, and RMSE was the square root of the mean squared deviation. HR performance was evaluated on the log-HR scale. The exact construction and performance-measure formulas are given in Section~\ref{subsec:simulation-oracle-benchmark} of the Supporting Information.

Performance
metrics for all three estimands were bias, RMSE, and favorable one-sided
rejection probability. Under the common Q9W schedule, the hypotheses were
(i) RMST: $H_0:\Delta_{\mathrm{RMST}}(52;9)\le0$ versus
$H_a:\Delta_{\mathrm{RMST}}(52;9)>0$;
(ii) HR: $H_0:\mathrm{HR}\ge1$ versus $H_a:\mathrm{HR}<1$; and
(iii) landmark PFS: $H_0:S_1^H(45;9)\le S_0^H(45;9)$ versus
$H_a:S_1^H(45;9)>S_0^H(45;9)$.
Rejection required the upper limit of the two-sided 95\% CI to fall below 1
for the HR, or the lower limit to exceed 0 for the RMST and landmark differences. Type I error and power were evaluated under the boundary null hypotheses (zero differences and an HR of 1) and the alternative hypotheses, respectively, at a one-sided nominal level of 0.025.

\subsubsection{Results}
\label{subsec:simulation-results}
Tables~\ref{tab:simulation-results} and~\ref{tab:simulation-results-fourpiece} present results under the Weibull and 4-PEM DGMs, respectively, with RMST, log-HR, and landmark PFS-probability results in Panels~A--C. Across both DGMs and all three estimands, MI substantially reduced absolute bias relative to unadjusted analysis, highlighting the importance of endpoint harmonization for reducing detection bias arising from DAS differences between data sources. Unadjusted analysis also produced markedly conservative one-sided tests, with type I error rates close to zero rather than the nominal level.

\begin{table}[!tp]
\centering
\caption{Experiment 1 (DGM: Weibull; PH for latent TTP and LOF; no baseline covariates; $n_1=300$ CT, $n_0=600$ RW): operating characteristics under regular and irregular less-frequent RW assessment schedules. Panels A--C report the 52-week RMST difference, HR, and week-45 PFS-probability difference, respectively.}
\label{tab:simulation-results}
{\fontsize{8.5}{10}\selectfont
\setlength{\tabcolsep}{4pt}
\renewcommand{\arraystretch}{1}
\begin{tabularx}{\textwidth}{@{}Xrrrrrr@{}}
\toprule
& \multicolumn{3}{c}{Null} & \multicolumn{3}{c}{Alternative} \\
\cmidrule(lr){2-4}\cmidrule(lr){5-7}
Method & Bias & RMSE & Type I error & Bias & RMSE & Power \\
\midrule
\multicolumn{7}{@{}l}{\textit{Panel A: 52-week RMST difference (weeks)}} \\
\multicolumn{7}{@{}l}{\textit{Regular less-frequent RW DAS (Q12W)}} \\
Unadjusted & -1.061 & 1.594 & 0.001 & -1.054 & 1.610 & 0.831 \\
Weibull MI & 0.012 & 1.204 & 0.024 & 0.008 & 1.227 & 0.957 \\
1-PEM MI & 0.081 & 1.200 & 0.026 & 0.078 & 1.222 & 0.967 \\
Bayesian 5-PEM MI (A1) & 0.065 & 1.204 & 0.028 & 0.062 & 1.227 & 0.962 \\
Bayesian 5-PEM MI (A2) & 0.072 & 1.204 & 0.026 & 0.071 & 1.225 & 0.961 \\
\addlinespace[3pt]
\multicolumn{7}{@{}l}{\textit{Irregular less-frequent RW DAS}} \\
Unadjusted & -3.830 & 4.004 & 0.000 & -3.824 & 4.007 & 0.097 \\
Weibull MI & 0.003 & 1.201 & 0.022 & -0.001 & 1.225 & 0.952 \\
1-PEM MI & 0.183 & 1.197 & 0.029 & 0.180 & 1.220 & 0.970 \\
Bayesian 5-PEM MI (A1) & 0.060 & 1.201 & 0.025 & 0.057 & 1.226 & 0.957 \\
Bayesian 5-PEM MI (A2) & 0.064 & 1.195 & 0.024 & 0.063 & 1.219 & 0.959 \\
\midrule
\multicolumn{7}{@{}l}{\textit{Panel B: HR (bias and RMSE on the log-HR scale)}} \\
\multicolumn{7}{@{}l}{\textit{Regular less-frequent RW DAS (Q12W)}} \\
Unadjusted & 0.049 & 0.091 & 0.002 & 0.038 & 0.087 & 0.985 \\
Weibull MI & 0.000 & 0.074 & 0.020 & 0.000 & 0.077 & 0.996 \\
1-PEM MI & -0.002 & 0.074 & 0.021 & -0.001 & 0.077 & 0.996 \\
Bayesian 5-PEM MI (A1) & -0.002 & 0.074 & 0.021 & -0.001 & 0.077 & 0.996 \\
Bayesian 5-PEM MI (A2) & -0.003 & 0.074 & 0.023 & -0.002 & 0.077 & 0.996 \\
\addlinespace[3pt]
\multicolumn{7}{@{}l}{\textit{Irregular less-frequent RW DAS}} \\
Unadjusted & 0.187 & 0.202 & 0.000 & 0.158 & 0.177 & 0.718 \\
Weibull MI & 0.000 & 0.074 & 0.018 & 0.000 & 0.077 & 0.996 \\
1-PEM MI & -0.005 & 0.074 & 0.021 & -0.002 & 0.077 & 0.996 \\
Bayesian 5-PEM MI (A1) & -0.002 & 0.074 & 0.018 & -0.002 & 0.077 & 0.996 \\
Bayesian 5-PEM MI (A2) & -0.002 & 0.074 & 0.019 & -0.002 & 0.077 & 0.996 \\
\midrule
\multicolumn{7}{@{}l}{\textit{Panel C: Week-45 PFS-probability difference (percentage points)}} \\
\multicolumn{7}{@{}l}{\textit{Regular less-frequent RW DAS (Q12W)}} \\
Unadjusted & -3.740 & 5.079 & 0.002 & -3.824 & 5.284 & 0.731 \\
Weibull MI & 0.012 & 3.247 & 0.019 & 0.017 & 3.497 & 0.956 \\
1-PEM MI & 0.011 & 3.252 & 0.023 & 0.016 & 3.500 & 0.957 \\
Bayesian 5-PEM MI (A1) & 0.054 & 3.264 & 0.021 & 0.064 & 3.514 & 0.958 \\
Bayesian 5-PEM MI (A2) & 0.039 & 3.266 & 0.022 & 0.069 & 3.521 & 0.959 \\
\addlinespace[3pt]
\multicolumn{7}{@{}l}{\textit{Irregular less-frequent RW DAS}} \\
Unadjusted & -10.059 & 10.625 & 0.000 & -10.142 & 10.782 & 0.124 \\
Weibull MI & 0.003 & 3.191 & 0.012 & 0.008 & 3.468 & 0.958 \\
1-PEM MI & -0.007 & 3.188 & 0.013 & -0.002 & 3.458 & 0.958 \\
Bayesian 5-PEM MI (A1) & 0.017 & 3.261 & 0.012 & 0.027 & 3.542 & 0.957 \\
Bayesian 5-PEM MI (A2) & 0.015 & 3.242 & 0.013 & 0.045 & 3.521 & 0.955 \\
\addlinespace[3pt]
\bottomrule
\end{tabularx}
}
\par\smallskip\noindent
{\fontsize{8.5}{10}\selectfont\raggedright \textit{Note:} Type I error and power are favorable one-sided rejection probabilities under the null and alternative, respectively, at the nominal one-sided level of 0.025.\par}
\end{table}

\begin{table}[!tp]
\centering
\caption{Experiment 1 (DGM: 4-PEM; PH for latent TTP and LOF; no baseline covariates; $n_1=300$ CT, $n_0=600$ RW): operating characteristics under regular and irregular less-frequent RW assessment schedules. Panels A--C report the 52-week RMST difference, HR, and week-45 PFS-probability difference, respectively.}
\label{tab:simulation-results-fourpiece}
{\fontsize{8.5}{10}\selectfont
\setlength{\tabcolsep}{4pt}
\renewcommand{\arraystretch}{1}
\begin{tabularx}{\textwidth}{@{}Xrrrrrr@{}}
\toprule
& \multicolumn{3}{c}{Null} & \multicolumn{3}{c}{Alternative} \\
\cmidrule(lr){2-4}\cmidrule(lr){5-7}
Method & Bias & RMSE & Type I error & Bias & RMSE & Power \\
\midrule
\multicolumn{7}{@{}l}{\textit{Panel A: 52-week RMST difference (weeks)}} \\
\multicolumn{7}{@{}l}{\textit{Regular less-frequent RW DAS (Q12W)}} \\
Unadjusted & -1.133 & 1.602 & 0.003 & -1.146 & 1.605 & 0.833 \\
Weibull MI & 0.205 & 1.162 & 0.043 & 0.188 & 1.147 & 0.981 \\
1-PEM MI & 0.197 & 1.152 & 0.039 & 0.185 & 1.139 & 0.980 \\
Bayesian 5-PEM MI (A1) & 0.024 & 1.141 & 0.030 & 0.013 & 1.130 & 0.975 \\
Bayesian 5-PEM MI (A2) & 0.095 & 1.240 & 0.044 & 0.097 & 1.272 & 0.966 \\
\addlinespace[3pt]
\multicolumn{7}{@{}l}{\textit{Irregular less-frequent RW DAS}} \\
Unadjusted & -4.061 & 4.217 & 0.000 & -4.074 & 4.226 & 0.050 \\
Weibull MI & 0.255 & 1.183 & 0.046 & 0.238 & 1.166 & 0.983 \\
1-PEM MI & 0.230 & 1.159 & 0.042 & 0.218 & 1.144 & 0.982 \\
Bayesian 5-PEM MI (A1) & 0.056 & 1.158 & 0.032 & 0.045 & 1.145 & 0.969 \\
Bayesian 5-PEM MI (A2) & -0.003 & 1.117 & 0.022 & -0.001 & 1.157 & 0.966 \\
\midrule
\multicolumn{7}{@{}l}{\textit{Panel B: HR (bias and RMSE on the log-HR scale)}} \\
\multicolumn{7}{@{}l}{\textit{Regular less-frequent RW DAS (Q12W)}} \\
Unadjusted & 0.063 & 0.101 & 0.005 & 0.050 & 0.094 & 0.977 \\
Weibull MI & -0.012 & 0.076 & 0.044 & -0.009 & 0.078 & 0.998 \\
1-PEM MI & -0.012 & 0.076 & 0.042 & -0.009 & 0.078 & 0.999 \\
Bayesian 5-PEM MI (A1) & -0.001 & 0.076 & 0.026 & 0.000 & 0.077 & 0.998 \\
Bayesian 5-PEM MI (A2) & -0.008 & 0.079 & 0.038 & -0.007 & 0.081 & 0.996 \\
\addlinespace[3pt]
\multicolumn{7}{@{}l}{\textit{Irregular less-frequent RW DAS}} \\
Unadjusted & 0.202 & 0.218 & 0.000 & 0.165 & 0.185 & 0.709 \\
Weibull MI & -0.008 & 0.076 & 0.037 & -0.005 & 0.078 & 0.997 \\
1-PEM MI & -0.007 & 0.076 & 0.033 & -0.004 & 0.078 & 0.997 \\
Bayesian 5-PEM MI (A1) & -0.003 & 0.077 & 0.032 & -0.002 & 0.078 & 0.997 \\
Bayesian 5-PEM MI (A2) & 0.001 & 0.075 & 0.030 & 0.000 & 0.080 & 0.995 \\
\midrule
\multicolumn{7}{@{}l}{\textit{Panel C: Week-45 PFS-probability difference (percentage points)}} \\
\multicolumn{7}{@{}l}{\textit{Regular less-frequent RW DAS (Q12W)}} \\
Unadjusted & -3.593 & 4.763 & 0.001 & -3.283 & 4.788 & 0.768 \\
Weibull MI & -1.011 & 3.030 & 0.009 & -1.011 & 3.463 & 0.936 \\
1-PEM MI & -1.011 & 3.030 & 0.011 & -1.008 & 3.463 & 0.933 \\
Bayesian 5-PEM MI (A1) & 0.137 & 2.865 & 0.024 & 0.130 & 3.316 & 0.970 \\
Bayesian 5-PEM MI (A2) & -0.599 & 2.957 & 0.012 & -0.562 & 3.398 & 0.950 \\
\addlinespace[3pt]
\multicolumn{7}{@{}l}{\textit{Irregular less-frequent RW DAS}} \\
Unadjusted & -14.457 & 14.826 & 0.000 & -14.147 & 14.600 & 0.005 \\
Weibull MI & -2.580 & 3.856 & 0.002 & -2.580 & 4.214 & 0.843 \\
1-PEM MI & -2.576 & 3.856 & 0.000 & -2.573 & 4.214 & 0.847 \\
Bayesian 5-PEM MI (A1) & 0.177 & 2.908 & 0.024 & 0.170 & 3.366 & 0.964 \\
Bayesian 5-PEM MI (A2) & -0.182 & 2.968 & 0.020 & -0.145 & 3.415 & 0.956 \\
\addlinespace[3pt]
\bottomrule
\end{tabularx}
}
\end{table}

The conservativeness of naive unadjusted analysis across both DGMs and all three estimands can be explained by the mechanism illustrated in Figure~\ref{fig:motivating-example}. Less frequent (Panel (b)) and irregular RW (Panel (c)) assessments delayed the documentation of progression, making PFS in the RW cohort appear longer. The resulting bias shifted treatment-effect estimates in favor of the RW cohort, reducing the probability of rejecting the null hypothesis in favor of a CT benefit. This conservativeness arose from differences in when progression was assessed, rather than from the biological effect of treatment. 

Under the Weibull DGM (Table~\ref{tab:simulation-results}), all four MI analyses had small bias and similar RMSEs, with type I error generally near or below nominal. The 1-PEM analysis showed modest RMST bias under its misspecified constant-hazard model, although type I error remained close to nominal for this estimand. Both Bayesian 5-PEM analyses performed well across estimands and assessment schedules, supporting the flexibility of the PEM to approximate the Weibull hazards considered here.

Under the 4-PEM DGM (Table~\ref{tab:simulation-results-fourpiece}), the benefit of flexible imputation using Bayesian 5-PEMs was more apparent. For RMST (Panel~A), both Bayesian 5-PEM analyses reduced absolute bias relative to Weibull MI and 1-PEM MI, although RMSE varied across specifications and several analyses had type I error above nominal. The benefit was particularly evident for the landmark PFS-probability difference (Panel~C), where Weibull MI and 1-PEM MI exhibited substantial negative bias and markedly conservative type I error, especially under irregular RW assessment. Both Bayesian 5-PEM analyses reduced absolute bias and RMSE, with type I error near nominal.

Overall, the simulation results demonstrate the benefit of flexible Bayesian 5-PEM imputation in reducing bias from imputation-model misspecification. Supplementary analyses under delayed-effect non-PH and smaller sample sizes showed broadly similar patterns. A key practical message for sponsors is that endpoint harmonization is advisable when comparing ctPFS and rwPFS across the survival estimands. Even 1-PEM MI, although simple to implement, substantially reduced bias compared with naive unadjusted analysis.

\subsection{Experiment 2: Endpoint harmonization with ATT weighting for the marginal HR}
\label{subsec:att-mi-validation}

\subsubsection{Setup}
This experiment evaluated the complementary roles of endpoint harmonization, baseline weighting, and covariate information in imputation for ATT-marginal HR estimation. Each replication contained $n_1=300$ CT and $n_0=600$ RW participants. We used $R=500$ Monte Carlo replications per scenario and $M=30$ completed data sets per MI specification. All MI analyses used Bayesian 5-PEMs with the A1 cutpoint rule because the aim was to examine these complementary roles rather than compare alternative imputation models.

Two normally distributed covariates and one binary covariate affected cohort membership, TTP, and LOF. Conditional on covariates and cohort, TTP and LOF were independent and followed 5-PEMs with cutpoints at weeks 13, 26, 39, and 52. Under the null, conditional TTP, LOF, and death distributions were identical across cohorts. Under the alternative, the CT cohort had lower progression and death hazards than the RW cohort conditional on baseline covariates, while the conditional LOF distribution remained identical across cohorts. Death was independent of the other components and baseline covariates within each cohort and followed a Weibull distribution. Nominal source visits were Q6W in CT and Q12W in RW, with independent participant-specific Gaussian perturbations of SD 0.5 week. Both cohorts were harmonized to a deterministic Q6W target DAS with follow-up through week 72. The analysis targeted the marginal CT-versus-RW Cox HR standardized to the CT covariate distribution under this common endpoint, retaining exact death times and LOF-related censoring. Full DGM details are provided in Section~\ref{subsec:experiment2-dgm} of the Supporting Information.

\subsubsection{Comparison methods and performance measures}

We compared five analyses: (i) naive unweighted Cox regression of observed
PFS; (ii) ATT-weighted Cox regression of observed PFS; (iii) unweighted Cox
regression after endpoint-only Bayesian 5-PEM A1 MI; (iv) ATT-weighted Cox
regression after the same endpoint-only MI; and (v) ATT-weighted Cox
regression after covariate-conditional Bayesian 5-PEM A1 MI.
All analyses used the same participants and observed records within each
replication. All final Cox models included the cohort indicator ($A=1$ for CT and
$A=0$ for RW) as their sole regressor and used Efron's method for ties
\citep{efron1977efficiency} and robust variance estimates
\citep{binder1992cox,lin1989robust}.

A correctly specified logistic propensity-score model with main effects for
$X_1$, $X_2$, and $X_3$ was fitted once per replication. CT participants
received a weight of one, and RW participants received a weight of
$\widehat e(X)/\{1-\widehat e(X)\}$. These weights were held fixed across
the weighted analyses and imputations.

All MI analyses used Bayesian 5-PEMs with the A1 cutpoints at weeks 13, 26,
39, and 52, with TTP and LOF modeled separately within each cohort.
Endpoint-only MI used the component intervals alone. Conditional MI
additionally included $X_1$, $X_2$, and $X_3$ through the model in
Subsection~\ref{subsec:conditional-mi}. Both the propensity-score and conditional
imputation models used these covariates in their original, unstandardized
form as additive linear terms. All imputation fits were unweighted.
Each specification generated $M=30$ completed data sets under the common
Q6W schedule, retaining exact death times and the same LOF and
administrative-censoring rules. Log-HR estimates and their within-imputation
variance estimates were pooled using Rubin's rules, treating the estimated
ATT weights as fixed within each completed-data analysis. The unweighted
and ATT-weighted endpoint-only analyses shared the same completed data sets.

Using a superpopulation approach
\citep{austin2016variance,austin2020covariate}, we generated an independent
reference sample of 1,000,000 subjects from the CT target population, with
both potential endpoints for each subject. We fitted a cohort-only Cox
model with Efron's method for ties to obtain the numerical benchmark.
The null target was 1, and the alternative benchmark was approximately
0.822. This marginal summary need not equal an average of the conditional
TTP HRs, and a constant marginal HR over time was not assumed. Reference
construction is described in Section~\ref{subsec:experiment2-target} of the Supporting Information.

We report the geometric mean HR, with bias, empirical SD, and RMSE evaluated
on the log-HR scale. Bias and RMSE were calculated relative to the
corresponding marginal benchmark. Section~\ref{subsec:experiment2-performance} of the Supporting Information
provides the complete procedure, pooling rules, and performance measures.

\subsubsection{Results}

Table~\ref{tab:att-comparison-results} compares the five analyses against
the marginal HR benchmark. In the null scenario, the benchmark HR was 1,
corresponding to a log-HR of zero. Naive Cox analysis had a log-HR bias of
0.4788. ATT weighting alone and unweighted endpoint-only MI reduced this
bias to 0.0965 and 0.3974, respectively. Combining ATT weighting with
endpoint-only MI brought the bias closer to zero, at 0.0145, and
covariate-conditional MI with the same ATT weighting further reduced it
to 0.0014. These results highlighted the complementary roles of covariate
adjustment and endpoint harmonization, together with the additional
benefit of incorporating baseline covariates into the imputation models.
Results were broadly similar under the alternative scenario.

\begin{table}[htbp]
\centering
\caption{Experiment 2 (DGM: covariate-conditional 5-PEM; conditional PH for latent TTP and LOF; three baseline covariates; $n_1=300$ CT, $n_0=600$ RW): comparison of five analyses, with 500 replications per scenario. All imputation analyses use Bayesian 5-PEMs with A1 cutpoints. The common-Q6W ATT target HR is 1 under the null and approximately 0.822 under the alternative.}
\label{tab:att-comparison-results}
\fontsize{8}{9.5}\selectfont
\setlength{\tabcolsep}{1.6pt}
\renewcommand{\arraystretch}{1.1}
\begin{tabularx}{\textwidth}{@{}>{\raggedright\arraybackslash}m{0.18\textwidth}>{\raggedright\arraybackslash}m{0.105\textwidth}>{\raggedright\arraybackslash}m{0.16\textwidth}*{2}{>{\hsize=1.12\hsize\linewidth=\hsize\raggedleft\arraybackslash}X*{3}{>{\hsize=0.96\hsize\linewidth=\hsize\raggedleft\arraybackslash}X}}@{}}
\toprule
& & & \multicolumn{4}{c}{Null} & \multicolumn{4}{c}{Alternative} \\
\cmidrule(lr){4-7}\cmidrule(lr){8-11}
Analysis & Covariate\newline adjustment & Endpoint\newline harmonization & \mbox{Mean HR} & Bias & SD & RMSE & \mbox{Mean HR} & Bias & SD & RMSE \\
\midrule
Naive Cox & None & None & 1.614 & 0.4788 & 0.0857 & 0.4864 & 1.316 & 0.4715 & 0.0885 & 0.4797 \\
\addlinespace[3pt]
ATT-weighted Cox & IPTW (ATT) & None & 1.101 & 0.0965 & 0.0848 & 0.1284 & 0.899 & 0.0896 & 0.0856 & 0.1239 \\
\addlinespace[3pt]
Bayesian 5-PEM +\newline naive Cox & None & Endpoint-only MI & 1.488 & 0.3974 & 0.0852 & 0.4064 & 1.221 & 0.3962 & 0.0874 & 0.4057 \\
\addlinespace[3pt]
Bayesian 5-PEM +\newline ATT-weighted Cox & IPTW (ATT) & Endpoint-only MI & 1.015 & 0.0145 & 0.0848 & 0.0859 & 0.833 & 0.0137 & 0.0854 & 0.0864 \\
\addlinespace[3pt]
Conditional Bayesian 5-PEM +\newline ATT-weighted Cox & IPTW (ATT) & Conditional MI & 1.001 & 0.0014 & 0.0852 & 0.0851 & 0.822 & 0.0004 & 0.0855 & 0.0854 \\
\bottomrule
\end{tabularx}
\par\vspace{2pt}
\begin{minipage}{\textwidth}
\fontsize{8}{9.5}\selectfont\textit{Note:} IPTW, inverse probability of treatment weighting.
\end{minipage}
\end{table}

Notably, incorporating covariates into MI further reduced the residual bias and slightly lowered RMSE, while empirical SDs remained similar. Thus, the improvement primarily reflected greater accuracy through bias reduction. Overall, the simulation results suggest that combining covariate-conditional MI with ATT weighting can reduce confounding bias and detection bias when comparing ctPFS and rwPFS across cohorts with different baseline covariate distributions and assessment schedules.

\section{Case Studies}
\label{sec:case-study}
\subsection{Metastatic prostate cancer example}
\label{subsec:prostate-case}

We analyzed the metastatic prostate cancer dataset distributed by Zhu and
Tang~\citep{zhu2022proper}. It comprises 170 external-control records under a
nominal Q12W source DAS and
170 trial-treatment records under a nominal Q9W source DAS. Baseline covariates were unavailable, so the analysis focused on endpoint
harmonization without adjustment for baseline confounding. Both cohorts were harmonized to the Q9W trial
schedule. We report the trial-minus-external-control RMST difference through
week 45, the trial-versus-external-control HR, and the trial-minus-external-control
PFS-probability difference at week 45.

\begin{figure}[htbp]
  \centering
  \includegraphics[width=\textwidth]{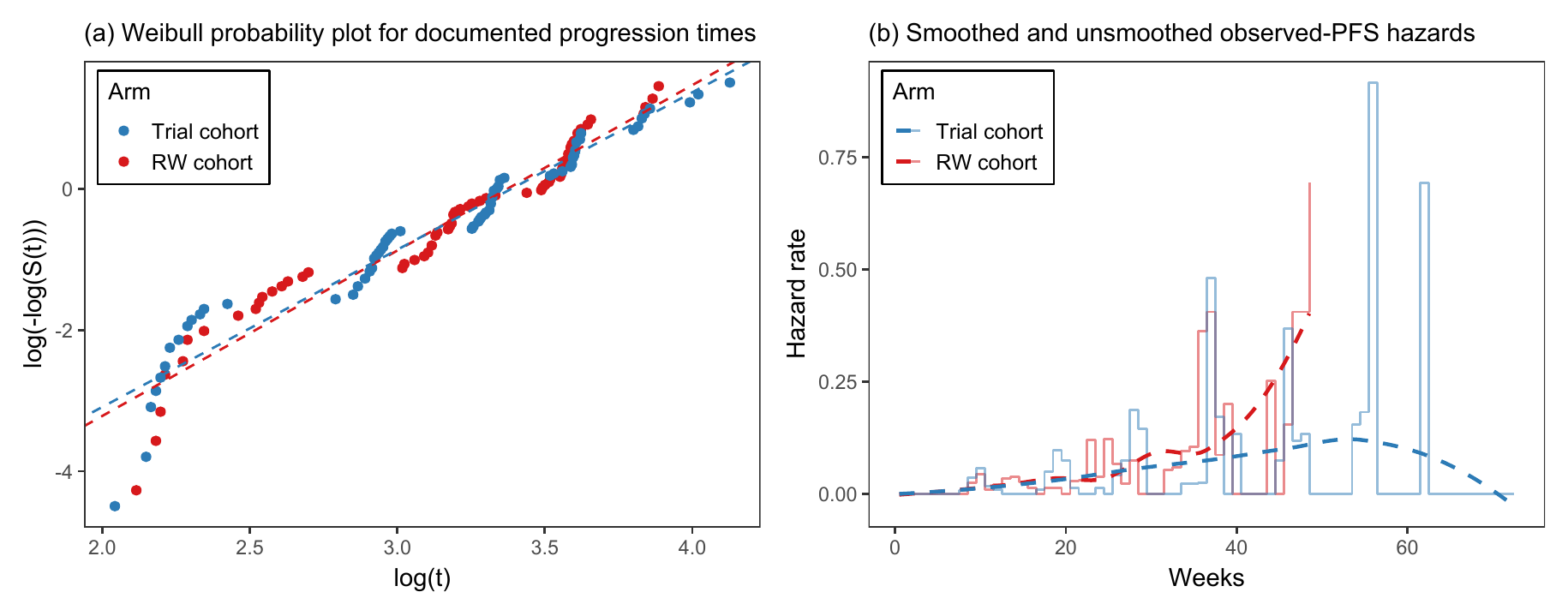}
  \caption{Weibull diagnostics for the metastatic prostate cancer case study.
  Panel~(a) shows the transformed Kaplan--Meier probability plot for
  documented TTP, with cohort-specific dashed least-squares
  lines. Panel~(b) shows one-week interval-average observed
  PFS hazards and cohort-specific dashed locally
  estimated scatterplot smoothing curves. Time is measured in weeks.}
  \label{fig:prostate-diagnostics}
\end{figure}

Figure~\ref{fig:prostate-diagnostics} presents Weibull diagnostics for the
metastatic prostate cancer data. Panel~(a) plots
$\log\{-\log \widehat S(t)\}$ against $\log(t)$ at documented progression
times, with separate fitted lines for the external-control and trial-treatment
cohorts.  Panel~(b) displays one-week interval-average observed-PFS
hazards as step functions together with cohort-specific locally estimated
scatterplot smoothing curves.
Systematic departures from linearity and the locally varying hazard shapes
suggest that a single Weibull form may be restrictive and motivate the
flexible 5-PEM sensitivity analyses.  These displays are descriptive,
because assessment-time heaping and sparse tail information also influence
their shapes.

\begin{figure}[htbp]
  \centering
  \includegraphics[width=\textwidth]{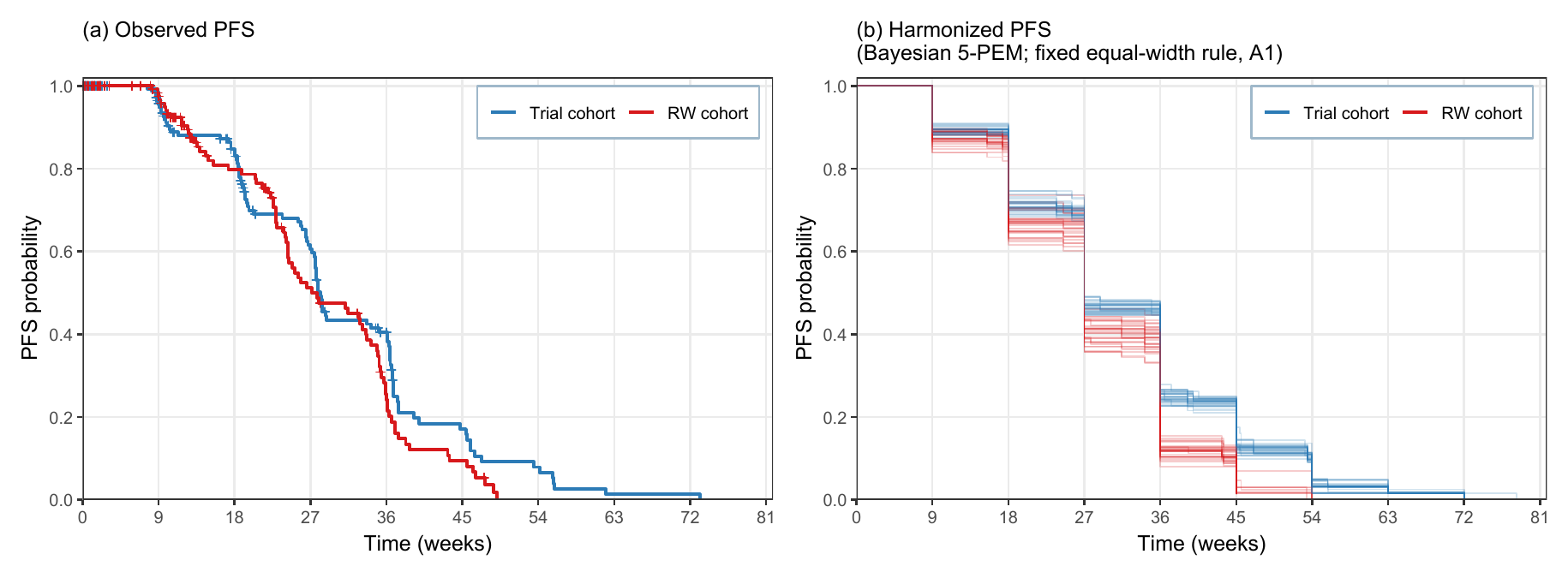}
  \caption{PFS curves in the metastatic prostate
  cancer example. The left panel~(a) shows unweighted source-specific curves
  before harmonization. The right panel~(b) shows all 30 unweighted
  completed-data curves for each cohort from the Bayesian 5-PEM MI analysis under the A1
  cutpoint rule, after both cohorts were reconstructed on the common
  Q9W schedule. Their spread illustrates reconstruction variability;
  inferential estimates are obtained from the corresponding completed-data
  analyses and pooled using Rubin's rules.}
  \label{fig:prostate-km}
\end{figure}

We compared unadjusted analyses of observed PFS with Weibull MI, 1-PEM MI, and Bayesian
5-PEM MI under the A1 and A2 cutpoint rules. Figure~\ref{fig:prostate-km}
contrasts the observed source-specific PFS curves with the 30 completed-data
curves for each cohort after Q9W harmonization under the Bayesian 5-PEM A1
analysis. Additional details are given in the Supporting Information.

The unadjusted 45-week RMST gain was 1.11 weeks (95\% CI, $-1.87$--4.10).
Across the four MI specifications, estimated gains ranged from 2.14 to 2.67
weeks, with all 95\% CIs including zero.
The unadjusted week-45 PFS difference was 7.7 percentage points (95\%
CI, $-2.6$--18.0), and the harmonized differences ranged from 9.1 to 10.4
percentage points. Although three of the four harmonized intervals excluded
zero, only 7 external-control and 13 trial-treatment records remained at risk
at week 45.

The HR analyses reproduced the qualitative pattern reported by Zhu and Tang~\citep{zhu2022proper}. Unadjusted HR was 0.784 (95\% CI, 0.582--1.056). After Q9W harmonization, Weibull MI result was 0.730 (95\% CI, 0.539--0.989). The Weibull upper confidence limit of 0.989 was, however, only
narrowly below one, and the descriptive diagnostics in
Figure~\ref{fig:prostate-diagnostics} suggest potential departures from the Weibull distribution assumed in the TTP imputation model. Because no gold-standard effect is available for
this case-study analysis, sampling variation cannot be distinguished from
possible Weibull misspecification. 

The Bayesian 5-PEM analyses, which allow piece-specific hazards and
can accommodate the locally varying hazard shapes suggested by the
diagnostics, gave HRs of 0.722 (95\% CI, 0.534--0.977) under A1 and 0.708 (95\%
CI, 0.519--0.968) under A2. Both upper confidence limits were farther below one
than the Weibull upper limit, whereas the 1-PEM interval included one (HR,
0.736; 95\% CI, 0.534--1.014). Agreement across A1 and A2 supports robustness to the cutpoint rule for
the treatment-favoring HR. Overall, the harmonized analyses of these prostate cancer data suggested more favorable PFS outcomes in the trial cohort than in the external-control cohort.

\begin{table}[htbp]
\centering
\caption{Comparative PFS analyses in the metastatic prostate cancer case study.}
\label{tab:prostate-results}
\scriptsize
\setlength{\tabcolsep}{3.2pt}
\renewcommand{\arraystretch}{0.92}
\begin{tabularx}{\textwidth}{@{}Xrrr@{}}
\toprule
Method & \shortstack{45-week RMST difference,\\weeks (95\% CI)}
& HR (95\% CI)
& \shortstack{45-week PFS difference,\\percentage points (95\% CI)} \\
\midrule
Unadjusted & 1.11 ($-1.87$, 4.10) & 0.784 (0.582, 1.056)
& 7.7 ($-2.6$, 18.0) \\
Weibull MI & 2.14 ($-0.88$, 5.17) & 0.730 (0.539, 0.989)
& 9.7 (0.9, 18.5) \\
1-PEM MI & 2.50 ($-0.84$, 5.84) & 0.736 (0.534, 1.014)
& 9.1 ($-0.4$, 18.6) \\
Bayesian 5-PEM MI (A1) & 2.24 ($-0.85$, 5.33) & 0.722 (0.534, 0.977)
& 10.4 (1.3, 19.5) \\
Bayesian 5-PEM MI (A2) & 2.67 ($-0.52$, 5.86) & 0.708 (0.519, 0.968)
& 9.4 (0.8, 18.0) \\
\bottomrule
\end{tabularx}

\end{table}

\subsection{Advanced squamous non-small-cell lung cancer example}
\label{subsec:nsclc-case}

In this advanced squamous non-small-cell lung cancer (NSCLC) example, the
observed trial cohort comprised 548 patients from the
gemcitabine--cisplatin comparator arm of the SQUIRE trial (\href{https://clinicaltrials.gov/study/NCT00981058}{NCT00981058})
\citep{thatcher2015squire}, obtained through Project Data Sphere ({\urlstyle{same}\url{https://data.projectdatasphere.org/projectdatasphere/html/home}}). Disease assessments in the CT cohort followed a nominal Q6W schedule. The RW cohort comprised 1,096 constructed records representing patients with
advanced squamous NSCLC receiving the same gemcitabine--cisplatin regimen in
routine practice, with irregular assessments under a Q12W schedule. Both cohorts had a 72-week administrative follow-up limit.

The estimand was the ATT-marginal Cox HR comparing the CT cohort
with the RW cohort under a common Q6W DAS. Accordingly, we harmonized PFS
endpoints in both cohorts to this common DAS. This
marginal HR is obtained from the cohort-indicator-only weighted Cox analysis;
the component imputation models condition on baseline covariates
(see Subsection~\ref{subsec:conditional-mi}).
Writing $A_i=1$ for trial membership and $e(X_i)=\Pr(A_i=1\mid X_i)$,
we fitted a logistic propensity model using age, sex, ECOG
performance status,
smoking history, body mass index, indicators of elevated white blood cell
count, low hemoglobin and elevated platelet count, race, and geographic
region. Age and body mass index entered as linear terms on their original
scales, and categorical variables used indicator coding. The same covariates
and coding were used in the conditional imputation models. The ATT weights were
$w_i=A_i+(1-A_i)\widehat e(X_i)/\{1-\widehat e(X_i)\}$, estimated once from baseline covariates
and retained in every completed-data analysis.

\begin{figure}[htbp]
	\centering
	\includegraphics[width=\textwidth]{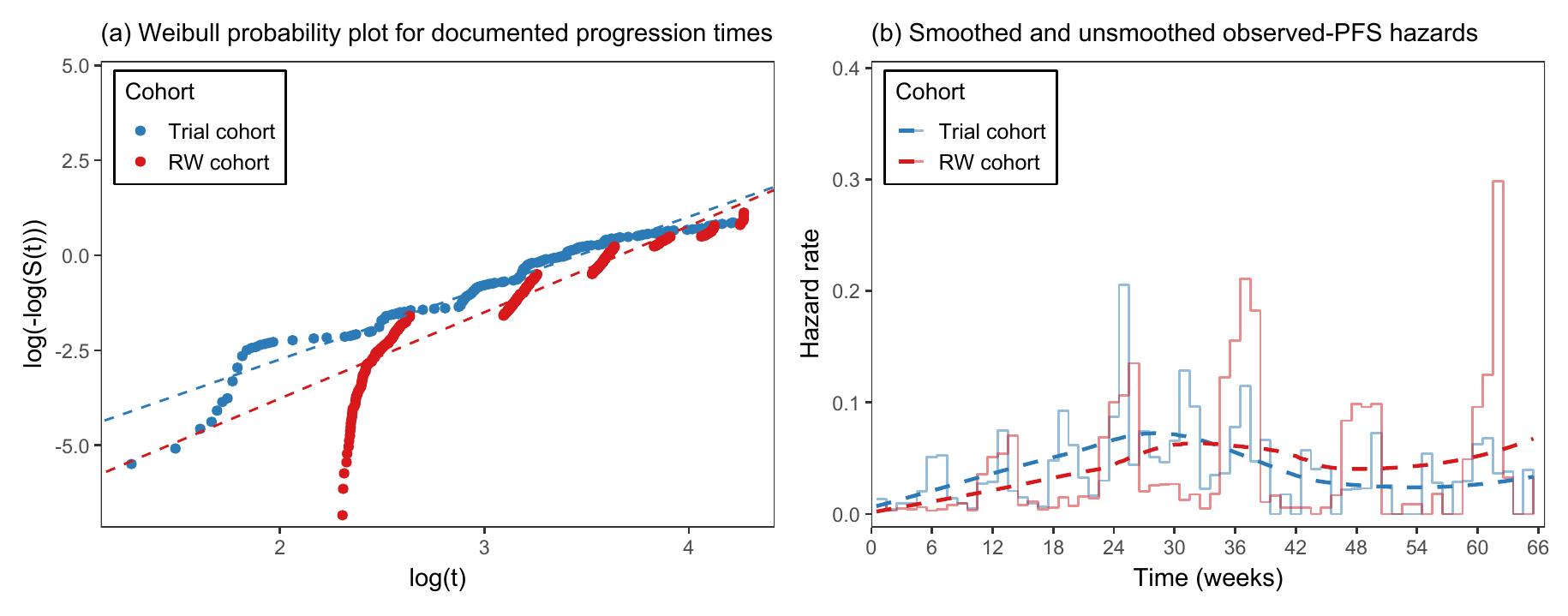}
	\caption{Weibull diagnostics for the advanced squamous NSCLC case study. Panel~(a) shows the Weibull probability plot for
		documented TTP, with cohort-specific dashed least-squares
		lines. Panel~(b) shows one-week interval-average observed PFS
		hazards and cohort-specific dashed smooths through week 66. Later intervals are
		omitted from this display because their risk sets are sparse; all reported
		analyses retain the prespecified 72-week horizon. Time is measured in weeks.}
	\label{fig:nsclc-diagnostics}
\end{figure}

Figure~\ref{fig:nsclc-diagnostics} presents Weibull diagnostics, showing departures from linearity in the probability plots for documented TTP and nonmonotone patterns in the observed-PFS hazards. These patterns suggest that Weibull and exponential imputation models may be overly restrictive and motivate the use of more flexible alternatives. Table~\ref{tab:nsclc-balance} displays baseline balance before and after ATT
weighting. The largest absolute standardized mean difference (SMD) was 0.361\
before weighting and 0.021\ after weighting. 

\begin{table}[htbp]
\centering
\caption{Baseline covariate balance before and after weighting in the advanced squamous NSCLC example.}
\label{tab:nsclc-balance}
\fontsize{9}{11}\selectfont
\setlength{\tabcolsep}{5pt}
\renewcommand{\arraystretch}{1.04}
\begin{tabularx}{\textwidth}{@{}Xrr@{}}
\toprule
Covariate & \shortstack[r]{Absolute SMD\\before weighting} & \shortstack[r]{Absolute SMD\\after ATT weighting} \\
\midrule
Age & 0.361 & 0.015 \\
Female & 0.063 & 0.002 \\
ECOG performance status: 1 & 0.122 & 0.021 \\
ECOG performance status: 2 & 0.203 & 0.004 \\
Current or former smoker & 0.035 & 0.011 \\
Body mass index & 0.069 & 0.003 \\
Elevated white blood cell count & 0.045 & 0.005 \\
Low hemoglobin & 0.130 & 0.007 \\
Elevated platelet count & 0.084 & 0.001 \\
White race & 0.047 & 0.002 \\
Geographic region: 2 & 0.027 & 0.013 \\
Geographic region: 3 & 0.016 & 0.012 \\
\bottomrule
\end{tabularx}
\begin{minipage}{\textwidth}
\fontsize{8}{10}\selectfont\textit{Note:}
The absolute SMD is $|\bar X_{\mathrm{CT}}-\bar X_{\mathrm{RW}}|/\sqrt{(s_{\mathrm{CT}}^2+s_{\mathrm{RW}}^2)/2}$,
where $\bar X_g$ and $s_g^2$ are the unweighted sample mean and variance in cohort $g$.
After ATT weighting, the numerator uses
$\bar X_{\mathrm{CT}}^{(w)}=n_{\mathrm{CT}}^{-1}\sum_{i\in\mathrm{CT}}X_i$ and
$\bar X_{\mathrm{RW}}^{(w)}=\sum_{i\in\mathrm{RW}}w_iX_i/\sum_{i\in\mathrm{RW}}w_i$,
where $n_{\mathrm{CT}}$ is the CT sample size and $w_i$ are the ATT weights; the denominator is unchanged.
Categorical levels are evaluated as binary indicators.
After ATT weighting, the ESS was 548 for the CT cohort and 825.6 for the RW cohort.
\end{minipage}
\end{table}

TTP and LOF were fitted separately within each cohort using covariate-conditional
imputation models as illustrated in Subsection \ref{subsec:conditional-mi}. ATT weights entered the
subsequent Cox analysis. The four specifications
were Weibull MI, 1-PEM MI, and Bayesian 5-PEM MI under A1 and A2. A1 used weeks 13, 26, 39, and 52;
A2 used cohort-specific empirical quintiles of the finite TTP upper
endpoints, with each cohort's grid shared by its TTP and LOF models. Each
specification produced $M=30$ completed data sets under the common Q6W
schedule. See Section~\ref{subsec:experiment2-performance} of the Supporting Information for the procedure combining covariate-conditional MI, endpoint harmonization, and ATT-weighted Cox analysis with Rubin's pooling rules, and Section~\ref{sec:nsclc-case-supp} for case-specific details on the data, weighting, and imputation.

\begin{figure}[htbp]
  \centering
  \includegraphics[width=\textwidth]{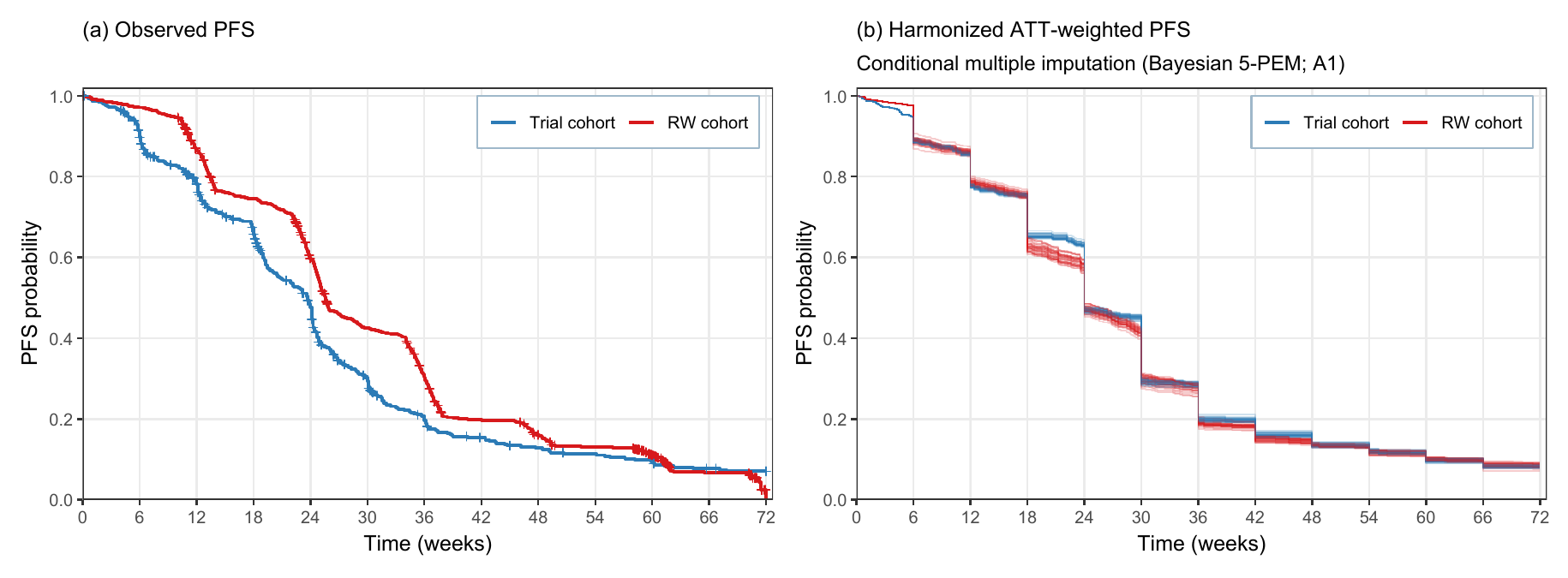}
  \caption{PFS curves in the advanced squamous
  NSCLC example. The left panel~(a) shows unweighted
  source-specific curves before harmonization. The right panel~(b) shows all
  30 ATT-weighted completed-data curves after conditional MI using the Bayesian
  5-PEM under the A1 cutpoint rule,
  after both cohorts were reconstructed on the common Q6W
  schedule. Their spread illustrates
  reconstruction variability; inference uses the pooled Cox analyses.}
  \label{fig:nsclc-km}
\end{figure}

Figure~\ref{fig:nsclc-km} contrasts the observed source-specific PFS curves
with the 30 ATT-weighted completed-data curves for each cohort after Q6W
harmonization using conditional MI with the Bayesian 5-PEM
under the A1 cutpoint rule.

Before harmonization, the unweighted marginal cohort HR was 1.266 (95\% CI, 1.114--1.439),
and the ATT-weighted HR was 1.319 (95\% CI, 1.159--1.501).
After Q6W harmonization using conditional MI, the unweighted marginal HRs
ranged from 0.941 to 0.944, and the ATT-weighted marginal HRs
ranged from 0.979 to 0.982 across the four imputation specifications
(Table~\ref{tab:nsclc-results}). All eight 95\% CIs included 1. The largest difference
between imputation models within either weighting analysis was 0.0035.
Conditional MI using the Bayesian 5-PEM (A1) gave an
unweighted HR of 0.941 (95\% CI, 0.834--1.061) and an
ATT-weighted HR of 0.979 (95\% CI, 0.862--1.112).

For the 30 ATT-weighted A1 completed-data Cox fits, we assessed the PH assumption for the harmonized PFS endpoint, specifically whether the marginal CT-versus-RW PFS HR was constant over time, using tests based on scaled Schoenfeld residuals implemented in \texttt{cox.zph} in \texttt{R} \citep{therneau2000modeling}. The p-values ranged from 0.6283 to 0.9863, with a median of 0.8179; none were at or below 0.10. These correlated, per-imputation diagnostics are descriptive and conditional on each completed data set and the fitted weights. They do not constitute a single Rubin-pooled test or establish PH, but they revealed no evidence against the PH assumption for harmonized PFS, supporting the use of a constant marginal PFS HR to summarize the cohort comparison. %

Overall, the ATT-weighted Cox HR estimates were similar across imputation models (Weibull, 1-PEM, and 5-PEM) and inferential approaches (MLE-based Gaussian approximation and fully Bayesian posterior sampling), yielding consistent conclusions across these specifications. All estimates were close to one, with CIs including one, suggesting no clear difference in  Q6W-harmonized PFS between the CT and RW cohorts after baseline covariate adjustment. In this example, the findings were consistent with similar PFS outcomes for gemcitabine--cisplatin in advanced squamous NSCLC across the trial cohort and the RW cohort.

\begin{table}[htbp]
\centering
\caption{Marginal Cox HR estimates comparing the trial cohort with the RW cohort in the advanced squamous NSCLC example. All imputation models condition on baseline covariates.}
\label{tab:nsclc-results}
\fontsize{8.5}{10}\selectfont
\setlength{\tabcolsep}{5pt}
\renewcommand{\arraystretch}{1.1}
\begin{tabular*}{\textwidth}{@{\extracolsep{\fill}}lrr@{}}
\toprule
Endpoint and imputation model & Unweighted Cox HR (95\% CI) & ATT-weighted Cox HR (95\% CI) \\
\midrule
Observed PFS (before harmonization) & 1.266 (1.114, 1.439) & 1.319 (1.159, 1.501) \\
Conditional MI (Weibull) & 0.944 (0.837, 1.064) & 0.980 (0.863, 1.113) \\
Conditional MI (1-PEM) & 0.944 (0.839, 1.063) & 0.982 (0.866, 1.114) \\
Conditional MI (Bayesian 5-PEM; A1) & 0.941 (0.834, 1.061) & 0.979 (0.862, 1.112) \\
Conditional MI (Bayesian 5-PEM; A2) & 0.942 (0.835, 1.062) & 0.981 (0.863, 1.115) \\
\bottomrule
\end{tabular*}

\end{table}

\section{Discussion}\label{sec:discussion}

The central contribution of this work was to develop a foundational MI framework that made the observation regime for survival outcomes an explicit part of the estimand and analysis through endpoint harmonization, thereby addressing detection bias arising from differences in DAS. We clarified the assumptions required for this framework and developed a flexible, fully Bayesian imputation approach that extended Weibull MI \citep{zhu2022proper}. We also established theoretically that naive Cox analysis under mismatched DAS could yield inconsistent HR estimates even under a latent null effect (Theorem~\ref{thm:das_right_endpoint_bias}). Our framework addressed this source of noncomparability by reconstructing latent component times and mapping both cohorts to a prespecified common target DAS. Because the MI framework produced completed data sets with harmonized, right-censored endpoints, it allowed standard survival methods to be applied to each data set, with estimates subsequently combined using Rubin's rules \citep{collett2003modelling}. This feature enabled the RMST, HR, and landmark analyses presented here and could support other estimable contrasts, including differences in median survival, other prespecified survival quantiles, and mean survival, provided that suitable estimates and variances are available for pooling.

Another major contribution was the extension of the MI framework to incorporate baseline covariates into the imputation models and combine endpoint harmonization with propensity-score weighting to estimate an ATT-marginal HR. Covariate-conditional imputation used baseline characteristics to improve the reconstruction of latent component times compared with endpoint-only MI, while ATT weighting addressed baseline imbalance between cohorts. To the best of our knowledge, this integration of covariate-conditional Bayesian endpoint harmonization with ATT weighting is novel.

Finally, we applied the proposed methods to two case studies illustrating comparison settings that sponsors, including pharmaceutical and medical device companies, may encounter in practice. We used diagnostic analyses to assess the plausibility of standard parametric models and motivate flexible imputation. The metastatic prostate cancer example compared different treatments across two data sources without baseline covariate adjustment, and the HR results were broadly consistent with those reported by Zhu and Tang \cite{zhu2022proper}. Endpoint harmonization yielded estimates that more strongly favored the trial treatment, although the conclusions varied by estimand and imputation model. The advanced NSCLC example compared the same regimen across the trial and RW cohorts. Combining covariate-conditional MI with ATT weighting produced marginal HR estimates close to one, whereas analyses without harmonization suggested a difference between cohorts. Together, these examples illustrated how the framework could support comparisons of different treatments and assessments of outcomes for the same treatment across trial and routine-practice settings.

Several directions remain for future research. First, methodological extensions of the MI framework could accommodate dependence between TTP and LOF, informative assessment schedules, and uncertainty in cutpoint selection. These developments could broaden the applicability of the framework and improve its robustness to departures from the current modeling assumptions. Second, the conditional MI framework could be extended to accommodate nonlinear covariate effects in both the propensity-score models and the hazard models used to impute TTP and LOF. Machine-learning methods, such as deep learning and survival random forests, could improve robustness to functional-form misspecification and capture complex relationships among baseline covariates, cohort membership, and event times. The framework could also be extended to settings in which baseline covariates are missing at random. Third, the integration of endpoint harmonization and covariate adjustment could be extended beyond the ATT marginal HR to ATT-type RMST and landmark contrasts using appropriately weighted survival and variance estimators.

\clearpage
\setcounter{section}{0}
\setcounter{figure}{0}
\setcounter{table}{0}
\setcounter{equation}{0}
\renewcommand{\thesection}{S\arabic{section}}
\renewcommand{\thesubsection}{S\arabic{section}.\arabic{subsection}}
\renewcommand{\thefigure}{S\arabic{figure}}
\renewcommand{\thetable}{S\arabic{table}}
\renewcommand{\theequation}{S\arabic{equation}}
 \definecolor{codecomment}{RGB}{0,110,55}
 \definecolor{codekeyword}{RGB}{0,70,150}
 \definecolor{codestring}{RGB}{160,70,0}
 \definecolor{codeframe}{RGB}{210,210,210}
 \lstdefinestyle{RStan}{
   language=R,
   basicstyle=\ttfamily\footnotesize,
   keywordstyle=\color{codekeyword},
   commentstyle=\color{codecomment},
   stringstyle=\color{codestring},
   numbers=left,
   numberstyle=\scriptsize\color{gray},
   numbersep=8pt,
   frame=single,
   numbers=none,
   rulecolor=\color{codeframe},
   breaklines=true,
   columns=fullflexible,
   keepspaces=true,
   showstringspaces=false,
   tabsize=2,
   captionpos=b
 }
\pdfbookmark[1]{Supplementary Material}{supplement}
\begin{center}
{\LARGE\bfseries Supplementary Material\par}
\vspace{8pt}
{\large\itshape A Flexible Multiple Imputation Approach to Reduce Assessment Schedule Bias in Clinical Trial and Real-World Progression-Free Survival Data\par}
\end{center}

\noindent
This Supporting Information provides the proof of Theorem~\ref{thm:das_right_endpoint_bias}, numerical
validation of the Bayesian implementation, and additional details for both
simulation experiments. It also presents supplementary small-sample and
nonproportional-hazards analyses and supporting analyses for the two case studies.

\addtocontents{toc}{\protect\setcounter{tocdepth}{3}}
\begingroup
\setcounter{tocdepth}{-1}
\makeatletter
\renewcommand*\l@subsection{\@dottedtocline{2}{1.65em}{3em}}
\renewcommand*\l@subsubsection{\@dottedtocline{3}{4.65em}{3.9em}}
\@starttoc{toc}
\makeatother
\endgroup
\setcounter{tocdepth}{3}
\clearpage
\section*{Table of notation}
\addcontentsline{toc}{section}{Table of notation}

The following table summarizes the essential notation used in the main manuscript.
\par\smallskip

\begingroup
\fontsize{10}{12}\selectfont
\setlength{\tabcolsep}{4pt}
\renewcommand{\arraystretch}{1.05}
\noindent\begin{tabularx}{\linewidth}{@{}>{\raggedright\arraybackslash}p{0.32\linewidth}>{\raggedright\arraybackslash}X@{}}
\toprule
\textbf{Symbol} & \textbf{Description} \\
\midrule
\multicolumn{2}{@{}l}{\textbf{Event times and assessment schedules}} \\
$A_i$, $a$ & Cohort indicator and index: 1 for CT and 0 for RW. \\
$T_i$, $W_i$, $O_i$ & Latent TTP, latent LOF time, and observed death time. \\
$C_i$, $T_{\mathrm{max}}$ & Administrative censoring time and common follow-up horizon. \\
$(L_i^Z,R_i^Z]$, $Z\in\{T,W\}$ & Observed interval containing the latent component time $Z_i$. \\
$PFS_i^{\mathrm{conv}}$, $\delta_i^{\mathrm{conv}}$ & Observed PFS time and event indicator under the source DAS; 1 denotes progression or death and 0 denotes censoring. \\
$\tau$, $n_\tau(x)$ & Common target assessment spacing and next-visit map $n_\tau(x)=\tau\lceil x/\tau\rceil$. \\
\addlinespace[4pt]
\multicolumn{2}{@{}l}{\textbf{Multiple imputation and component models}} \\
$m$, $M$, $T_i^{(m)}$, $W_i^{(m)}$ & Imputation index, number of imputations, and imputed TTP and LOF times. \\
$PFS_i^{H,(m)}(\tau)$, $\delta_i^{H,(m)}(\tau)$ & Harmonized PFS time and event indicator under the target DAS in imputation $m$. \\
$\mathcal D_{\mathrm{CT}}^{H,(m)}(\tau)$, $\mathcal D_{\mathrm{RW}}^{H,(m)}(\tau)$ & Completed harmonized data sets for the CT and RW cohorts. \\
$\boldsymbol\theta_Z$ & Parameter vector for the component-$Z$ imputation model. \\
$K$, $\kappa_j$, $\kappa_{a,j}$ & Number of PEM hazard intervals and their cutpoints; subscript $a$ denotes cohort-specific grids. \\
$\boldsymbol\lambda_Z$, $\boldsymbol\lambda_{Za}$ & Component baseline-hazard vectors, with the cohort index suppressed or explicit. \\
$\boldsymbol\beta_{Za}$ & Covariate coefficients in the conditional imputation model for component $Z$ and cohort $a$. \\
\addlinespace[4pt]
\multicolumn{2}{@{}l}{\textbf{Covariate adjustment, estimands, and pooling}} \\
$X_i$ & Fully observed baseline covariate vector. \\
$e(X_i)$, $\widehat e(X_i)$, $w_i$ & CT membership propensity score $\Pr(A_i=1\mid X_i)$, its fitted value, and ATT weight $w_i=A_i+(1-A_i)\widehat e(X_i)/\{1-\widehat e(X_i)\}$, fixed across imputations. \\
$S_a^H(t;\tau)$ & Survival function of harmonized potential-event PFS in cohort $a$. \\
$t^\star$, $\widehat\Delta^{(m)}(t^\star;\tau)$ & Landmark time and estimated CT-minus-RW PFS-probability difference in imputation $m$. \\
$t_R$, $\mu_a(t_R;\tau)$, $\Delta_{\mathrm{RMST}}(t_R;\tau)$ & Restriction time, cohort-specific RMST, and CT-minus-RW RMST difference. \\
$\widehat\beta^{(m)}$, $U^{(m)}$ & Completed-data Cox log-HR estimate and its variance; ATT-weighted analyses use a robust variance. \\
$\bar\beta$, $\bar U$ & Pooled log-HR and mean within-imputation variance; the pooled HR is $\exp(\bar\beta)$. \\
$B$, $T$, $\nu$ & Between-imputation variance, total variance $T=\bar U+(1+M^{-1})B$, and degrees of freedom for Rubin's $t$ approximation. \\
\bottomrule
\end{tabularx}
\endgroup
\clearpage

\section{Proof of Theorem 2.1}\label{sec:Proof of Theorem}
\leavevmode\par

\runinhead{\textbf{Basic setup.}}
We work with the logarithm of the hazard ratio (HR) throughout the proof, following the
standard Cox proportional hazards formulation and its large-sample theory
\citep{lee2026asymptotic,cox1972regression,cox1975partial,tsiatis1981large,andersen1982cox}.
We convert back to the original HR scale only after deriving the
large-sample behavior of the log-HR estimator.

Write $\beta=\log(\mathrm{HR})$. Thus, the latent null value
$\mathrm{HR}_{\mathrm{true}}=1$ corresponds to
$\beta_{\mathrm{true}}=\log(\mathrm{HR}_{\mathrm{true}})=0$.
Here, the subscript ``true'' is used to emphasize that the estimand is defined on the latent continuous-time progression-free survival (PFS) scale, namely the scale of $Y$, whose survival function is denoted by $S(t)=P(Y>t)$. This latent estimand is not directly observed in practice.

By contrast, the Cox partial likelihood used in the conventional analysis is
applied to the observed right-endpoint-imputed survival outcome. Under the
conventional right-endpoint construction,
$Y_i^\ast=Y_i^{\mathrm{conv}}=\min(\widetilde Y_i,C_i)$ and
$\delta_i^\ast=\delta_i^{\mathrm{conv}}=I(\widetilde Y_i\le C_i)$,
where $\widetilde Y_i$ is the right-endpoint-imputed documented event time and $C_i$ is the right-censoring time for subject $i$. To simplify notation in the proof, we use the superscript ``$^\ast$'' in place of ``$\mathrm{conv}$''.

Thus, the subscript ``true'' refers to the latent continuous-time PFS estimand, whereas the superscripts ``$\ast$'' and ``$\mathrm{conv}$'' refer to the conventional observed survival outcome used in standard survival analyses.

\runinhead{\textbf{Cox partial-likelihood score in the absence of tied event times.}}
We first recall the usual Cox partial-likelihood score using counting-process
notation based on the documented right-endpoint-imputed survival data
\citep{andersen1982cox}. Define the observed counting process and at-risk
indicator by $N_i^*(t)=I(Y_i^*\le t,\delta_i^*=1)$ and
$I_i^*(t)=I(Y_i^*\ge t)$.
Define the risk-set sums
\begin{align*}
S_n^{(0)}(\beta,t)
&=\sum_{j=1}^n I_j^*(t)\exp(\beta A_j)
=\sum_{j:Y_j^*\ge t}\exp(\beta A_j),\\
S_n^{(1)}(\beta,t)
&=\sum_{j=1}^n I_j^*(t)A_j\exp(\beta A_j)
=\sum_{j:Y_j^*\ge t}A_j\exp(\beta A_j).
\end{align*}
Then the Cox partial-likelihood score for \(\beta\) can be written as
\[
U_n(\beta)
=
\sum_{i=1}^n
\int
\left\{
A_i-
\frac{S_n^{(1)}(\beta,t)}{S_n^{(0)}(\beta,t)}
\right\}
dN_i^*(t).
\]

Since $N_i^*(t)$ jumps only at $Y_i^*$ when $\delta_i^*=1$,
$\int f_i(t)\,dN_i^*(t)=\delta_i^*f_i(Y_i^*)$. Taking
$f_i(t)=A_i-S_n^{(1)}(\beta,t)/S_n^{(0)}(\beta,t)$ gives
\begin{align*}
U_n(\beta)
&=
\sum_{i=1}^n
\delta_i^*
\left[
A_i-
\frac{S_n^{(1)}(\beta,Y_i^*)}{S_n^{(0)}(\beta,Y_i^*)}
\right]
=\sum_{i:\delta_i^*=1}
\left[
A_i-
\frac{
\sum_{j:Y_j^*\ge Y_i^*} A_j\exp(\beta A_j)
}{
\sum_{j:Y_j^*\ge Y_i^*}\exp(\beta A_j)
}
\right].
\end{align*}

Equivalently, for an event subject $i$ at time $t=Y_i^*$, let
$\mathcal R_n(t):=\{j:Y_j^*\ge t\}$ denote the risk set immediately before
$t$. The corresponding single-event Cox score contribution is
\begin{align}
    \label{eq:usual_Cox_score_with_no_ties}
    U_i(\beta)
=
A_i-
\frac{
\sum_{j\in\mathcal R_n(t)} A_j\exp(\beta A_j)
}{
\sum_{j\in\mathcal R_n(t)}\exp(\beta A_j)
}.
\end{align}

In the absence of tied event times, the maximum partial-likelihood estimator
\(\widehat\beta^{\mathrm{conv}}\) is obtained by solving $U_n(\beta)=\sum_{i:\delta_i^*=1}U_i(\beta)=0$. Further calculations for the asymptotic behavior of the maximum partial-likelihood estimator are available~\citep{lee2026asymptotic}.

\runinhead{\textbf{Cox partial-likelihood score in the presence of tied event times: Breslow-type aggregation.}}
In the present setting, right-endpoint imputation maps latent event times to scheduled assessment times. Consequently, multiple subjects may share the same documented event time. The Cox partial-likelihood score must therefore account for the grouping of observed events that occur at the same documented time.

Several approaches are available for handling tied event times in Cox regression, including the Breslow and Efron approximations \citep{breslow1974covariance,efron1977efficiency,therneau2000modeling}. In this proof, we adopt the Breslow-type aggregation of the Cox score for tied event times. Specifically, for a tied event time $t$, we sum the usual single-event Cox score contribution $U_i(\beta)$ in \eqref{eq:usual_Cox_score_with_no_ties} over all subjects with $Y_i^\ast=t$ and $\delta_i^\ast=1$, while using the same risk set $\mathcal R_n(t)=\{j:Y_j^\ast\ge t\}$ for each such event:
\begin{align}
\label{eq:Cox_score_under_Breslow}
U_{n,t}^{\mathrm{B}}(\beta)
:=
\sum_{i:Y_i^\ast=t,\delta_i^\ast=1} U_i(\beta)
=
\sum_{i:Y_i^\ast=t,\delta_i^\ast=1}
\left\{
A_i-
\frac{\sum_{j\in \mathcal R_n(t)} A_j\exp(\beta A_j)}
{\sum_{j\in \mathcal R_n(t)} \exp(\beta A_j)}
\right\}.
\end{align}

Here, the superscript ``$\mathrm{B}$'' in $U_{n,t}^{\mathrm{B}}$ stands for
``Breslow.'' Now, our goal is to simplify $U_{n,t}^{\mathrm{B}}(\beta)$ in \eqref{eq:Cox_score_under_Breslow} for our analytical purposes. To this end, we introduce the following notation.

Let $D_{an}(t)$ denote the number of documented events at time $t$ in cohort $a$, and let $R_{an}(t)$ denote the number of subjects in cohort $a$ who remain at risk immediately before $t$, where both quantities are defined using $(Y^\ast,\delta^\ast)$. Specifically,
\begin{align*}
    D_{1n}(t) &:= \sum_{i=1}^n I(A_i=1,Y_i^\ast=t,\delta_i^\ast=1),
    &\quad
    D_{0n}(t) &:= \sum_{i=1}^n I(A_i=0,Y_i^\ast=t,\delta_i^\ast=1), \\
    R_{1n}(t) &:= \sum_{i=1}^n I(A_i=1,Y_i^\ast\ge t),
    &\quad
    R_{0n}(t) &:= \sum_{i=1}^n I(A_i=0,Y_i^\ast\ge t).
\end{align*}
Define the corresponding total counts by
$D_n(t)=D_{0n}(t)+D_{1n}(t)$ and $R_n(t)=R_{0n}(t)+R_{1n}(t)$.
Thus, $D_n(t)$ is the total number of documented events at time $t$, and $R_n(t)$ is the total number of subjects at risk immediately before $t$.

We now rewrite $U_{n,t}^{\mathrm{B}}(\beta)$ in
\eqref{eq:Cox_score_under_Breslow} in terms of these event and risk-set counts.
Since $A_i$ is binary,
$\sum_{j\in\mathcal R_n(t)}\exp(\beta A_j)
=R_{0n}(t)+R_{1n}(t)\exp(\beta)$ and
$\sum_{j\in\mathcal R_n(t)}A_j\exp(\beta A_j)
=R_{1n}(t)\exp(\beta)$.
Therefore, the Cox-model expected proportion of event subjects from the clinical-trial (CT) cohort, conditional on the risk set at time $t$, is
\[
\bar A_n(\beta,t)
:=
\frac{\sum_{j\in \mathcal R_n(t)} A_j\exp(\beta A_j)}
{\sum_{j\in \mathcal R_n(t)} \exp(\beta A_j)}
=
\frac{R_{1n}(t)\exp(\beta)}
{R_{0n}(t)+R_{1n}(t)\exp(\beta)}.
\]

Finally, $U_{n,t}^{\mathrm{B}}(\beta)$ in \eqref{eq:Cox_score_under_Breslow} can be written as
\begin{align}
\label{eq:Cox_score_under_Breslow_simplified}
U_{n,t}^{\mathrm{B}}(\beta)
&=
\sum_{i:Y_i^\ast=t,\delta_i^\ast=1}
\{A_i-\bar A_n(\beta,t)\} =
\sum_{i:Y_i^\ast=t,\delta_i^\ast=1} A_i
-
\sum_{i:Y_i^\ast=t,\delta_i^\ast=1}
\bar A_n(\beta,t).
\end{align}

The first term in \eqref{eq:Cox_score_under_Breslow_simplified} is the number
of documented event subjects from the CT cohort at time $t$,
$\sum_{i:Y_i^\ast=t,\delta_i^\ast=1}A_i=D_{1n}(t)$.

The summand in the second term of \eqref{eq:Cox_score_under_Breslow_simplified}
is constant over the tied event subjects at time $t$ because
$\bar A_n(\beta,t)$ depends only on the risk set at time $t$. Since there are
$D_n(t)$ documented events at time $t$,
$\sum_{i:Y_i^*=t,\delta_i^*=1}\bar A_n(\beta,t)
=D_n(t)\bar A_n(\beta,t)$.

Therefore, $U_{n,t}^{\mathrm{B}}(\beta)$ in \eqref{eq:Cox_score_under_Breslow_simplified} can be further simplified as
\begin{align}
\label{eq:Cox_score_under_Breslow_simplified_final}
U_{n,t}^{\mathrm{B}}(\beta)
=
D_{1n}(t)
-
D_n(t)
\frac{R_{1n}(t)\exp(\beta)}
{R_{0n}(t)+R_{1n}(t)\exp(\beta)}.    
\end{align}

Summing \eqref{eq:Cox_score_under_Breslow_simplified_final} over the distinct documented event times with $D_n(t)>0$, the Cox partial-likelihood score based on the observed right-endpoint-imputed survival outcome $(Y^\ast,\delta^\ast)$ is
\begin{align}
\label{eq:Cox_score_with_ties}
U_n(\beta)
&=
\sum_t U_{n,t}^{\mathrm{B}}(\beta) =
\sum_t
\left[
D_{1n}(t)
-
D_n(t)
\frac{R_{1n}(t)\exp(\beta)}
{R_{0n}(t)+R_{1n}(t)\exp(\beta)}
\right].
\end{align}

The conventional maximum partial-likelihood estimator $\widehat\beta^{\mathrm{conv}}$ is obtained by solving the score equation
\begin{align*}
U_n(\widehat\beta^{\mathrm{conv}})=0.
\end{align*}
The corresponding conventional HR estimator is then
\begin{align*}
\widehat{\mathrm{HR}}^{\mathrm{conv}}
=
\exp(\widehat\beta^{\mathrm{conv}}).
\end{align*}
Thus, $\widehat{\mathrm{HR}}^{\mathrm{conv}}$ is the HR estimate that would be obtained in practice by fitting a Cox proportional hazards model to the observed right-endpoint-imputed survival data $(Y_i^\ast,\delta_i^\ast,A_i)$, $i=1,\ldots,n$.

\runinhead{\textbf{Population Cox partial-likelihood score.}}
So far, we have derived the closed-form expression for the finite-sample Cox score $U_n(\beta)$ in \eqref{eq:Cox_score_with_ties}, which is constructed from the empirical event counts and risk-set counts, $D_{an}(t)$ and $R_{an}(t)$, $a=0,1$, based on the observed right-endpoint-imputed survival data $(Y_i^\ast,\delta_i^\ast,A_i)$, $i=1,\ldots,n$. To study the large-sample behavior of $\widehat{\mathrm{HR}}^{\mathrm{conv}}$, or equivalently $\widehat\beta^{\mathrm{conv}}$, we consider the limiting score as the sample size $n$ tends to infinity. Here, $n$ denotes the total number of subjects across the CT and real-world (RW) cohorts. To this end, we define the population Cox score as the probability limit of the normalized empirical score $n^{-1}U_n(\beta)$.

We introduce the population counterparts of $D_{an}(t)$ and $R_{an}(t)$, $a=0,1$, as follows:
\begin{align}
\label{eq:population_event_probs}
d_1(t)&:=P(A=1,Y^\ast=t,\delta^\ast=1),
&
d_0(t)&:=P(A=0,Y^\ast=t,\delta^\ast=1),
\\
\label{eq:population_risk_probs}
r_1(t)&:=P(A=1,Y^\ast\ge t),
&
r_0(t)&:=P(A=0,Y^\ast\ge t).
\end{align}
We also define $d(t)=d_0(t)+d_1(t)$. Here, $d_a(t)$ is the population probability of an observed event at time $t$ in cohort $a$, whereas $r_a(t)$ is the population probability of being in cohort $a$ and remaining at risk immediately before $t$.

By the law of large numbers, for each distinct documented event time $t$,
\begin{align}
\label{eq:event_risk_count_limits}
\frac{D_{an}(t)}{n}\overset{p}{\longrightarrow} d_a(t),
\qquad
\frac{R_{an}(t)}{n}\overset{p}{\longrightarrow} r_a(t),
\qquad a=0,1.
\end{align}
Here, $\overset{p}{\longrightarrow}$ denotes convergence in probability. 

Substituting \eqref{eq:event_risk_count_limits} into the normalized version of
$U_n(\beta)$ in \eqref{eq:Cox_score_with_ties} gives
$n^{-1}U_n(\beta)\overset{p}{\longrightarrow}u(\beta)$, where
\begin{align}
\label{eq:population_Cox_score}
u(\beta)
=
\sum_t
\left[
d_1(t)
-
d(t)
\frac{r_1(t)\exp(\beta)}
{r_0(t)+r_1(t)\exp(\beta)}
\right],
\end{align}
with the summation taken over distinct documented event times satisfying $d(t)>0$.

Let $\beta_{\mathrm{pop}}^{\mathrm{conv}}$ solve
$u(\beta_{\mathrm{pop}}^{\mathrm{conv}})=0$. Under standard regularity
conditions for the Cox partial likelihood,
$\log\{\widehat{\mathrm{HR}}^{\mathrm{conv}}\}
=\widehat\beta^{\mathrm{conv}}
\overset{p}{\longrightarrow}\beta_{\mathrm{pop}}^{\mathrm{conv}}$.

It is important to distinguish $\beta_{\mathrm{pop}}^{\mathrm{conv}}$ from the latent target parameter $\beta_{\mathrm{true}}=\log(\mathrm{HR}_{\mathrm{true}})$. The quantity $\beta_{\mathrm{true}}$ is defined on the latent continuous-time PFS scale, whereas $\beta_{\mathrm{pop}}^{\mathrm{conv}}$ is the population limit of the Cox log-HR estimator obtained after applying conventional right-endpoint imputation and censoring. Thus, $\beta_{\mathrm{pop}}^{\mathrm{conv}}$, or equivalently $\mathrm{HR}_{\mathrm{pop}}^{\mathrm{conv}}=\exp(\beta_{\mathrm{pop}}^{\mathrm{conv}})$, is the large-sample estimand targeted by the conventional Cox analysis of $(Y^\ast,\delta^\ast,A)$.

The proof proceeds as follows. To show that $\widehat{\mathrm{HR}}^{\mathrm{conv}}$ need not be consistent for $\mathrm{HR}_{\mathrm{true}}=1$, it suffices to show that $u(0)\ne0$ under a valid data-generating configuration. This will be proved in part (i), where the required mild nondegeneracy and follow-up conditions are stated explicitly. Conversely, under a common assessment schedule, if $u(0)=0$ and the population score equation has a unique solution, then $\beta_{\mathrm{pop}}^{\mathrm{conv}}=0$ and $\widehat{\mathrm{HR}}^{\mathrm{conv}}\overset{p}{\longrightarrow}1$. This will prove part (ii).

\runinhead{\textbf{Proof of (i).}}
Assume that the CT cohort is assessed every $\tau$ time units,
whereas the RW cohort is assessed every $2\tau$ time units. Let
$q=1-p$ and let $G(t)=P(C\ge t)$ denote the common censoring survival function.
By C4, $C$ is independent of $(Y,A)$ and has the same distribution in the two
cohorts.

\begin{figure}[htbp]
    \centering
    \includegraphics[width=0.9\linewidth]{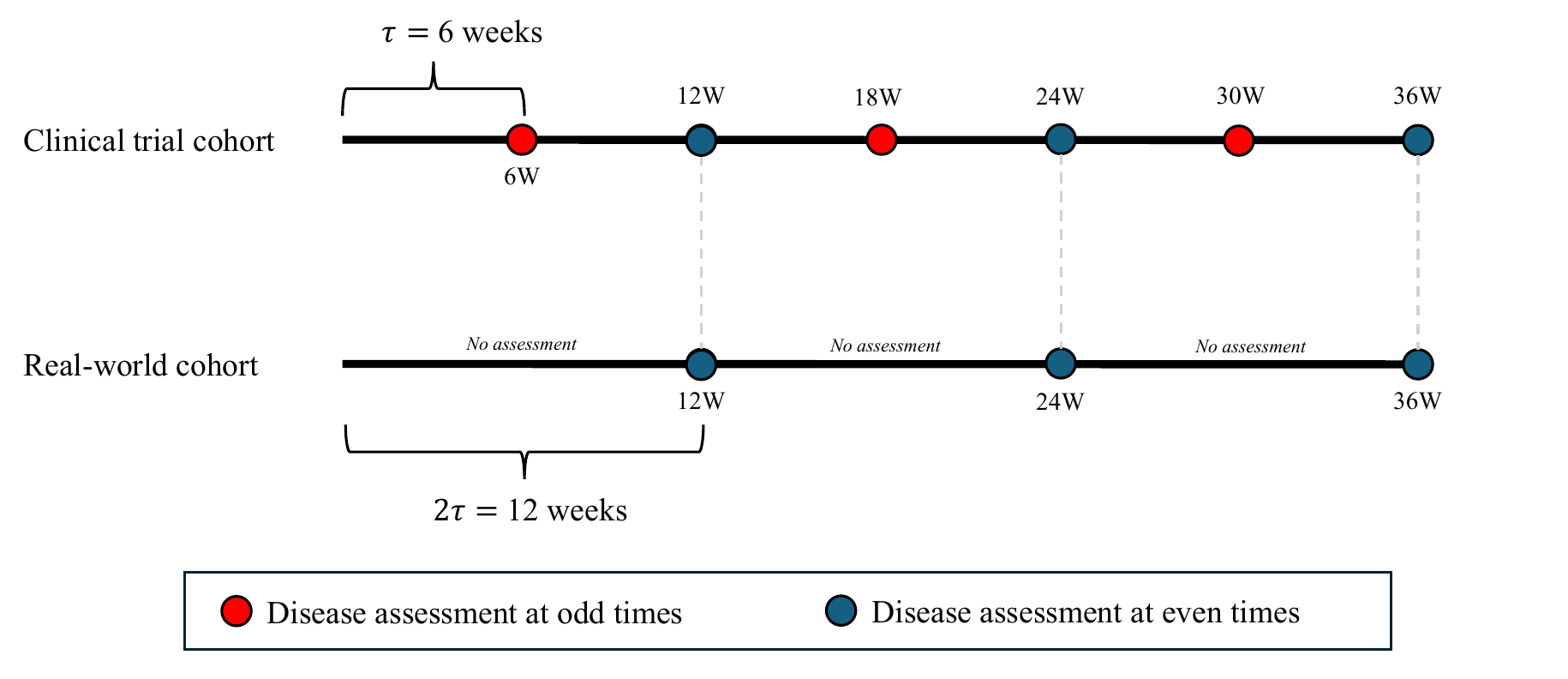}
    \caption{Illustration of the mismatched DASs used in the proof of part (i). The CT cohort is assessed every $\tau$ time units, whereas the RW cohort is assessed every $2\tau$ time units. Red points indicate assessment times that occur only in the CT cohort, and blue points indicate assessment times shared by both cohorts.}
    \label{fig:Proof_i_DAS}
\end{figure}

Figure~\ref{fig:Proof_i_DAS} illustrates this setting, in which the disease
assessment schedule (DAS) differs by cohort: the CT cohort is
assessed at both odd and even multiples of $\tau$, corresponding, for example,
to assessments every 6 weeks (Q6W), whereas the RW cohort is assessed only at even
multiples of $\tau$, corresponding to every 12 weeks (Q12W). Thus, times
$(2k-1)\tau$ are CT-only assessment times, while times $2k\tau$ are
common assessment times for both cohorts.

For each $k\ge 1$, define the latent PFS survival probabilities at the three grid points $(2k-2)\tau$, $(2k-1)\tau$, and $2k\tau$ as
\begin{align*}
a_k &= P\{Y>(2k-2)\tau\}=S((2k-2)\tau),\\
b_k &= P\{Y>(2k-1)\tau\}=S((2k-1)\tau),\\
c_k &= P\{Y>2k\tau\}=S(2k\tau).
\end{align*}
Since $S (t) = P(Y > t)$ is nonincreasing, $a_k\ge b_k\ge c_k$.

First consider the odd time $t=(2k-1)\tau$, corresponding to the red dots in Figure~\ref{fig:Proof_i_DAS}. By the population event-probability definition in \eqref{eq:population_event_probs}, which is defined in terms of the observed conventional outcome $Y^\ast$, we start from
\[
d_1((2k-1)\tau)
=
P(A=1,Y^\ast=(2k-1)\tau,\delta^\ast=1).
\]
Our goal is to express this observed event probability in terms of the latent continuous-time PFS survival probabilities $a_k$, $b_k$, and $c_k$, together with the censoring survival function $G$.

For a CT subject, the assessment interval is $\tau$. Hence, an observed documented event occurs at $(2k-1)\tau$ if and only if the latent event time satisfies $(2k-2)\tau<Y\le (2k-1)\tau$ and the subject is not censored before $(2k-1)\tau$. Therefore,
\begin{align}
\label{eq:d1_odd}
d_1((2k-1)\tau)
&=
P\{A=1,(2k-2)\tau<Y\le (2k-1)\tau,C\ge (2k-1)\tau\} \notag \\
&=
P(A=1)P\{(2k-2)\tau<Y\le (2k-1)\tau\}P\{C\ge (2k-1)\tau\} \notag \\
&=
p\{S((2k-2)\tau)-S((2k-1)\tau)\}G((2k-1)\tau) \notag \\
&=
p(a_k-b_k)G((2k-1)\tau),
\end{align}
where $G(t)=P(C\ge t)$ denotes the common censoring survival function. Here, the second equality uses the independence of the censoring time $C$ from $(Y,A)$ under C4 and the fact that the latent PFS distribution is common across cohorts under C1. The third equality uses $P(A=1)=p$, $P\{(2k-2)\tau<Y\le(2k-1)\tau\}=S((2k-2)\tau)-S((2k-1)\tau)$, and the definition of $G$.

On the other hand, $(2k-1)\tau$ is not an RW assessment time when the RW cohort is assessed every $2\tau$ time units. Thus, an RW subject cannot have a documented event at this time, and by \eqref{eq:population_event_probs},
\begin{align}
\label{eq:d0_odd}
d_0((2k-1)\tau)
&=
P(A=0,Y^\ast=(2k-1)\tau,\delta^\ast=1) =0.
\end{align}

The risk-set probabilities immediately before $(2k-1)\tau$ are obtained from \eqref{eq:population_risk_probs}. For the CT cohort,
\begin{align}
\label{eq:r1_odd}
r_1((2k-1)\tau)
&=
P(A=1,Y^\ast\ge (2k-1)\tau) \notag \\
&=
P(A=1,\widetilde Y\ge (2k-1)\tau,C\ge (2k-1)\tau) \notag \\
&=
P(A=1,Y>(2k-2)\tau,C\ge (2k-1)\tau) \notag \\
&=
P(A=1)P\{Y>(2k-2)\tau\}P\{C\ge (2k-1)\tau\} \notag \\
&=
pa_kG((2k-1)\tau).
\end{align}
Here, the third equality uses the fact that, for a CT subject assessed every $\tau$ time units, being at risk immediately before $(2k-1)\tau$ means that the documented event time has not occurred before $(2k-1)\tau$. This is equivalent to $\widetilde Y\ge (2k-1)\tau$, which, under right-endpoint imputation, is equivalent to $Y>(2k-2)\tau$. The fourth equality uses the independence of $C$ from $(Y,A)$ under C4, together with $P(A=1)=p$ and $P\{Y>(2k-2)\tau\}=a_k$.

Similarly, for the RW cohort,
\begin{align}
\label{eq:r0_odd}
r_0((2k-1)\tau)
&=
P(A=0,Y^\ast\ge (2k-1)\tau) \notag \\
&=
P(A=0,\widetilde Y\ge (2k-1)\tau,C\ge (2k-1)\tau) \notag \\
&=
P(A=0,Y>(2k-2)\tau,C\ge (2k-1)\tau) \notag \\
&=
P(A=0)P\{Y>(2k-2)\tau\}P\{C\ge (2k-1)\tau\} \notag \\
&=
qa_kG((2k-1)\tau),
\end{align}
where $q=1-p$.

Thus, evaluating the time-specific contribution in \eqref{eq:population_Cox_score} at $t=(2k-1)\tau$ and $\beta=0$ gives
\begin{align}
\label{eq:u_odd}
u_{(2k-1)\tau}(0)
&=
d_1((2k-1)\tau)
-
d((2k-1)\tau)
\frac{r_1((2k-1)\tau)}
{r_0((2k-1)\tau)+r_1((2k-1)\tau)}
 \\
\notag
&=
p(a_k-b_k)G((2k-1)\tau)\\
\notag
&\quad -
p(a_k-b_k)G((2k-1)\tau)
\frac{pa_kG((2k-1)\tau)}
{qa_kG((2k-1)\tau)+pa_kG((2k-1)\tau)}.
\end{align}
Here, we used \eqref{eq:d1_odd}, \eqref{eq:d0_odd}, \eqref{eq:r1_odd}, and \eqref{eq:r0_odd}, so that
$d((2k-1)\tau)=d_1((2k-1)\tau)+d_0((2k-1)\tau)=p(a_k-b_k)G((2k-1)\tau)$.

Since $p+q=1$, the ratio in \eqref{eq:u_odd} simplifies as
\[
\frac{pa_kG((2k-1)\tau)}
{qa_kG((2k-1)\tau)+pa_kG((2k-1)\tau)}
=
\frac{pa_kG((2k-1)\tau)}
{(p+q)a_kG((2k-1)\tau)}
=
p.
\]

Therefore, we obtain the following closed-form expression for the time-specific population score contribution in \eqref{eq:population_Cox_score}, evaluated at the odd assessment time and at the null value $\beta=0$:
\begin{align}
\nonumber
u_{(2k-1)\tau}(0)
&=
p(a_k-b_k)G((2k-1)\tau)
-
p^2(a_k-b_k)G((2k-1)\tau)\\
\label{eq:closed_form_u_odd}
&=
pq(a_k-b_k)G((2k-1)\tau).    
\end{align}

Next consider the even time $t=2k\tau$, corresponding to the blue dots in Figure~\ref{fig:Proof_i_DAS}. At this time, both cohorts are assessed. For a CT subject, an observed documented event occurs at $2k\tau$ if and only if
\[
(2k-1)\tau<Y\le 2k\tau
\quad\text{and}\quad
C\ge 2k\tau.
\]
For an RW subject, an observed documented event occurs at $2k\tau$ if and only if
\[
(2k-2)\tau<Y\le 2k\tau
\quad\text{and}\quad
C\ge 2k\tau.
\]

Thus, accounting for censoring and using the same calculation as in the derivation of the odd-time event probabilities, we obtain
\[
d_1(2k\tau)=p(b_k-c_k)G(2k\tau),
\qquad
d_0(2k\tau)=q(a_k-c_k)G(2k\tau).
\]

The corresponding risk-set probabilities are obtained from \eqref{eq:population_risk_probs}. For the CT cohort,
\begin{align*}
r_1(2k\tau)
&=
P(A=1,Y^\ast\ge 2k\tau) \\
&=
P(A=1,\widetilde Y\ge 2k\tau,C\ge 2k\tau) \\
&=
P(A=1,Y>(2k-1)\tau,C\ge 2k\tau) \\
&=
P(A=1)P\{Y>(2k-1)\tau\}P\{C\ge 2k\tau\} \\
&=
pb_kG(2k\tau).
\end{align*}
For the RW cohort,
\begin{align*}
r_0(2k\tau)
&=
P(A=0,Y^\ast\ge 2k\tau) \\
&=
P(A=0,\widetilde Y\ge 2k\tau,C\ge 2k\tau) \\
&=
P(A=0,Y>(2k-2)\tau,C\ge 2k\tau) \\
&=
P(A=0)P\{Y>(2k-2)\tau\}P\{C\ge 2k\tau\} \\
&=
qa_kG(2k\tau).
\end{align*}
Here, the difference between $b_k$ and $a_k$ reflects the mismatch in assessment schedules. At time $2k\tau$, the CT cohort has already had an intervening assessment at $(2k-1)\tau$, whereas the RW cohort has not. Therefore, CT subjects with latent event times in $((2k-2)\tau,(2k-1)\tau]$ have already been removed from the risk set at $(2k-1)\tau$, while RW subjects with latent event times in the same interval remain at risk until the next RW assessment time $2k\tau$. This is why $r_1(2k\tau)$ involves $b_k=P\{Y>(2k-1)\tau\}$, whereas $r_0(2k\tau)$ involves $a_k=P\{Y>(2k-2)\tau\}$.

Therefore, the time-specific population score contribution in \eqref{eq:population_Cox_score}, evaluated at the even assessment time and at the null value $\beta=0$, is
\begin{align}
\nonumber
u_{2k\tau}(0)
&=
p(b_k-c_k)G(2k\tau)
-
\{p(b_k-c_k)+q(a_k-c_k)\}G(2k\tau)
\frac{pb_kG(2k\tau)}
{qa_kG(2k\tau)+pb_kG(2k\tau)} \\
\nonumber
&=
p(b_k-c_k)G(2k\tau)
-
\{p(b_k-c_k)+q(a_k-c_k)\}G(2k\tau)
\frac{pb_k}{qa_k+pb_k} \\
\nonumber
&=
G(2k\tau)
\left[
p(b_k-c_k)
-
\frac{pb_k\{p(b_k-c_k)+q(a_k-c_k)\}}{qa_k+pb_k}
\right] \\
\nonumber
&=
\frac{pG(2k\tau)}{qa_k+pb_k}
\left[
(b_k-c_k)(qa_k+pb_k)
-
b_k\{p(b_k-c_k)+q(a_k-c_k)\}
\right] \\
\nonumber
&=
\frac{pG(2k\tau)}{qa_k+pb_k}
\left[
q a_k b_k-q a_k c_k+p b_k^2-p b_k c_k
-
p b_k^2+p b_k c_k-q a_k b_k+q b_k c_k
\right] \\
\nonumber
&=
\frac{pG(2k\tau)}{qa_k+pb_k}
\left[
-q a_k c_k+q b_k c_k
\right] \\
\label{eq:closed_form_u_even}
&=
-\frac{pqc_k(a_k-b_k)G(2k\tau)}
{qa_k+pb_k}.
\end{align}

Combining the odd- and even-time contributions (\eqref{eq:closed_form_u_odd}--\eqref{eq:closed_form_u_even}) in the $k$th pair gives
\begin{align}
\nonumber
u_{(2k-1)\tau}(0)+u_{2k\tau}(0)
&=
pq(a_k-b_k)G((2k-1)\tau)
-
\frac{pqc_k(a_k-b_k)G(2k\tau)}{qa_k+pb_k}
\\
\label{eq:pairwise_contribution}
&=
pq(a_k-b_k)
\left[
G((2k-1)\tau)
-
\frac{c_kG(2k\tau)}{qa_k+pb_k}
\right].
\end{align}
We now show that each pairwise contribution in
\eqref{eq:pairwise_contribution} is nonnegative. Since $a_k\ge b_k\ge c_k$
and $q=1-p\in(0,1)$, $qa_k+pb_k$ is a weighted average of $a_k$ and
$b_k$, so $qa_k+pb_k\ge c_k$ and
$0\le c_k/(qa_k+pb_k)\le1$. Because $G(t)=P(C\ge t)$ is nonincreasing,
$G((2k-1)\tau)\ge G(2k\tau)$, and therefore
$c_kG(2k\tau)/(qa_k+pb_k)\le G(2k\tau)\le G((2k-1)\tau)$.
Thus, $u_{(2k-1)\tau}(0)+u_{2k\tau}(0)\ge0$ for every $k\ge1$.

We now impose mild nondegeneracy and follow-up conditions. Suppose that, for at least one $k$,
\begin{equation*}
\label{eq:mild_condition_star}
P\{(2k-2)\tau<Y\le (2k-1)\tau\}>0
\quad\text{and}\quad
G((2k-1)\tau)>0.
\tag{$\star$}
\end{equation*}
The first condition in \eqref{eq:mild_condition_star} means that there is a positive probability of a latent PFS event occurring in the interval $((2k-2)\tau,(2k-1)\tau]$, which is an interval assessed by the CT cohort but not by the RW cohort. The second condition means that subjects have positive probability of remaining uncensored until the corresponding CT assessment time $(2k-1)\tau$. Together, these conditions ensure that at least one CT-only assessment time contributes nontrivially to the population Cox score. Because \eqref{eq:mild_condition_star} is required to hold only for at least one value of $k$, it is a mild nondegeneracy and sufficient-follow-up condition.

For any $k$ satisfying \eqref{eq:mild_condition_star},
$a_k-b_k=P\{(2k-2)\tau<Y\le(2k-1)\tau\}>0$, so
$u_{(2k-1)\tau}(0)=pq(a_k-b_k)G((2k-1)\tau)>0$. Moreover,
$qa_k+pb_k>c_k$, and monotonicity of $G$ gives
$c_kG(2k\tau)/(qa_k+pb_k)\le\{c_k/(qa_k+pb_k)\}G((2k-1)\tau)<G((2k-1)\tau)$,
because $G((2k-1)\tau)>0$.
Hence, the corresponding pairwise contribution is strictly positive, all
others are nonnegative, and $u(0)>0$.

Thus, under \eqref{eq:mild_condition_star}, the latent null value
$\beta_{\mathrm{true}}=0$ does not solve the population score equation.
Because the Cox partial log-likelihood is concave, $u(\beta)$ is
nonincreasing, so $u(0)>0$ implies
$\beta_{\mathrm{pop}}^{\mathrm{conv}}>\beta_{\mathrm{true}}=0$.
Standard consistency \citep{cox1975partial,andersen1982cox,tsiatis1981large}
and continuous mapping then give
$\log\{\widehat{\mathrm{HR}}^{\mathrm{conv}}\}
=\widehat\beta^{\mathrm{conv}}\overset{p}{\longrightarrow}
\beta_{\mathrm{pop}}^{\mathrm{conv}}>0$ and
$\widehat{\mathrm{HR}}^{\mathrm{conv}}\overset{p}{\longrightarrow}
\exp(\beta_{\mathrm{pop}}^{\mathrm{conv}})>\mathrm{HR}_{\mathrm{true}}=1$.

To summarize, although the true latent HR is $\mathrm{HR}_{\mathrm{true}}=1$, under the data-generating configuration considered above, including condition~\eqref{eq:mild_condition_star}, the conventional right-endpoint Cox analysis converges to an HR larger than one when the CT cohort is assessed every $\tau$ time units and the RW cohort is assessed every $2\tau$ time units. Therefore, $\widehat{\mathrm{HR}}^{\mathrm{conv}}$ need not be consistent for $\mathrm{HR}_{\mathrm{true}}=1$.

\runinhead{\textbf{Proof of (ii).}}
Now suppose that both cohorts follow the same assessment schedule, with assessments every $\tau$ time units. Let $q=1-p$. Under this common assessment schedule, the possible documented event times are $\tau,2\tau,3\tau,\ldots$. 

\begin{figure}[htbp]
    \centering
    \includegraphics[width=0.9\linewidth]{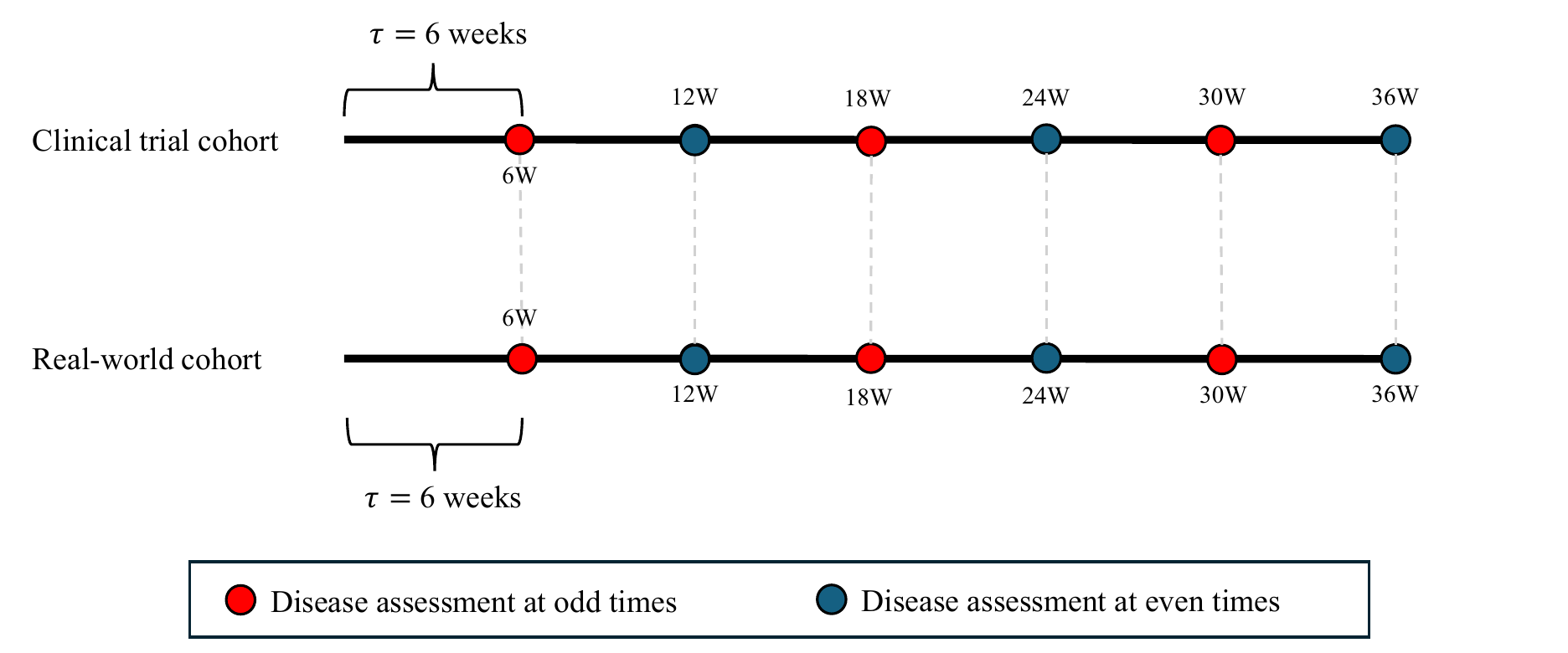}
    \caption{Illustration of the setting in part (ii), where both the CT cohort and the RW cohort follow the same assessment schedule, with assessments every $\tau$ time units. Hence, all documented event times $j\tau$ are common assessment times shared by both cohorts.}
    \label{fig:Proof_ii_DAS}
\end{figure}

Figure~\ref{fig:Proof_ii_DAS} illustrates this setting: both the CT and RW cohorts are assessed at the same times, namely at each multiple of $\tau$ (e.g., Q6W in both cohorts). Therefore, every documented event time $j\tau$ is a common assessment time shared by both cohorts, and there are no cohort-specific assessment times. This symmetry is the key difference from part (i), and it implies that the conventional right-endpoint-imputation rule is applied identically in the two cohorts.

For each $j\ge1$, define
$s_{j-1}=P\{Y>(j-1)\tau\}=S((j-1)\tau)$,
$s_j=P\{Y>j\tau\}=S(j\tau)$, and
$G_j=P(C\ge j\tau)=G(j\tau)$.
Since both cohorts follow the same assessment schedule, an observed documented event occurs at $j\tau$ if and only if $(j-1)\tau<Y\le j\tau$ and $C\ge j\tau$.

By \eqref{eq:population_event_probs}, the event probabilities at time $j\tau$ are
\begin{align*}
d_1(j\tau)
&=
P(A=1,Y^\ast=j\tau,\delta^\ast=1) \notag \\
&=
P\{A=1,(j-1)\tau<Y\le j\tau,C\ge j\tau\} \notag \\
&=
p\{S((j-1)\tau)-S(j\tau)\}G(j\tau) \notag \\
&=
p(s_{j-1}-s_j)G_j,
\end{align*}
and similarly
\begin{align*}
d_0(j\tau)
&=
P(A=0,Y^\ast=j\tau,\delta^\ast=1) \notag \\
&=
q(s_{j-1}-s_j)G_j.
\end{align*}
Therefore,
\begin{align*}
d(j\tau)
=
d_0(j\tau)+d_1(j\tau)
=
(s_{j-1}-s_j)G_j.
\end{align*}

Next, by \eqref{eq:population_risk_probs}, the risk-set probabilities immediately before $j\tau$ are
\begin{align*}
r_1(j\tau)
&=
P(A=1,Y^\ast\ge j\tau) \notag \\
&=
P(A=1,\widetilde Y\ge j\tau,C\ge j\tau) \notag \\
&=
P(A=1,Y>(j-1)\tau,C\ge j\tau) \notag \\
&=
pS((j-1)\tau)G(j\tau) \notag \\
&=
ps_{j-1}G_j,
\end{align*}
and
\begin{align*}
r_0(j\tau)
&=
P(A=0,Y^\ast\ge j\tau) \notag \\
&=
qS((j-1)\tau)G(j\tau) \notag \\
&=
qs_{j-1}G_j.
\end{align*}

Here, the equivalence between $\widetilde Y\ge j\tau$ and $Y>(j-1)\tau$ follows from the common right-endpoint imputation rule $\widetilde Y=\tau\lceil Y/\tau\rceil$.

One should note that, apart from the limiting cohort proportions $p$ and $q$, the event and risk-set probabilities have the same structure in the CT and RW cohorts. This is because both cohorts follow the same assessment schedule and share the same latent PFS distribution and censoring distribution. Consequently, the conventional right-endpoint-imputation rule induces the same observed event-time and risk-set structure in both cohorts.

Evaluating the time-specific contribution to $u(\beta)$ in \eqref{eq:population_Cox_score} at $t=j\tau$ and $\beta=0$ gives
\begin{align}
\label{eq:u_same}
u_{j\tau}(0)
&=
d_1(j\tau)
-
d(j\tau)
\frac{r_1(j\tau)}
{r_0(j\tau)+r_1(j\tau)} \notag \\
&=
p(s_{j-1}-s_j)G_j
-
(s_{j-1}-s_j)G_j
\frac{ps_{j-1}G_j}
{qs_{j-1}G_j+ps_{j-1}G_j}.
\end{align}
Since $p+q=1$, the ratio in \eqref{eq:u_same} equals
$ps_{j-1}G_j/\{qs_{j-1}G_j+ps_{j-1}G_j\}=p$. Therefore,
$u_{j\tau}(0)=p(s_{j-1}-s_j)G_j-p(s_{j-1}-s_j)G_j=0$, and hence
$u(0)=\sum_j u_{j\tau}(0)=0$.

Therefore, the latent null value $\beta_{\mathrm{true}}=0$ solves the
population score equation. This contrasts with part (i), where different
assessment schedules generally shift the population score away from zero. No
additional nondegeneracy or follow-up condition is needed beyond the common
schedule and the regularity conditions stated above. Under uniqueness,
$\beta_{\mathrm{pop}}^{\mathrm{conv}}=0$; standard consistency and continuous
mapping then give
$\widehat\beta^{\mathrm{conv}}\overset{p}{\longrightarrow}0$ and
$\widehat{\mathrm{HR}}^{\mathrm{conv}}\overset{p}{\longrightarrow}
\mathrm{HR}_{\mathrm{true}}=1$.

To summarize, when both cohorts follow the same assessment schedule, conventional right-endpoint imputation applies the same documentation rule to both cohorts and does not induce a spurious source effect under the latent null. Therefore, $\widehat{\mathrm{HR}}^{\mathrm{conv}}$ is consistent for $\mathrm{HR}_{\mathrm{true}}=1$.

\section{Numerical validation of the Stan implementation for the 5-PEM}
\label{sec:stan-pem-code}
We assess parameter recovery for the Bayesian piecewise exponential model with five hazard intervals (5-PEM) fitted in \texttt{Stan}
using interval-censored time to progression (TTP) data generated from a known
5-PEM. The same likelihood and prior are used to fit the separate loss to
follow-up (LOF) model. In the simulation experiments, posterior hazard draws
are used to impute latent component times within their observed intervals
before harmonization to the target assessment schedule.

\subsection{Fully Bayesian inference under a 5-PEM}
\label{subsec:bayesian-5pem-validation}

We prespecify the cutpoints
$(\kappa_0,\ldots,\kappa_5)=(0,12,24,36,48,\infty)$ and use the
data-generating hazard vector
$\boldsymbol\lambda_T^{\mathrm{true}}=(0.04,0.06,0.03,0.05,0.02)^\top$.
For a generic parameter vector
$\boldsymbol\lambda_T=(\lambda_{T1},\ldots,\lambda_{T5})^\top$, the hazard is
constant within each interval:
$h_T(t)=\lambda_{Tk}$ for $\kappa_{k-1}\leq t<\kappa_k$,
$k=1,\ldots,5$.
For notational simplicity, dependence on $\boldsymbol\lambda_T$ is suppressed
in the cumulative hazard and survival function below. The cumulative hazard
$H_T(t)=\int_0^t h_T(u)\,du$ is
\begingroup
\small
\setlength{\arraycolsep}{3pt}
\[
H_T(t)=
\begin{cases}
\lambda_{T1}(t-\kappa_0),
& \kappa_0\leq t<\kappa_1,\\[2pt]

\lambda_{T1}(\kappa_1-\kappa_0)
+\lambda_{T2}(t-\kappa_1),
& \kappa_1\leq t<\kappa_2,\\[2pt]

\lambda_{T1}(\kappa_1-\kappa_0)
+\lambda_{T2}(\kappa_2-\kappa_1)
+\lambda_{T3}(t-\kappa_2),
& \kappa_2\leq t<\kappa_3,\\[2pt]

\lambda_{T1}(\kappa_1-\kappa_0)
+\lambda_{T2}(\kappa_2-\kappa_1)
+\lambda_{T3}(\kappa_3-\kappa_2)
+\lambda_{T4}(t-\kappa_3),
& \kappa_3\leq t<\kappa_4,\\[2pt]

\begin{aligned}
&\lambda_{T1}(\kappa_1-\kappa_0)
+\lambda_{T2}(\kappa_2-\kappa_1)
+\lambda_{T3}(\kappa_3-\kappa_2)
+\lambda_{T4}(\kappa_4-\kappa_3)
+\lambda_{T5}(t-\kappa_4),
\end{aligned}
& t\geq\kappa_4.
\end{cases}
\]
\endgroup

The corresponding survival function, $S_T(t)=\exp\{-H_T(t)\}$, is
\begingroup
\small
\setlength{\arraycolsep}{3pt}
\[
S_T(t)=
\begin{cases}
\exp\!\left\{-\lambda_{T1}(t-\kappa_0)\right\},
& \kappa_0\leq t<\kappa_1,\\[3pt]

\exp\!\left\{
-\lambda_{T1}(\kappa_1-\kappa_0)
-\lambda_{T2}(t-\kappa_1)
\right\},
& \kappa_1\leq t<\kappa_2,\\[3pt]

\exp\!\left\{
-\lambda_{T1}(\kappa_1-\kappa_0)
-\lambda_{T2}(\kappa_2-\kappa_1)
-\lambda_{T3}(t-\kappa_2)
\right\},
& \kappa_2\leq t<\kappa_3,\\[3pt]

\exp\!\left\{
-\lambda_{T1}(\kappa_1-\kappa_0)
-\lambda_{T2}(\kappa_2-\kappa_1)
-\lambda_{T3}(\kappa_3-\kappa_2)
-\lambda_{T4}(t-\kappa_3)
\right\},
& \kappa_3\leq t<\kappa_4,\\[3pt]

\begin{aligned}
\exp\!\bigl\{&
-\lambda_{T1}(\kappa_1-\kappa_0)
-\lambda_{T2}(\kappa_2-\kappa_1)
-\lambda_{T3}(\kappa_3-\kappa_2)
-\lambda_{T4}(\kappa_4-\kappa_3)
-\lambda_{T5}(t-\kappa_4)
\bigr\},
\end{aligned}
& t\geq\kappa_4.
\end{cases}
\]
\endgroup

\begin{figure}[htbp]
    \centering
    \includegraphics[width=\linewidth]{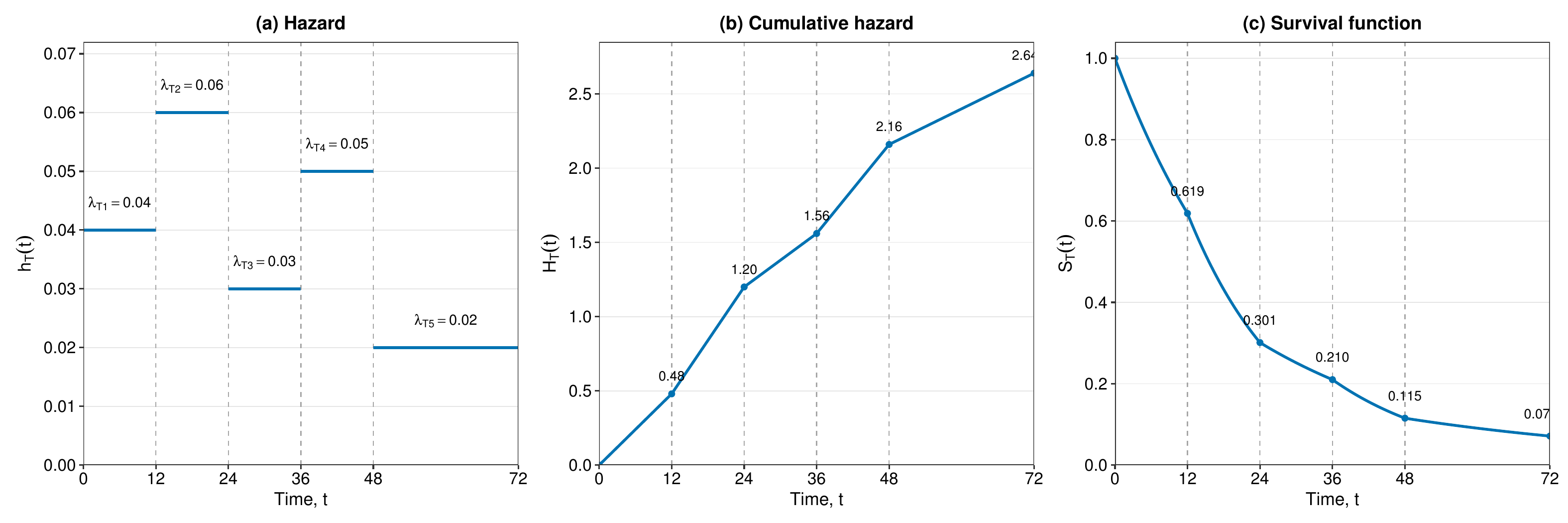}
    \caption{Hazard, cumulative hazard, and survival functions induced by the
    5-PEM with cutpoints
    $(\kappa_0,\ldots,\kappa_5)=(0,12,24,36,48,\infty)$ and data-generating
    hazards
    $\boldsymbol\lambda_T^{\mathrm{true}}
    =(0.04,0.06,0.03,0.05,0.02)^\top$.
    Panel~(a) shows the piecewise-constant hazard $h_T(t)$;
    panel~(b) shows the continuous piecewise-linear cumulative hazard
    $H_T(t)=\int_0^t h_T(u)\,du$; and panel~(c) shows the corresponding
    survival function $S_T(t)=\exp\{-H_T(t)\}$. The vertical dashed lines mark
    the internal cutpoints $\kappa_1,\ldots,\kappa_4$.}
    \label{fig:specified_5PEM_functions}
\end{figure}

Figure~\ref{fig:specified_5PEM_functions} displays these functions at the
data-generating parameter values.

We generate latent TTP times by inverse-transform sampling. Under the survival
model above, the transformed event time $H_T(T_i)$ follows a unit-rate
exponential distribution. Accordingly, for each subject we draw
$E_i$ independently from $\operatorname{Exp}(1)$ and set
$T_i=H_T^{-1}(E_i)$.

The inverse is available analytically because $H_T(t)$ is continuous,
strictly increasing, and piecewise linear under the positive hazard values
specified above.

We then coarsen the latent times according to scheduled assessments at
$v_j=6j$, $j=0,\ldots,12$. If $T_i\leq72$, let
$j_i=\min\{j\in\{1,\ldots,12\}:T_i\leq v_j\}$ and record the observed interval
$(L_i^T,R_i^T]=(v_{j_i-1},v_{j_i}]$. Thus, an event occurring before the first
assessment produces a left-censored observation $(0,6]$, whereas an event
occurring between two subsequent assessments produces an interval-censored
observation. If $T_i>72$, the subject is administratively right censored and
we record $(L_i^T,R_i^T]=(72,\infty)$. The generated data therefore reproduce
the left-, interval-, and right-censoring structure of the TTP data used in the
imputation model.

Let
$\mathbf t_{\mathrm{obs}}=\{(L_i^T,R_i^T]\}_{i=1}^{n}$, and let
$\delta_i^{L}$, $\delta_i^{I}$, and $\delta_i^{R}$ indicate left, interval,
and right censoring, respectively, with
$\delta_i^{L}+\delta_i^{I}+\delta_i^{R}=1$. The observed-data likelihood is
\begin{align*}
L_T(\boldsymbol\lambda_T;\mathbf t_{\mathrm{obs}})
=\prod_{i=1}^{n}
&\left\{
  1-S_T(R_i^T\mid\boldsymbol\lambda_T)
\right\}^{\delta_i^{L}}
\left\{
  S_T(L_i^T\mid\boldsymbol\lambda_T)
  -S_T(R_i^T\mid\boldsymbol\lambda_T)
\right\}^{\delta_i^{I}}
\left\{
  S_T(L_i^T\mid\boldsymbol\lambda_T)
\right\}^{\delta_i^{R}}.
\end{align*}

Equivalently, all three censoring types can be represented by
$T_i\in(L_i^T,R_i^T]$, where $L_i^T=0$ for a left-censored observation and
$R_i^T=\infty$ for a right-censored observation. Under the conventions
$S_T(0\mid\boldsymbol\lambda_T)=1$ and
$S_T(\infty\mid\boldsymbol\lambda_T)=0$, the likelihood reduces to
\[
L_T(\boldsymbol\lambda_T;\mathbf t_{\mathrm{obs}})
=
\prod_{i=1}^{n}
\left\{
  S_T(L_i^T\mid\boldsymbol\lambda_T)
  -S_T(R_i^T\mid\boldsymbol\lambda_T)
\right\}.
\]

To fit the same 5-PEM used for data generation, we assign mutually
independent priors
$\lambda_{Tk}\stackrel{\mathrm{ind}}{\sim}\operatorname{Gamma}(a,b)$,
$k=1,\ldots,5$, where $a$ and $b$ are the shape and rate parameters,
respectively. For this numerical validation, we set $a=b=0.1$. The posterior distribution sampled
by \texttt{Stan} is therefore
\[
  \pi_T(
    \boldsymbol\lambda_T
    \mid
    \mathbf t_{\mathrm{obs}}
  )
  \propto
  L_T(
    \boldsymbol\lambda_T;
    \mathbf t_{\mathrm{obs}}
  )
  \prod_{k=1}^{5}
  \pi(\lambda_{Tk}\mid a,b).
\]
The next subsection examines recovery of
$\boldsymbol\lambda_T^{\mathrm{true}}$ as the sample size increases.

\subsection{Numerical check of finite-sample parameter recovery}\label{subsec:Numerical illustration of consistency}
\begin{figure}[!htbp]

    \centering
    \includegraphics[width=\linewidth]{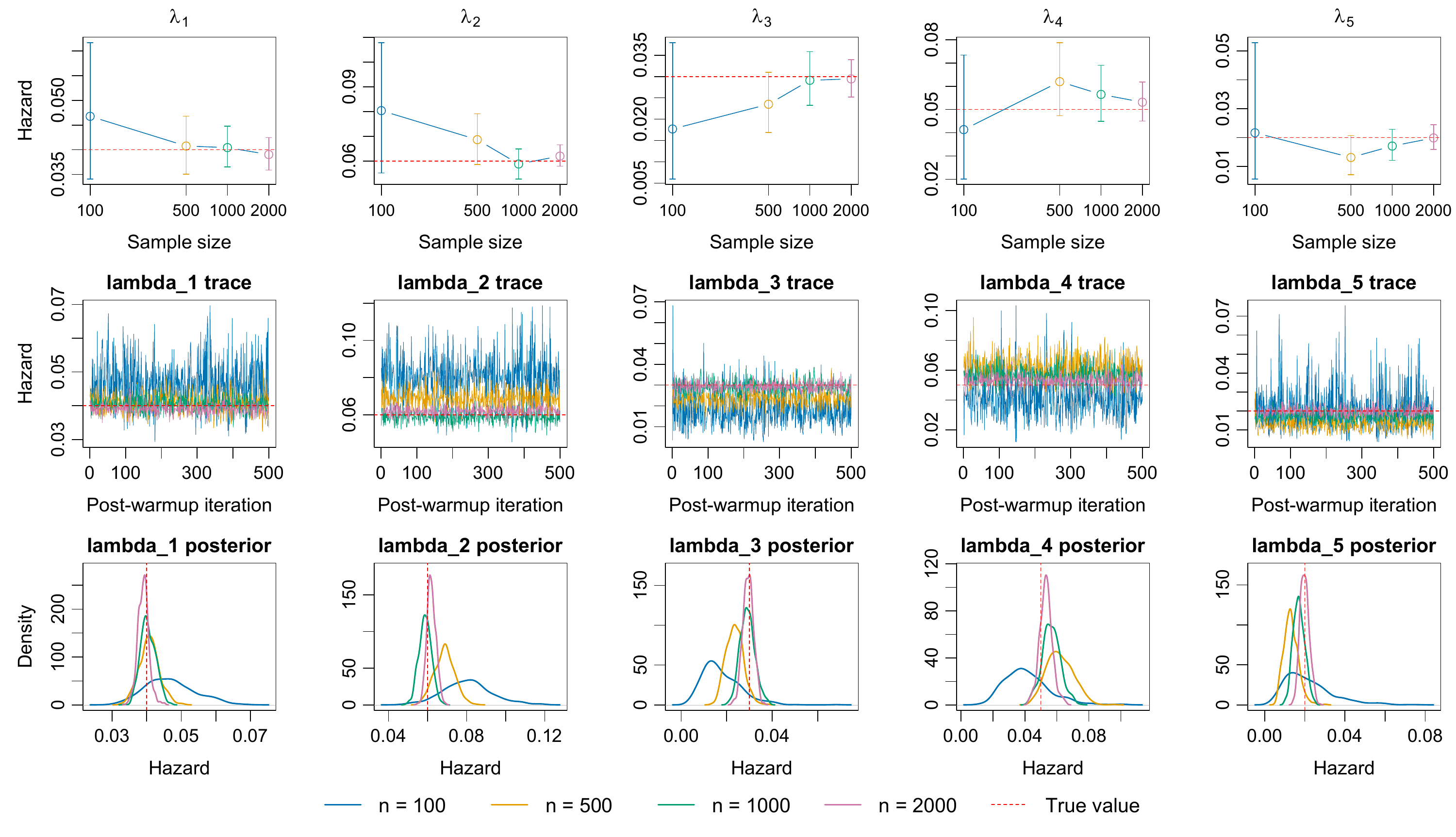}
    \caption{Numerical validation of the interval-censored Bayesian 5-PEM for a single dataset. Columns correspond to the five interval-specific
    hazard parameters, $\lambda_{T1},\ldots,\lambda_{T5}$. The upper row shows
    the posterior means and 95\% credible intervals obtained from the nested
    datasets of sizes $n=100$, $500$, $1000$, and $2000$. The middle row presents the
    post-warmup MCMC trace plots from one chain fitted to each of these four
    datasets. The lower row shows the marginal posterior densities at
    the four sample sizes. Dashed red lines indicate the data-generating
    values, $\boldsymbol\lambda_T^{\mathrm{true}}=(0.04,0.06,0.03,0.05,0.02)^\top$.}
    \label{fig:numerical_check_5PEM}

\end{figure}

For a simple numerical illustration of parameter recovery, a \emph{single} dataset of size
2,000 is generated, and the first 100, 500, 1,000, and 2,000 observations form
nested datasets. The same model is fitted to each dataset.
Figure~\ref{fig:numerical_check_5PEM} reports posterior means and 95\% credible
intervals for all five hazards. As the sample size increases, the posterior
estimates should concentrate near the data-generating values and the credible
intervals should narrow. This exercise is a numerical assessment of parameter recovery, rather than
a formal proof of posterior consistency.
Markov chain Monte Carlo (MCMC) trace plots are also examined at each
sample size.
Because this is one random sequence of nested datasets, individual posterior
means need not approach their true values monotonically at every intermediate
sample size. The R and Stan implementation is given in
Listing~\ref{lst:stan-5pem-consistency}. It uses the same cumulative-hazard
calculation, independent $\operatorname{Gamma}(0.1,0.1)$ shape--rate priors,
and left-, interval-, and right-censored likelihood contributions as Experiment 1. The numerical check uses one chain with 1,000 iterations (500 warm-up and 500
retained) for each nested dataset. Each arm-specific TTP or LOF fit in
Experiment 1 likewise uses one chain with 500 warm-up iterations and 500
retained draws for computational feasibility. Experiment 1 fits separate TTP and
LOF models within each arm, with cutpoints selected by A1 or A2. Each
imputation uses one posterior hazard draw per component model to sample
latent times within the observed intervals, followed by harmonization to
the common schedule of assessments every 9 weeks (Q9W).

\begin{lstlisting}[
  style=RStan,
  numbers=none,
  caption={Standalone parameter-recovery check using the same
  interval-censored Stan likelihood kernel as Experiment~1.},
  label={lst:stan-5pem-consistency}
]
# Numerical parameter-recovery check for an interval-censored 5-PEM
# fitted with Stan.

if (!requireNamespace("rstan", quietly = TRUE)) {
  stop("Package 'rstan' is required to run this example.", call. = FALSE)
}


# -------------------------------------------------------------------------
# Stan model: five piecewise-constant hazards and an interval-censored
# likelihood. Gamma distributions use the shape-rate parameterization.
# -------------------------------------------------------------------------

stan_code_5pem <- "
functions {
  real pem_cumhaz(real t, vector lambda, vector breakpoints) {
    int K = num_elements(lambda);
    real total = 0;
    real lower = 0;

    if (K > 1) {
      for (k in 1:(K - 1)) {
        if (t > lower) {
          total += lambda[k] * (fmin(t, breakpoints[k]) - lower);
        }
        lower = breakpoints[k];
      }
    }

    if (t > lower) {
      total += lambda[K] * (t - lower);
    }
    return total;
  }
}

data {
  int<lower=1> N;
  int<lower=2> K;
  vector<lower=0>[N] left;
  vector<lower=0>[N] right;
  array[N] int<lower=0, upper=1> right_censored;
  vector<lower=0>[K - 1] breakpoints;
  real<lower=0> prior_shape;
  real<lower=0> prior_rate;
}

parameters {
  vector<lower=0>[K] lambda;
}

model {
  lambda ~ gamma(prior_shape, prior_rate);

  for (i in 1:N) {
    real log_survival_left = -pem_cumhaz(left[i], lambda, breakpoints);

    if (right_censored[i] == 1) {
      target += log_survival_left;
    } else {
      real log_survival_right =
        -pem_cumhaz(right[i], lambda, breakpoints);
      target += log_diff_exp(log_survival_left, log_survival_right);
    }
  }
}
"


# Generate nested interval-censored datasets. If E ~ Exp(1), T=H^{-1}(E).
r5pem <- function(n, lambda, cuts) {
  s <- cuts[1:5]
  Hs <- c(0, cumsum(lambda[1:4] * diff(s)))
  z <- stats::rexp(n); k <- pmin(findInterval(z, Hs), 5L)
  s[k] + (z - Hs[k]) / lambda[k]
}

set.seed(2025)
true_lambda <- c(0.04, 0.06, 0.03, 0.05, 0.02)
cutpoints <- c(0, 12, 24, 36, 48, Inf)
sample_sizes <- c(100, 500, 1000, 2000)
visit_gap <- 6; admin_time <- 72

latent_ttp <- r5pem(max(sample_sizes), true_lambda, cutpoints)
observed <- latent_ttp <= admin_time
right <- ifelse(observed, ceiling(latent_ttp / visit_gap) * visit_gap, Inf)
left <- ifelse(observed, pmax(right - visit_gap, 0), admin_time)
right_censored <- as.integer(is.infinite(right))
right_stan <- replace(right, is.infinite(right), left[is.infinite(right)])

# Compile once and fit the nested datasets.
stan_model_5pem <- rstan::stan_model(
  model_code = stan_code_5pem,
  model_name = "interval_censored_5pem_consistency"
)
prior_shape <- prior_rate <- 0.1
chains <- 1; iter <- 1000; warmup <- 500
fits <- summary_list <- vector("list", length(sample_sizes))

for (j in seq_along(sample_sizes)) {
  n <- sample_sizes[j]; id <- seq_len(n)
  stan_data <- list(
    N = n, K = 5L, left = left[id], right = right_stan[id],
    right_censored = right_censored[id], breakpoints = cutpoints[2:5],
    prior_shape = prior_shape, prior_rate = prior_rate
  )
  fits[[j]] <- rstan::sampling(
    stan_model_5pem, data = stan_data, chains = chains, iter = iter,
    warmup = warmup, seed = 2025 + j, cores = chains, refresh = 0,
    control = list(adapt_delta = 0.95, max_treedepth = 12)
  )
  s <- rstan::summary(
    fits[[j]], pars = "lambda", probs = c(0.025, 0.5, 0.975)
  )$summary
  summary_list[[j]] <- data.frame(
    sample_size = n, parameter = paste0("lambda_", 1:5),
    true_value = true_lambda, posterior_mean = s[, "mean"],
    posterior_median = s[, "50%"], lower_95 = s[, "2.5%"],
    upper_95 = s[, "97.5%"], n_eff = s[, "n_eff"], Rhat = s[, "Rhat"]
  )
}

consistency_summary <- do.call(rbind, summary_list)
consistency_summary$absolute_error <- with(
  consistency_summary, abs(posterior_mean - true_value)
)
print(consistency_summary, digits = 4, row.names = FALSE)
# Example diagnostic: rstan::check_hmc_diagnostics(fits[[3]])

# Three rows: interval estimates, MCMC traces, and posterior densities.
plot_5pem_consistency <- function(results = consistency_summary, models = fits) {
  ns <- sort(unique(results$sample_size))
  sample_cols <- c("#0072B2", "#E69F00", "#009E73", "#CC79A7")
  draws <- lapply(models, function(z) rstan::extract(z, "lambda")$lambda)
  traces <- lapply(models, function(z) {
    rstan::extract(
      z, pars = "lambda", permuted = FALSE, inc_warmup = FALSE
    )
  })
  op <- graphics::par(
    mfrow = c(3, 5), cex = 1, mar = c(3.6, 3.8, 1.7, 0.7),
    oma = c(2.2, 0, 0, 0), mgp = c(2.15, 0.65, 0)
  )
  on.exit(graphics::par(op), add = TRUE)

  for (k in 1:5) {
    name <- paste0("lambda_", k); d <- results[results$parameter == name, ]
    graphics::plot(
      d$sample_size, d$posterior_mean, type = "b", log = "x",
      col = sample_cols,
      ylim = range(d$lower_95, d$upper_95, d$true_value),
      xlab = "Sample size", ylab = if (k == 1) "Hazard" else "",
      main = bquote(lambda[.(k)]), xaxt = "n",
      cex.axis = 1, cex.lab = 1.05, cex.main = 1.1
    )
    graphics::axis(1, at = ns, labels = ns, cex.axis = 0.9, gap.axis = 0)
    graphics::arrows(
      d$sample_size, d$lower_95, d$sample_size, d$upper_95,
      angle = 90, code = 3, length = 0.04, col = sample_cols
    )
    graphics::abline(h = d$true_value[1], lty = 2, col = "red")
  }

  for (k in 1:5) {
    name <- paste0("lambda_", k); d <- results[results$parameter == name, ]
    trace_k <- do.call(cbind, lapply(traces, function(z) {
      z[, 1, paste0("lambda[", k, "]")]
    }))
    graphics::matplot(
      seq_len(nrow(trace_k)), trace_k, type = "l", lty = 1,
      col = sample_cols, lwd = 0.6,
      ylim = range(trace_k, d$true_value[1]),
      xlab = "Post-warmup iteration",
      ylab = if (k == 1) "Hazard" else "", main = paste0(name, " trace"),
      cex.axis = 1, cex.lab = 1.05, cex.main = 1.1
    )
    graphics::abline(h = d$true_value[1], lty = 2, col = "red")
  }

  for (k in 1:5) {
    name <- paste0("lambda_", k); d <- results[results$parameter == name, ]
    den <- lapply(draws, function(z) stats::density(z[, k]))
    xr <- range(d$true_value[1], unlist(lapply(den, function(z) z$x)))
    ym <- max(vapply(den, function(z) max(z$y), numeric(1)))
    graphics::plot(
      den[[1]], type = "n", xlim = xr, ylim = c(0, 1.05 * ym),
      xlab = "Hazard", ylab = if (k == 1) "Density" else "",
      main = paste0(name, " posterior"),
      cex.axis = 1, cex.lab = 1.05, cex.main = 1.1
    )
    invisible(Map(
      function(z, cl) graphics::lines(z, col = cl, lwd = 2),
      den, sample_cols
    ))
    graphics::abline(v = d$true_value[1], lty = 2, col = "red")
  }
  graphics::par(
    fig = c(0, 1, 0, 1), oma = c(0, 0, 0, 0),
    mar = c(0, 0, 0, 0), new = TRUE
  )
  graphics::plot.new()
  graphics::legend(
    "bottom", inset = 0.01,
    legend = c(paste0("n = ", ns), "True value"),
    col = c(sample_cols, "red"), lty = c(rep(1, length(ns)), 2),
    lwd = c(rep(2, length(ns)), 1), horiz = TRUE,
    bty = "n", cex = 1.1
  )
  invisible(results)
}

plot_5pem_consistency()
\end{lstlisting}

Figure~\ref{fig:numerical_check_5PEM} shows the numerical parameter-recovery results for a single dataset. As the sample size increases, the posterior distributions generally
become more concentrated around the data-generating hazard values, with
narrower 95\% credible intervals. The trace plots show the post-warmup draws
from the single chain fitted at each sample size. 

\begin{figure}[!htbp]
    \centering
    \includegraphics[width=\linewidth]
        {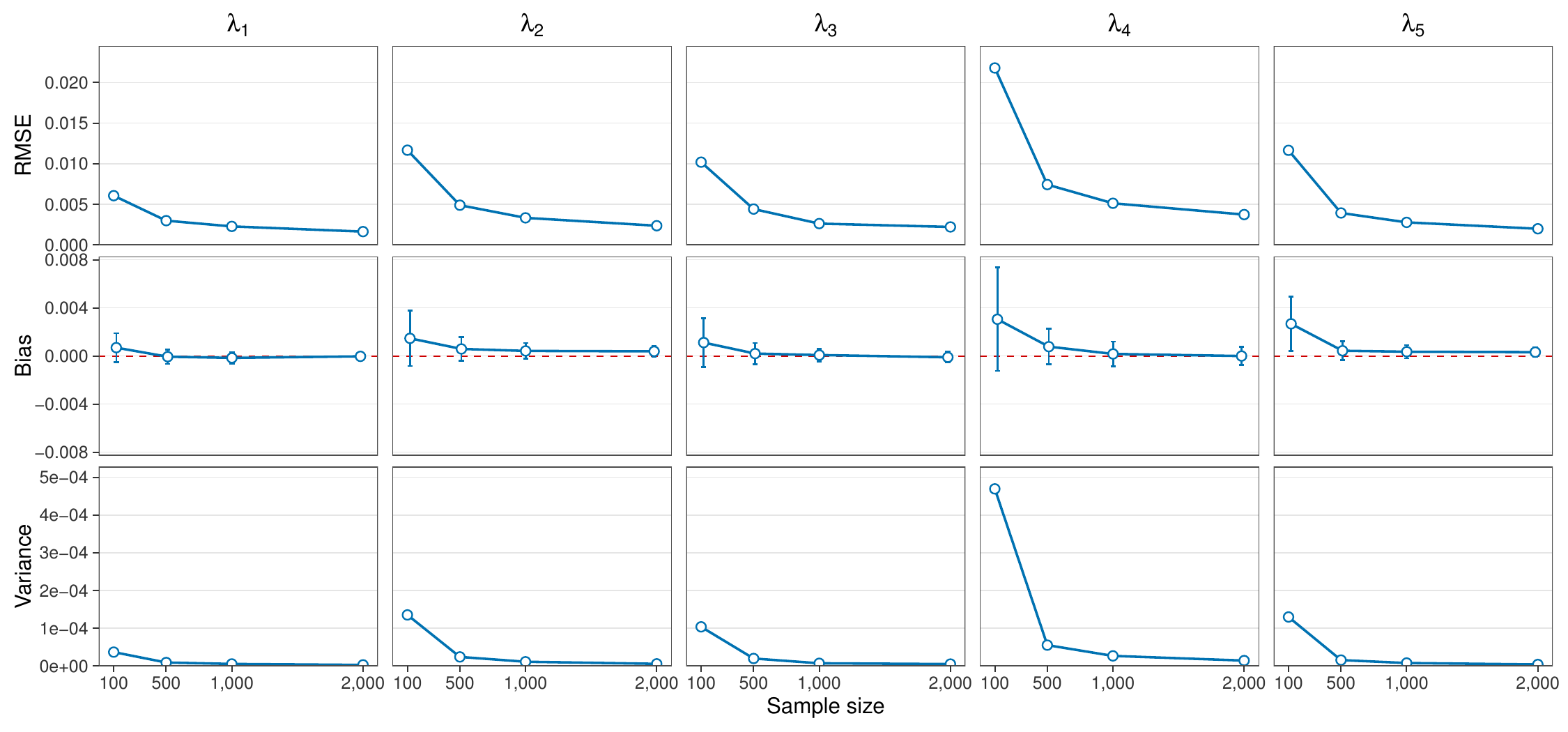}
    \caption{Repeated-sampling performance of the interval-censored Bayesian 5-PEM
under $\boldsymbol\lambda_T^{\mathrm{true}}
=(0.04,0.06,0.03,0.05,0.02)^\top$. Results are based on $B=100$
replications with nested sample sizes $n=100$, $500$, $1{,}000$, and $2{,}000$.
    Columns represent $\lambda_{T1},\ldots,\lambda_{T5}$, and rows show
    RMSE, bias, and empirical variance of the posterior-mean
estimates. Error bars are 95\% Monte Carlo confidence intervals for bias; the
dashed red line indicates zero bias.}
    \label{fig:5PEM_Convergence_Plot}
\end{figure}

We now complement the single-dataset assessment with a repeated-sampling
experiment. For each Monte Carlo replication $b=1,\ldots,B$, where $B=100$,
we independently generate a dataset of size $2{,}000$ and use its first
$100$, $500$, $1{,}000$, and $2{,}000$ observations to construct the corresponding nested
datasets. The 5-PEM is fitted separately at each sample size, and the posterior
mean is used as the estimator of each interval-specific hazard. Let
$\widehat{\lambda}_{Tk}^{(b,n)}$ denote the posterior-mean estimate of
$\lambda_{Tk}$ in replication $b$ at sample size $n$. For each $k$ and $n$,
we calculate bias, empirical variance, and root mean square error (RMSE):
\begingroup
\postdisplaypenalty=10000
\[
\begin{aligned}
  \operatorname{Bias}_{k}(n)
  &=
  \frac{1}{B}\sum_{b=1}^{B}
  \left\{
    \widehat{\lambda}_{Tk}^{(b,n)}
    -\lambda_{Tk}^{\mathrm{true}}
  \right\},\\[3pt]
  \operatorname{Var}_{k}(n)
  &=
  \frac{1}{B-1}\sum_{b=1}^{B}
  \left\{
    \widehat{\lambda}_{Tk}^{(b,n)}
    -\overline{\lambda}_{Tk}^{(n)}
  \right\}^{2},\\[3pt]
  \operatorname{RMSE}_{k}(n)
  &=
  \left[
    \frac{1}{B}\sum_{b=1}^{B}
    \left\{
      \widehat{\lambda}_{Tk}^{(b,n)}
      -\lambda_{Tk}^{\mathrm{true}}
    \right\}^{2}
  \right]^{1/2},
\end{aligned}
\]
where
$\overline{\lambda}_{Tk}^{(n)}
 =B^{-1}\sum_{b=1}^{B}\widehat{\lambda}_{Tk}^{(b,n)}$.
\par\endgroup

As shown in Figure~\ref{fig:5PEM_Convergence_Plot}, the RMSE and empirical
variance decrease for all five hazards as the sample size increases, with the
largest improvement generally occurring between $n=100$ and $n=500$. The bias also tends to move toward zero as the sample size increases, with the corresponding 95\% Monte Carlo confidence intervals narrowing and usually including zero, indicating that the remaining bias is small relative to Monte Carlo uncertainty. Together
with the single-dataset results in
Figure~\ref{fig:numerical_check_5PEM}, these findings show improved finite-sample
parameter recovery as the sample size increases. 

\FloatBarrier

\section{Additional details for Experiment 1}
\label{sec:additional-simulation-details}

Sections~\ref{subsec:simulation-dgm-details}--\ref{subsec:simulation-fmi}
describe the design, extensions, and multiple imputation (MI) diagnostics for Experiment 1.

Experiment 1 in the main manuscript used $n_0=600$ RW subjects and
$n_1=300$ CT subjects. A supplementary small-sample experiment
used $n_0=100$ RW subjects
and $n_1=50$ CT subjects and otherwise followed the same design. Both
versions of Experiment 1 used 1,000 Monte Carlo replications per scenario and $M=30$
completed data sets for each MI analysis. Within each
experiment, the restricted mean survival time (RMST), HR, and
landmark analyses used the same simulated histories and completed data sets.
No baseline covariates were generated in either version of Experiment 1.

\subsection{Data-generating mechanisms and assessment schedules}
\label{subsec:simulation-dgm-details}

This design adapts the source-schedule contrast of Zhu and
Tang~\citep{zhu2022proper} without reproducing their numerical settings.
The evaluation additionally considers (i) RMST and landmark PFS-probability
differences alongside the HR; (ii) a 4-PEM data-generating mechanism (DGM) to examine sensitivity to
imputation-model misspecification; and (iii) supplementary scenarios with
smaller samples and delayed treatment effects under nonproportional hazards.

Let $A=0$ denote RW and $A=1$ denote CT. Within each cohort, TTP, LOF, and death
times, denoted by $T$, $W$, and $O$, were mutually independent. Write
$S_{Z,a}(t)=\Pr(Z>t\mid A=a)$ for $Z\in\{T,W,O\}$ and let
$q=1.1$. Each DGM included a null with identical component distributions
across cohorts and an alternative with fixed parameters selected to yield a
complete-data target-Q9W PFS HR close to 0.70.

\runinhead{\textbf{Weibull DGM.}}
The component survival functions and scale parameters (in weeks) were
\[
\begin{aligned}
 S_{Z,a}(t)&=\exp\{-(t/c_{Z,a})^q\},\qquad Z\in\{T,W,O\},\\
 c_{T,a}&=36\rho^{-a/q},\qquad
 c_{O,a}=520\rho^{-a/q},\qquad
 c_{W,a}=\frac{52}{\{-\log(0.85)\}^{1/q}}.
\end{aligned}
\]
Here $\rho=1$ under the null and
$\rho\approx0.6988$ under the alternative. Thus,
$c_{W,a}\approx271.25$ and $\Pr(W\leq52\mid A=a)=0.15$ in both
cohorts. Under the alternative, $(c_{T,1},c_{O,1})\approx(49.8610,720.2152)$;
the CT-to-RW TTP and death HRs both equal $\rho$.

\runinhead{\textbf{4-PEM DGM.}}
For TTP and LOF, use the grid
$(\kappa_0,\ldots,\kappa_4)=(0,13,26,39,\infty)$ and define
\[
 \Delta_j(t)=\max\{0,\min(t,\kappa_j)-\kappa_{j-1}\},\qquad
 S_{Z,a}(t)=\exp\!\left\{-\sum_{j=1}^4
   \lambda_{Z,a,j}\Delta_j(t)\right\},\quad Z\in\{T,W\}.
\]
The hazard vectors, in units of week$^{-1}$, were
\[
\begin{aligned}
 \boldsymbol\lambda_{T,0}&=(0.025,0.010,0.080,0.015),&
 \boldsymbol\lambda_{T,1}&=\rho\boldsymbol\lambda_{T,0},\\
 \boldsymbol\lambda_{W,0}&=(0.0030,0.0015,0.0050,0.0030),&
 \boldsymbol\lambda_{W,1}&=\boldsymbol\lambda_{W,0}.
\end{aligned}
\]
Here $\rho=1$ under the null and
$\rho\approx0.6958$ under the alternative. Death remained
Weibull, independently of TTP and LOF, with
\[
 S_{O,a}(t)=\exp\{-(t/c_{O,a})^q\},\qquad
 c_{O,a}=520\rho^{-a/q}.
\]
The alternative CT TTP hazard vector was approximately
$(0.0173,0.0069,0.0556,0.0104)$ and $c_{O,1}\approx723.0258$ weeks.
The common LOF law gave $\Pr(W\leq52\mid A=a)\approx0.15$.
Both TTP and LOF had nonmonotone hazards, with changes aligned to the fixed
A1 grid. The fitted A1 5-PEM additionally includes a cutpoint at week 52.

\begin{figure}[!htbp]
\centering
\includegraphics[width=\linewidth]{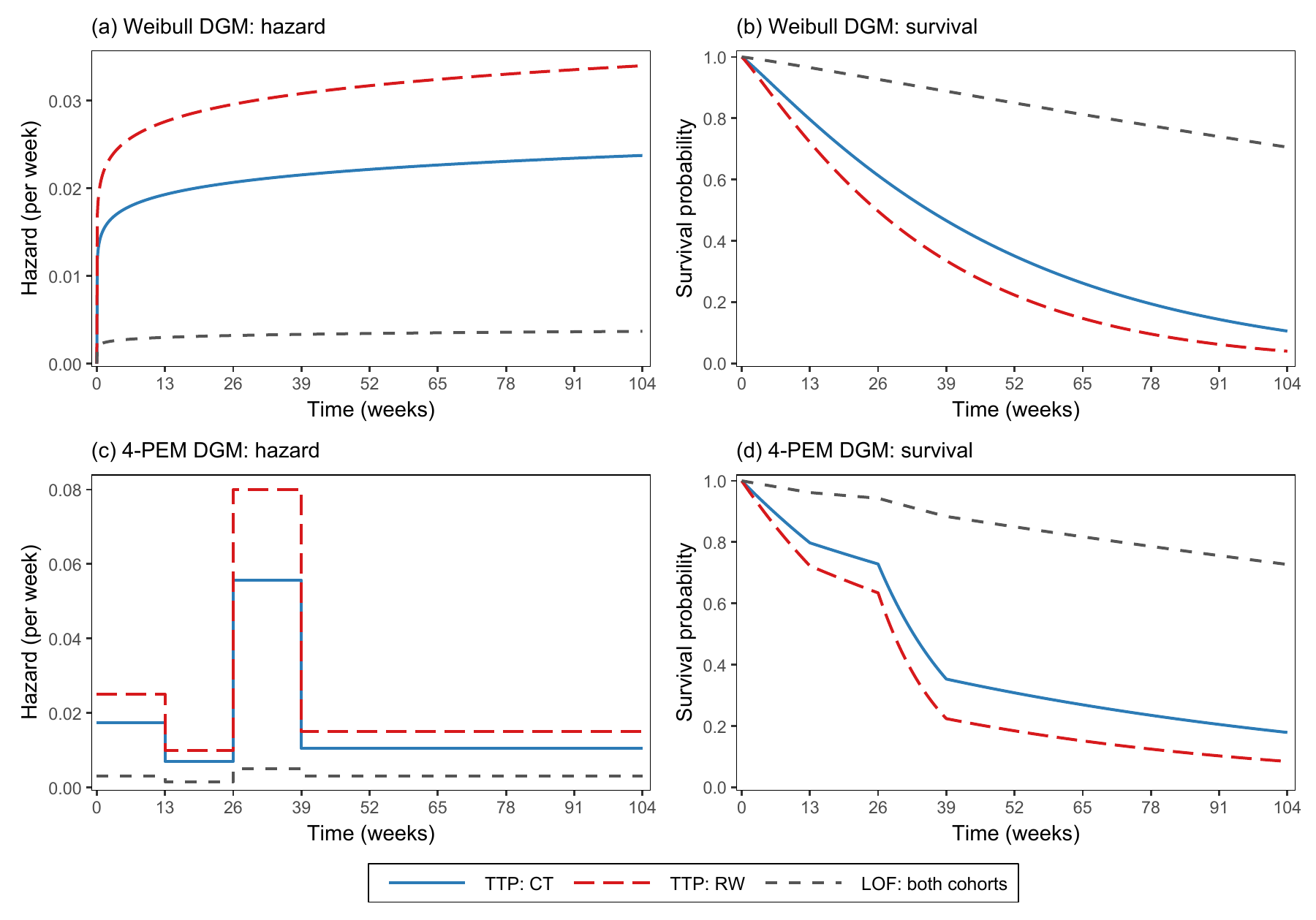}
\caption{TTP and LOF distributions in Experiment 1. The upper row shows the
Weibull DGM and the lower row the 4-PEM DGM; panels (a, c) show hazards and
panels (b, d) show survival functions. Blue and red curves denote CT and RW
TTP under the alternative; the grey dashed curve denotes LOF in both cohorts.
Under the null, CT TTP coincides with RW TTP.}
\label{fig:experiment1-dgm-shapes}
\end{figure}

Figure~\ref{fig:experiment1-dgm-shapes} shows the corresponding TTP and LOF
hazard and survival functions.

\runinhead{\textbf{Enrollment and assessment schedules.}}
Enrollment was independent of the component times, with
$E_i\sim\operatorname{Unif}(0,52)$, $C_i=52+f_{A_i}-E_i$, and
$(f_0,f_1)=(260,208)$, where $f_a$ is the additional follow-up after accrual. Thus, subject-specific
administrative follow-up ranged from 260 to 312 weeks in RW and from 208 to 260 weeks
in CT. The CT source schedule was nominally Q9W, whereas the RW source
schedule was either regular Q12W or irregular Q12W. In the irregular setting,
each nominal RW assessment opportunity was retained independently with
probability 0.70. Independent mean-zero Gaussian
perturbations with a standard deviation (SD) of 0.5 week were added to all retained
source visits. TTP and LOF were interval censored by the resulting assessment
schedules, whereas death was observed exactly. The two RW schedule settings
shared the same latent histories within each replication and were both
harmonized to the deterministic Q9W target DAS.

\subsection{Oracle benchmark and performance measures}
\label{subsec:simulation-oracle-benchmark}

For each DGM, hypothesis, and Monte Carlo replication,
we constructed an oracle PFS data set by applying the common Q9W target DAS to
both arms using the latent TTP and LOF component times, exact death time, and
generated administrative follow-up. ``Oracle'' therefore refers to knowledge
of the latent component times before interval censoring; it does not remove the
target-DAS documentation rule, death, LOF, or administrative censoring. Within
one replication, let $T_i$, $W_i$, $O_i$, and $C_i$ denote the latent TTP,
latent LOF, death, and administrative censoring times for subject $i$. For a
target spacing $\tau$ (here, $\tau=9$ weeks), define
$n_\tau(x)=\tau\lceil x/\tau\rceil$. Under the rule in main-manuscript Subsection~\ref{sec:Multiple imputation framework}, the oracle event indicator is
\[
\delta_i^{\mathrm{oracle}}=
1\!\left\{
\min\bigl(n_\tau(T_i),O_i\bigr)<n_\tau(W_i)\quad\text{and}\quad
\min\bigl(n_\tau(T_i),O_i\bigr)<C_i
\right\}.
\]
If $\delta_i^{\mathrm{oracle}}=1$, the oracle PFS time is
$\min\{n_\tau(T_i),O_i\}$. For $\delta_i^{\mathrm{oracle}}=0$, censoring occurs at the preceding target visit,
$n_\tau(W_i)-\tau$, if $n_\tau(W_i)\le C_i$, and at $C_i$ otherwise.
The resulting ordinary right-censored data set was analyzed by the same
endpoint-specific complete-data procedure used after imputation: an ordinary
\texttt{rmst2} analysis through week 52 for the RMST difference, an ordinary
unweighted Cox model with Efron's method for ties for the log-HR, and arm-specific
product-limit estimators at week 45 for the landmark difference.

For any one endpoint, DGM, and hypothesis, let
$\widehat\theta^{\mathrm{oracle}}_{r}$ be the oracle estimate in replication $r$. Its fixed
empirical reference was the mean of the $R=1{,}000$ oracle estimates,
$\overline\theta^{\mathrm{oracle}}=R^{-1}\sum_{r=1}^{R}\widehat\theta^{\mathrm{oracle}}_{r}$.
These complete-data estimates were used only to define the empirical reference
for bias and RMSE.
For a given source-DAS setting and analysis method, let
$\widehat\theta_r$ denote its estimate in replication $r$. Bias and RMSE were
calculated as
\[
  \widehat{\operatorname{Bias}}
  =\frac{1}{R}\sum_{r=1}^{R}
    \left(\widehat\theta_r-\overline\theta^{\mathrm{oracle}}\right),
  \qquad
  \widehat{\operatorname{RMSE}}
  =\left\{\frac{1}{R}\sum_{r=1}^{R}
    \left(\widehat\theta_r-\overline\theta^{\mathrm{oracle}}\right)^2\right\}^{1/2}.
\]
The analysis scales were weeks, log-HR, and raw probability difference for the
three endpoints, respectively. Landmark bias and RMSE were multiplied by 100
only for presentation in percentage points.
The regular and irregular RW source-DAS settings shared the same latent
history in each replication and therefore the same target-DAS oracle estimate
and empirical reference. This pairing separates source-schedule effects from
Monte Carlo differences in the generated subjects.

The empirical reference estimates the finite-sample expectation of the
analysis-matched oracle estimator; it is used neither to generate subjects nor
to choose the fixed DGM inputs. Under the null, identical arm-level
component distributions imply a zero population contrast, although the mean of
1,000 finite-sample nonlinear estimates need not equal zero exactly. Under the
alternative, the fixed component inputs were chosen to yield a
target-DAS HR close to 0.70. Each realized oracle Cox estimate remains affected
by target-visit mapping, the composite PFS construction, censoring, and sampling
variation, so the corresponding Monte Carlo mean is expected to be close to,
but is not constrained to equal, 0.70.

Every completed-data log-HR analysis used the ordinary, unweighted Cox model
with Efron's method for tied event times and the usual model-based Cox
variance. Log-HR estimates and within-imputation variances were combined using
Rubin's rules. This numerical convention is distinct from the Breslow
convention used only in the separate analytic theorem and proof.

\subsection{52-week RMST analysis}
\label{subsec:simulation-rmst-estimator}
\label{subsec:simulation-rmst-analysis}

The prespecified restriction time was $t_R=52$ weeks, corresponding to one
year, and the target DAS was Q9W. The scenario-specific RMST reference was the
empirical mean of the 1,000 complete-data oracle estimates defined above. Thus,
the reference incorporated the same finite-study sample sizes, target-DAS
documentation rule, death process, censoring processes, and analysis procedure
as the simulation analyses. The alternative mechanisms were not chosen to
produce a common RMST difference.

Each completed harmonized data set was analyzed as an ordinary
right-censored data set. We applied the \texttt{rmst2} function in the \texttt{survRM2} package
\citep{uno2022survrm2}, coding RW as arm 0 and CT as arm 1 and setting the
restriction time to 52 weeks. From each completed-data analysis, we obtained
the CT-minus-RW difference and its complete-data variance and combined these
quantities across the 30 imputations using Rubin's rules and the corresponding
finite-$M$ $t$ degrees of freedom. The unadjusted analysis used the same
\texttt{rmst2} calculation once per simulated data set and normal critical
values. Under the harmonized endpoint, progression was recorded at
$n_\tau(T)$, whereas LOF-determined censoring was recorded at the preceding
target visit, $n_\tau(W)-\tau$. Progression and LOF mapped to the same target
visit were therefore censored at that preceding visit. An observed death was retained at its exact time when it occurred first.
Section~\ref{subsec:simulation-oracle-benchmark} gives the administrative cutoff rules. This endpoint-assembly rule is distinct from the standard ordering used by Kaplan--Meier calculations
for events and censorings from different subjects recorded at the same time;
therefore, the usual \texttt{rmst2} calculation required no modification.
Positive values favored CT.

The performance measures were bias, RMSE, and
favorable one-sided rejection probability. Because positive CT-minus-RW differences favored CT,
rejection was defined by a lower 95\% confidence limit above 0. The rejection
probability estimates type I error under the null and power under the
alternative at a one-sided nominal level of 0.025. Performance measures for the main scenarios
were calculated across 1,000 Monte Carlo replications.

The corresponding operating characteristics are reported in Panel~A of
Tables~\ref{tab:simulation-results} and~\ref{tab:simulation-results-fourpiece} in the main manuscript.

\FloatBarrier

\subsection{Landmark PFS-probability analyses}
\label{subsec:simulation-landmark-analysis}

We additionally evaluated the difference in PFS probabilities at the
design-motivated exploratory landmark $t^\star=45$ weeks. Week 45 is an
assessment under the Q9W target DAS and falls in the Q12W RW interval
$(36,48]$, which contains the third true hazard change at week 39 under the
4-PEM mechanism. It therefore provides a time-local assessment in an
interval where the allocation of interval-censored progressions around an
abrupt hazard change may be consequential.

At $t^\star=45$, the estimand was
$\Delta_S(t^\star;9)=S_1^H(t^\star;9)-S_0^H(t^\star;9)$,
where a positive value favors CT. In each replication, the complete-data
oracle estimate was the difference between the two arm-specific product-limit
estimates under the common Q9W target DAS. Its scenario-specific mean across
the 1,000 replications was the fixed empirical reference for bias and RMSE.
Consequently, the benchmark incorporated the finite-study event and censoring
processes and the same landmark estimator used after imputation. The
alternative mechanisms were not chosen to produce a common landmark
difference.

In each completed data set, we
applied the ordinary product-limit estimator separately within the two arms
and evaluated each curve at week 45. The complete-data landmark estimate was
the CT-minus-RW difference; its variance was the
sum of the independent arm-specific Greenwood variances. The 30 differences
and their complete-data variances were combined using Rubin's rules. The unadjusted analysis used
the same product-limit calculation once per simulated data set and normal
critical values. No positive survival plateau was extrapolated; a curve that
had reached zero was treated as remaining zero. A time-specific analysis was
included only when its PFS probability could be estimated through that
landmark. Thus, once the harmonized data sets had been
constructed, every landmark calculation was an ordinary complete-data
survival analysis and required no imputation-method-specific modification.

Bias and RMSE were expressed in percentage points. Favorable one-sided
rejection was defined by a lower 95\% confidence limit above 0, so its
probability estimates type I error under the null and power under the
alternative at a one-sided nominal level of 0.025.

The large-sample week-45 operating characteristics are reported in Panel~C
of Tables~\ref{tab:simulation-results} and~\ref{tab:simulation-results-fourpiece} in the main manuscript, with the interpretation in the corresponding
results section.

\FloatBarrier

\subsection{Small-sample operating characteristics}
\label{subsec:simulation-small-sample-results}

To assess small-sample performance, we repeated Experiment 1 with
$n_0=100$ RW subjects and $n_1=50$ CT subjects; all other design and analysis
settings were unchanged. Bias and RMSE used the corresponding small-sample
oracle reference, constructed as in Section~\ref{subsec:simulation-oracle-benchmark}.
Tables~\ref{tab:simulation-small-results} and~\ref{tab:simulation-small-results-fourpiece}
report the results under the Weibull and 4-PEM DGMs, respectively.

\begin{table}[!htbp]
\centering
\caption{Experiment 1 (DGM: Weibull; proportional hazards for latent TTP and LOF; no baseline covariates; $n_1=50$ CT, $n_0=100$ RW): small-sample operating characteristics under regular and irregular less-frequent RW assessment schedules. Panels A--C report the 52-week RMST difference, HR, and week-45 PFS-probability difference, respectively.}
\label{tab:simulation-small-results}
{\fontsize{8.5}{10}\selectfont
\setlength{\tabcolsep}{4pt}
\renewcommand{\arraystretch}{1}
\begin{tabularx}{\textwidth}{@{}Xrrrrrr@{}}
\toprule
& \multicolumn{3}{c}{Null} & \multicolumn{3}{c}{Alternative} \\
\cmidrule(lr){2-4}\cmidrule(lr){5-7}
Method & Bias & RMSE & Type I error & Bias & RMSE & Power \\
\midrule
\multicolumn{7}{@{}l}{\textit{Panel A: 52-week RMST difference (weeks)}} \\
\multicolumn{7}{@{}l}{\textit{Regular less-frequent RW DAS (Q12W)}} \\
Unadjusted & -1.086 & 2.906 & 0.006 & -1.066 & 2.943 & 0.221 \\
Weibull MI & 0.027 & 2.728 & 0.020 & 0.001 & 2.770 & 0.335 \\
1-PEM MI & 0.076 & 2.719 & 0.020 & 0.075 & 2.753 & 0.345 \\
Bayesian 5-PEM MI (A1) & 0.107 & 2.735 & 0.025 & 0.115 & 2.774 & 0.348 \\
Bayesian 5-PEM MI (A2) & 0.061 & 2.730 & 0.023 & 0.065 & 2.771 & 0.343 \\
\addlinespace[3pt]
\multicolumn{7}{@{}l}{\textit{Irregular less-frequent RW DAS}} \\
Unadjusted & -3.875 & 4.732 & 0.000 & -3.855 & 4.748 & 0.048 \\
Weibull MI & 0.017 & 2.763 & 0.020 & -0.008 & 2.815 & 0.329 \\
1-PEM MI & 0.192 & 2.726 & 0.020 & 0.191 & 2.766 & 0.345 \\
Bayesian 5-PEM MI (A1) & 0.129 & 2.768 & 0.022 & 0.137 & 2.814 & 0.352 \\
Bayesian 5-PEM MI (A2) & 0.091 & 2.755 & 0.020 & 0.095 & 2.801 & 0.334 \\
\midrule
\multicolumn{7}{@{}l}{\textit{Panel B: HR (bias and RMSE on the log-HR scale)}} \\
\multicolumn{7}{@{}l}{\textit{Regular less-frequent RW DAS (Q12W)}} \\
Unadjusted & 0.053 & 0.193 & 0.012 & 0.040 & 0.192 & 0.380 \\
Weibull MI & -0.003 & 0.181 & 0.018 & -0.001 & 0.185 & 0.443 \\
1-PEM MI & -0.003 & 0.181 & 0.019 & -0.002 & 0.185 & 0.444 \\
Bayesian 5-PEM MI (A1) & -0.004 & 0.182 & 0.019 & -0.004 & 0.186 & 0.451 \\
Bayesian 5-PEM MI (A2) & -0.002 & 0.182 & 0.019 & -0.002 & 0.186 & 0.447 \\
\addlinespace[3pt]
\multicolumn{7}{@{}l}{\textit{Irregular less-frequent RW DAS}} \\
Unadjusted & 0.196 & 0.275 & 0.002 & 0.165 & 0.254 & 0.172 \\
Weibull MI & -0.003 & 0.182 & 0.018 & -0.001 & 0.186 & 0.439 \\
1-PEM MI & -0.005 & 0.181 & 0.020 & -0.003 & 0.186 & 0.445 \\
Bayesian 5-PEM MI (A1) & -0.004 & 0.182 & 0.020 & -0.005 & 0.187 & 0.450 \\
Bayesian 5-PEM MI (A2) & -0.004 & 0.182 & 0.020 & -0.005 & 0.187 & 0.455 \\
\midrule
\multicolumn{7}{@{}l}{\textit{Panel C: Week-45 PFS-probability difference (percentage points)}} \\
\multicolumn{7}{@{}l}{\textit{Regular less-frequent RW DAS (Q12W)}} \\
Unadjusted & -3.731 & 8.841 & 0.004 & -3.677 & 9.188 & 0.169 \\
Weibull MI & 0.191 & 7.466 & 0.014 & 0.075 & 8.001 & 0.290 \\
1-PEM MI & 0.073 & 7.464 & 0.015 & 0.042 & 8.009 & 0.298 \\
Bayesian 5-PEM MI (A1) & 0.363 & 7.552 & 0.016 & 0.344 & 8.064 & 0.303 \\
Bayesian 5-PEM MI (A2) & 0.108 & 7.563 & 0.014 & 0.098 & 8.096 & 0.304 \\
\addlinespace[3pt]
\multicolumn{7}{@{}l}{\textit{Irregular less-frequent RW DAS}} \\
Unadjusted & -10.036 & 12.941 & 0.000 & -9.982 & 13.146 & 0.054 \\
Weibull MI & 0.209 & 7.410 & 0.014 & 0.096 & 7.900 & 0.289 \\
1-PEM MI & 0.063 & 7.409 & 0.013 & 0.032 & 7.900 & 0.278 \\
Bayesian 5-PEM MI (A1) & 0.139 & 7.659 & 0.013 & 0.120 & 8.126 & 0.294 \\
Bayesian 5-PEM MI (A2) & 0.065 & 7.689 & 0.012 & 0.056 & 8.159 & 0.292 \\
\addlinespace[3pt]
\bottomrule
\end{tabularx}
}
\end{table}
\FloatBarrier

The smaller cohorts had higher RMSE than the larger cohorts in the main
experiment (Tables~\ref{tab:simulation-results} and~\ref{tab:simulation-results-fourpiece} in the main manuscript), but the main findings
were unchanged: MI reduced absolute bias relative to unadjusted analysis.
Under the 4-PEM DGM, both Bayesian 5-PEM specifications reduced absolute
RMST bias relative to Weibull MI and 1-PEM MI under both regular and irregular
RW assessment (Table~\ref{tab:simulation-small-results-fourpiece}, Panel~A).
The benefit was particularly evident for the landmark PFS-probability
difference: both specifications reduced absolute bias and achieved higher
power than Weibull MI and 1-PEM MI, especially under irregular RW assessment
(Table~\ref{tab:simulation-small-results-fourpiece}, Panel~C). For the MI
analyses, one-sided type I error was approximately nominal for RMST and HR
and often conservative for the landmark analysis.

\begin{table}[!htbp]
\centering
\caption{Experiment 1 (DGM: 4-PEM; proportional hazards for latent TTP and LOF; no baseline covariates; $n_1=50$ CT, $n_0=100$ RW): small-sample operating characteristics under regular and irregular less-frequent RW assessment schedules. Panels A--C report the 52-week RMST difference, HR, and week-45 PFS-probability difference, respectively.}
\label{tab:simulation-small-results-fourpiece}
{\fontsize{8.5}{10}\selectfont
\setlength{\tabcolsep}{4pt}
\renewcommand{\arraystretch}{1}
\begin{tabularx}{\textwidth}{@{}Xrrrrrr@{}}
\toprule
& \multicolumn{3}{c}{Null} & \multicolumn{3}{c}{Alternative} \\
\cmidrule(lr){2-4}\cmidrule(lr){5-7}
Method & Bias & RMSE & Type I error & Bias & RMSE & Power \\
\midrule
\multicolumn{7}{@{}l}{\textit{Panel A: 52-week RMST difference (weeks)}} \\
\multicolumn{7}{@{}l}{\textit{Regular less-frequent RW DAS (Q12W)}} \\
Unadjusted & -1.152 & 2.887 & 0.006 & -1.142 & 2.891 & 0.227 \\
Weibull MI & 0.216 & 2.682 & 0.029 & 0.184 & 2.675 & 0.371 \\
1-PEM MI & 0.181 & 2.668 & 0.028 & 0.191 & 2.671 & 0.376 \\
Bayesian 5-PEM MI (A1) & 0.044 & 2.665 & 0.023 & 0.059 & 2.674 & 0.361 \\
Bayesian 5-PEM MI (A2) & 0.084 & 2.737 & 0.028 & 0.105 & 2.772 & 0.372 \\
\addlinespace[3pt]
\multicolumn{7}{@{}l}{\textit{Irregular less-frequent RW DAS}} \\
Unadjusted & -4.075 & 4.871 & 0.000 & -4.065 & 4.868 & 0.035 \\
Weibull MI & 0.278 & 2.735 & 0.027 & 0.246 & 2.726 & 0.364 \\
1-PEM MI & 0.241 & 2.701 & 0.025 & 0.251 & 2.706 & 0.366 \\
Bayesian 5-PEM MI (A1) & 0.084 & 2.712 & 0.022 & 0.100 & 2.724 & 0.360 \\
Bayesian 5-PEM MI (A2) & 0.163 & 2.709 & 0.027 & 0.184 & 2.748 & 0.365 \\
\midrule
\multicolumn{7}{@{}l}{\textit{Panel B: HR (bias and RMSE on the log-HR scale)}} \\
\multicolumn{7}{@{}l}{\textit{Regular less-frequent RW DAS (Q12W)}} \\
Unadjusted & 0.066 & 0.205 & 0.011 & 0.050 & 0.205 & 0.362 \\
Weibull MI & -0.015 & 0.186 & 0.021 & -0.010 & 0.191 & 0.480 \\
1-PEM MI & -0.012 & 0.187 & 0.023 & -0.009 & 0.192 & 0.478 \\
Bayesian 5-PEM MI (A1) & -0.001 & 0.188 & 0.020 & -0.002 & 0.193 & 0.469 \\
Bayesian 5-PEM MI (A2) & -0.008 & 0.190 & 0.025 & -0.008 & 0.196 & 0.481 \\
\addlinespace[3pt]
\multicolumn{7}{@{}l}{\textit{Irregular less-frequent RW DAS}} \\
Unadjusted & 0.208 & 0.292 & 0.002 & 0.167 & 0.265 & 0.170 \\
Weibull MI & -0.012 & 0.188 & 0.022 & -0.006 & 0.193 & 0.461 \\
1-PEM MI & -0.008 & 0.189 & 0.023 & -0.006 & 0.194 & 0.463 \\
Bayesian 5-PEM MI (A1) & -0.003 & 0.190 & 0.021 & -0.004 & 0.195 & 0.456 \\
Bayesian 5-PEM MI (A2) & -0.011 & 0.189 & 0.025 & -0.011 & 0.196 & 0.484 \\
\midrule
\multicolumn{7}{@{}l}{\textit{Panel C: Week-45 PFS-probability difference (percentage points)}} \\
\multicolumn{7}{@{}l}{\textit{Regular less-frequent RW DAS (Q12W)}} \\
Unadjusted & -3.463 & 8.370 & 0.003 & -3.100 & 8.977 & 0.192 \\
Weibull MI & -0.801 & 7.067 & 0.012 & -0.924 & 8.026 & 0.287 \\
1-PEM MI & -0.937 & 7.078 & 0.012 & -0.948 & 8.035 & 0.284 \\
Bayesian 5-PEM MI (A1) & 0.353 & 7.049 & 0.022 & 0.335 & 8.001 & 0.352 \\
Bayesian 5-PEM MI (A2) & -0.433 & 7.079 & 0.012 & -0.450 & 8.035 & 0.313 \\
\addlinespace[3pt]
\multicolumn{7}{@{}l}{\textit{Irregular less-frequent RW DAS}} \\
Unadjusted & -14.330 & 16.392 & 0.000 & -13.967 & 16.462 & 0.018 \\
Weibull MI & -2.336 & 7.409 & 0.004 & -2.459 & 8.396 & 0.209 \\
1-PEM MI & -2.473 & 7.425 & 0.003 & -2.483 & 8.400 & 0.205 \\
Bayesian 5-PEM MI (A1) & 0.299 & 7.108 & 0.022 & 0.281 & 8.085 & 0.351 \\
Bayesian 5-PEM MI (A2) & -0.485 & 7.243 & 0.015 & -0.502 & 8.200 & 0.309 \\
\addlinespace[3pt]
\bottomrule
\end{tabularx}
}
\end{table}

\FloatBarrier

\subsection{Nonproportional-hazards operating characteristics}
\label{subsec:simulation-nonph-results}

\runinhead{\textbf{Delayed-effect DGM.}}
We retained the 4-PEM grid, RW component distributions, and independence
assumptions in Section~\ref{subsec:simulation-dgm-details}. The null used
$\boldsymbol\lambda_{T,1}=\boldsymbol\lambda_{T,0}$. Under the alternative,
only the CT TTP specification changed to
\[
 \boldsymbol\lambda_{T,1}^{\mathrm{alt}}
   =(0.025,0.010,0.040,0.0075),\qquad
 \frac{h_{T,1}^{\mathrm{alt}}(t)}{h_{T,0}(t)}=
 \begin{cases}
  1, & 0<t\leq26,\\
  0.5, & t>26.
 \end{cases}
\]
Here $h_{T,a}$ is the hazard associated with the latent TTP survival function in
Section~\ref{subsec:simulation-dgm-details}. The common LOF law and the
hypothesis-specific Weibull death laws were unchanged; in particular, the
alternative retained the CT death scale of approximately 723.0258 weeks.
Thus, the delayed contrast applies to TTP only and does not imply an absence
of an early effect on composite PFS or a constant HR for documented PFS.
The delayed-effect scenario differed from the main 4-PEM experiment only under the alternative.

\begin{figure}[!htbp]
\centering
\includegraphics[width=\linewidth]{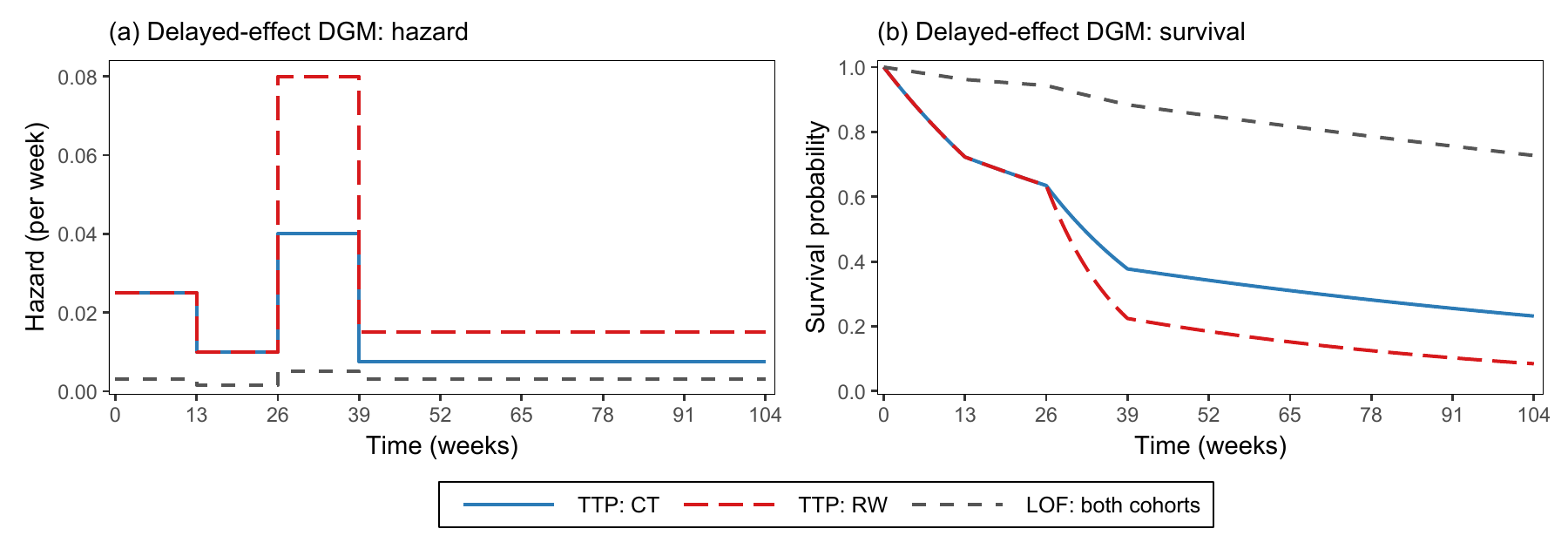}
\caption{TTP and LOF distributions under the delayed-effect alternative.
Panels (a) and (b) show hazard and survival functions, respectively, with
colors as in Figure~\ref{fig:experiment1-dgm-shapes}. CT and RW TTP coincide
through week 26; thereafter, the CT TTP hazard is half the RW TTP hazard.
LOF has the same distribution in both cohorts.}
\label{fig:experiment1-nph-shapes}
\end{figure}

Figure~\ref{fig:experiment1-nph-shapes} illustrates the delayed TTP effect
and the common LOF distribution.

\runinhead{\textbf{Simulation and analysis.}}
The experiment used $n_0=600$ RW and $n_1=300$ CT subjects, no baseline
covariates, 1,000 Monte Carlo replications per configuration, and $M=30$
completed data sets per MI analysis. Enrollment, follow-up, visit-time
perturbations, and irregular-visit retention were unchanged. The paired
regular and irregular Q12W RW source schedules shared latent histories and
were harmonized with the CT cohort to the deterministic Q9W target DAS.
The same five methods were evaluated: unadjusted analysis, Weibull MI,
1-PEM MI, and Bayesian 5-PEM MI under A1 and A2.
The generating change points at weeks 13, 26, and 39 are included in the
fixed A1 grid.
Each Bayesian component fit used one chain with 500 warm-up iterations and
500 retained draws. Component priors and the
imputation and endpoint-assembly procedures were unchanged.

The three summaries were the CT-minus-RW RMST difference through week 52,
the Cox HR comparing CT with RW, and the CT-minus-RW PFS-probability
difference at week 45. The estimators, tie conventions, confidence intervals,
and Rubin pooling followed Sections~\ref{subsec:simulation-oracle-benchmark},
\ref{subsec:simulation-rmst-analysis}, and
\ref{subsec:simulation-landmark-analysis}. Under nonproportional hazards,
the fitted HR is a working Cox summary that depends on the time-varying
effect and the event, censoring, and follow-up distributions; it is not a
constant cohort effect \citep{royston2013rmst}. The RMST and landmark
differences do not require proportional hazards. The Cox intervals retained
the original model-based variance and Rubin pooling; the reported rejection
probabilities are empirical operating characteristics under this generating
mechanism.

All three analyses used the same simulated histories and completed data
sets. For each summary and hypothesis, bias and RMSE were calculated
relative to the mean of the complete-data Q9W oracle estimates from this
experiment, with the same reference for the paired source schedules. The
oracle retained exact deaths, LOF, and administrative censoring and used the
same estimators as the MI analyses. Its empirical mean was a finite-sample
benchmark rather than an exact
population value. A favorable rejection required a lower 95\% confidence
limit above zero for the RMST and landmark differences, or an upper 95\%
confidence limit below 1 for the HR (one-sided nominal level 0.025).
Rejection probabilities were summarized as type I error under the null and
power under the alternative. Bias and RMSE are reported in weeks for RMST,
on the log-HR scale for the Cox summary, and in percentage points for the
landmark difference.

\begin{table}[!t]
\centering
\caption{Experiment 1 (DGM: 4-PEM; nonproportional hazards for latent TTP under the alternative; identical LOF hazards across cohorts; no baseline covariates; $n_1=300$ CT, $n_0=600$ RW): operating characteristics under regular and irregular less-frequent RW assessment schedules. Panels A--C report the 52-week RMST difference, HR, and week-45 PFS-probability difference, respectively.}
\label{tab:simulation-nph-results}
{\fontsize{8.5}{10}\selectfont
\setlength{\tabcolsep}{4pt}
\begin{tabularx}{\textwidth}{@{}Xrrrrrr@{}}
\toprule
& \multicolumn{3}{c}{Null} & \multicolumn{3}{c}{Alternative} \\
\cmidrule(lr){2-4}\cmidrule(lr){5-7}
Method & Bias & RMSE & Type I error & Bias & RMSE & Power \\
\midrule
\multicolumn{7}{@{}l}{\textit{Panel A: 52-week RMST difference (weeks)}} \\
\multicolumn{7}{@{}l}{\textit{Regular less-frequent RW DAS (Q12W)}} \\
Unadjusted & -1.133 & 1.602 & 0.003 & -1.149 & 1.672 & 0.287 \\
Weibull MI & 0.205 & 1.162 & 0.043 & 0.195 & 1.238 & 0.686 \\
1-PEM MI & 0.197 & 1.152 & 0.039 & 0.210 & 1.232 & 0.689 \\
Bayesian 5-PEM MI (A1) & 0.024 & 1.141 & 0.030 & 0.022 & 1.221 & 0.631 \\
Bayesian 5-PEM MI (A2) & 0.095 & 1.240 & 0.044 & 0.054 & 1.322 & 0.621 \\
\addlinespace[3pt]
\multicolumn{7}{@{}l}{\textit{Irregular less-frequent RW DAS}} \\
Unadjusted & -4.061 & 4.217 & 0.000 & -4.077 & 4.254 & 0.001 \\
Weibull MI & 0.255 & 1.183 & 0.046 & 0.245 & 1.257 & 0.673 \\
1-PEM MI & 0.230 & 1.159 & 0.042 & 0.243 & 1.237 & 0.679 \\
Bayesian 5-PEM MI (A1) & 0.056 & 1.158 & 0.032 & 0.053 & 1.235 & 0.620 \\
Bayesian 5-PEM MI (A2) & -0.003 & 1.117 & 0.022 & -0.045 & 1.212 & 0.593 \\
\midrule
\multicolumn{7}{@{}l}{\textit{Panel B: HR (bias and RMSE on the log-HR scale)}} \\
\multicolumn{7}{@{}l}{\textit{Regular less-frequent RW DAS (Q12W)}} \\
Unadjusted & 0.063 & 0.101 & 0.005 & 0.050 & 0.099 & 0.984 \\
Weibull MI & -0.012 & 0.076 & 0.044 & -0.007 & 0.084 & 0.999 \\
1-PEM MI & -0.012 & 0.076 & 0.042 & -0.008 & 0.084 & 0.999 \\
Bayesian 5-PEM MI (A1) & -0.001 & 0.076 & 0.026 & 0.000 & 0.084 & 0.998 \\
Bayesian 5-PEM MI (A2) & -0.008 & 0.079 & 0.038 & -0.003 & 0.085 & 0.999 \\
\addlinespace[3pt]
\multicolumn{7}{@{}l}{\textit{Irregular less-frequent RW DAS}} \\
Unadjusted & 0.202 & 0.218 & 0.000 & 0.147 & 0.171 & 0.854 \\
Weibull MI & -0.008 & 0.076 & 0.037 & -0.005 & 0.084 & 0.998 \\
1-PEM MI & -0.007 & 0.076 & 0.033 & -0.005 & 0.084 & 0.998 \\
Bayesian 5-PEM MI (A1) & -0.003 & 0.077 & 0.032 & -0.002 & 0.084 & 0.998 \\
Bayesian 5-PEM MI (A2) & 0.001 & 0.075 & 0.030 & 0.003 & 0.084 & 0.998 \\
\midrule
\multicolumn{7}{@{}l}{\textit{Panel C: Week-45 PFS-probability difference (percentage points)}} \\
\multicolumn{7}{@{}l}{\textit{Regular less-frequent RW DAS (Q12W)}} \\
Unadjusted & -3.593 & 4.763 & 0.001 & -4.275 & 5.512 & 0.894 \\
Weibull MI & -1.011 & 3.030 & 0.009 & -1.022 & 3.464 & 0.991 \\
1-PEM MI & -1.011 & 3.030 & 0.011 & -1.022 & 3.463 & 0.991 \\
Bayesian 5-PEM MI (A1) & 0.137 & 2.865 & 0.024 & 0.150 & 3.310 & 0.998 \\
Bayesian 5-PEM MI (A2) & -0.599 & 2.957 & 0.012 & -0.522 & 3.397 & 0.994 \\
\addlinespace[3pt]
\multicolumn{7}{@{}l}{\textit{Irregular less-frequent RW DAS}} \\
Unadjusted & -14.457 & 14.826 & 0.000 & -15.138 & 15.561 & 0.027 \\
Weibull MI & -2.580 & 3.856 & 0.002 & -2.591 & 4.222 & 0.955 \\
1-PEM MI & -2.576 & 3.856 & 0.000 & -2.587 & 4.221 & 0.954 \\
Bayesian 5-PEM MI (A1) & 0.177 & 2.908 & 0.024 & 0.189 & 3.362 & 0.998 \\
Bayesian 5-PEM MI (A2) & -0.182 & 2.968 & 0.020 & -0.105 & 3.426 & 0.996 \\
\addlinespace[3pt]
\bottomrule
\end{tabularx}
}
\end{table}

Table~\ref{tab:simulation-nph-results} shows a pattern consistent with the
main experiment: MI reduced absolute bias relative to unadjusted analysis, with A1
showing small RMST and landmark biases under both source schedules.
Relative RMSE varied by model and schedule; A2 had lower RMST RMSE than A1
under irregular assessment but higher RMSE under regular assessment.
All MI specifications had small bias for the working log-HR summary.

\subsection{Choice of the number of imputations based on an efficiency argument}
\label{subsec:simulation-fmi}

Conventional applications of MI often address missing covariate values
under a missing-at-random assumption. In our setting, the observed TTP and
LOF intervals constitute coarsened data~\citep{heitjan1991,heitjan1993},
providing bounds on the latent event times. MI reconstructs these times
within the observed intervals under the imputation models and
non-informative interval-censoring assumptions described in
main-manuscript Subsections~\ref{subsec:Basic setup}--\ref{sec:Multiple imputation framework}, before harmonization to a common
assessment schedule.
The fraction of missing information (FMI) summarizes the relative
contribution of this reconstruction uncertainty to treatment-effect
estimation. We calculated FMI separately for the PFS log-HR, RMST difference,
and landmark contrast.

For each observed dataset and estimand, let $\bar U$ denote the average
estimated sampling variance within the $M$ completed datasets and $B$ the
variance of the corresponding treatment-effect estimates across imputations.
Following White et al.~\citep{white2011multiple}, we estimated FMI as
\[
 \widehat{\mathrm{FMI}}=\frac{B}{\bar U+B}.
\]
Here, $\bar U+B$ estimates the total variance in the limit of infinitely
many imputations. A lower FMI indicates that uncertainty about the component
times contributes relatively little to the estimated uncertainty in the
treatment effect under the assumed imputation model.

The harmonization step can map different imputed component times to the
same target visits and hence the same PFS record. Consider a subject whose observed
intervals are $T\in(6,9]$ and $W\in(9,\infty)$ weeks, with death at week~40 and
administrative censoring at week~52. Under a target Q9W schedule, two possible
imputations give
\[
(T,W)=(7,20)\ \text{or}\ (8.5,25)
\quad\Longrightarrow\quad
\bigl(n_9(T),n_9(W)\bigr)=(9,27).
\]
Both give the same harmonized record: PFS is 9~weeks and the event indicator
is 1. The exact TTP and LOF times remain unknown, but their uncertainty does
not change this subject's endpoint. In the extreme case where the harmonized
records are identical for every subject across all imputations, the
treatment-effect estimates are also identical, giving $B=0$ and
$\widehat{\mathrm{FMI}}=0$ when $\bar U>0$.

For choosing $M$, the efficiency argument of White et al.~\citep{white2011multiple}
assesses the precision lost by using finitely many imputations. The pooled
variance $\bar U+(1+M^{-1})B$ equals the limiting variance $\bar U+B$ plus
$B/M$, the extra Monte Carlo variance from using only $M$ imputations.
Using the estimated variance components, their ratio is
\[
\frac{\bar U+(1+M^{-1})B}{\bar U+B}
=\frac{\bar U+B+B/M}{\bar U+B}
=1+\frac{1}{M}\frac{B}{\bar U+B}
=1+\frac{\widehat{\mathrm{FMI}}}{M}.
\]
A ratio close to 1 indicates little loss of precision from using finitely
many imputations. For illustration, $\widehat{\mathrm{FMI}}=0.10$ and $M=30$
give a ratio of $1+0.10/30\approx1.0033$: the estimated variance is only
$0.33\%$ higher than its limiting value, and the reciprocal ratio gives a
relative efficiency of approximately $99.67\%$. Thus, in this example,
additional imputations offer little improvement in the precision of the
pooled estimate.

For reproducibility, White et al.~\citep{white2011multiple} also suggest a practical
rule of thumb: use a number of imputations, $M$, at least as large as
$100\times\widehat{\mathrm{FMI}}$. When several
estimands are considered, this rule is applied to the largest estimated
FMI. The required number also depends on the desired reproducibility of
pooled standard errors \citep{vonhippel2020how}.

Table~\ref{tab:experiment1-fmi} reports the mean of the replication-specific
FMI estimates, expressed as percentages, for both sample sizes and the
nonproportional-hazards extension (see Tables~\ref{tab:simulation-results} and~\ref{tab:simulation-results-fourpiece} in the main manuscript and
Tables~\ref{tab:simulation-small-results}--\ref{tab:simulation-nph-results}
in this Supporting Information for the corresponding operating
characteristics). All reported mean FMI values were below 10\%. Mean FMI was higher
under the irregular RW schedule in every matched comparison. The landmark contrast had higher mean FMI than the log-HR in
every matched comparison; RMST generally did as well. Individual datasets
could have higher FMI than these means. These results support our choice of
$M=30$ for Experiment~1.

\begin{table}[!htbp]
\centering
\caption{Experiment 1: mean FMI (\%).}
\label{tab:experiment1-fmi}
{\fontsize{8.5}{10}\selectfont
\setlength{\tabcolsep}{4pt}
\renewcommand{\arraystretch}{0.93}
\begin{tabularx}{\textwidth}{@{}l*{6}{>{\raggedleft\arraybackslash}X}@{}}
\toprule
& \multicolumn{2}{c}{52-week RMST difference} & \multicolumn{2}{c}{Cox log-HR} & \multicolumn{2}{c}{Week-45 PFS difference} \\
\cmidrule(lr){2-3}\cmidrule(lr){4-5}\cmidrule(lr){6-7}
Method & Regular & Irregular & Regular & Irregular & Regular & Irregular \\
\midrule
\multicolumn{7}{@{}l}{\textit{Large sample: Weibull, null}} \\
Weibull MI & 2.40 & 5.06 & 1.35 & 2.79 & 4.67 & 6.93 \\
1-PEM MI & 2.28 & 4.60 & 1.30 & 2.72 & 4.60 & 6.94 \\
Bayesian 5-PEM MI (A1) & 2.35 & 5.01 & 1.34 & 2.81 & 4.65 & 7.46 \\
Bayesian 5-PEM MI (A2) & 2.32 & 5.04 & 1.34 & 2.83 & 4.66 & 7.36 \\
\midrule
\multicolumn{7}{@{}l}{\textit{Large sample: Weibull, alternative}} \\
Weibull MI & 2.34 & 4.98 & 1.13 & 2.32 & 4.13 & 6.18 \\
1-PEM MI & 2.19 & 4.48 & 1.07 & 2.28 & 4.08 & 6.10 \\
Bayesian 5-PEM MI (A1) & 2.26 & 4.91 & 1.11 & 2.34 & 4.14 & 6.61 \\
Bayesian 5-PEM MI (A2) & 2.26 & 4.95 & 1.13 & 2.39 & 4.17 & 6.60 \\
\midrule
\multicolumn{7}{@{}l}{\textit{Large sample: 4-PEM, null}} \\
Weibull MI & 2.73 & 5.81 & 1.47 & 3.05 & 4.25 & 7.40 \\
1-PEM MI & 2.71 & 5.44 & 1.46 & 2.97 & 4.24 & 7.28 \\
Bayesian 5-PEM MI (A1) & 2.63 & 5.32 & 1.49 & 2.90 & 2.89 & 5.08 \\
Bayesian 5-PEM MI (A2) & 2.71 & 6.01 & 1.58 & 3.46 & 3.70 & 5.67 \\
\midrule
\multicolumn{7}{@{}l}{\textit{Large sample: 4-PEM, alternative}} \\
Weibull MI & 2.64 & 5.68 & 1.12 & 2.31 & 3.52 & 6.08 \\
1-PEM MI & 2.60 & 5.29 & 1.10 & 2.26 & 3.52 & 5.97 \\
Bayesian 5-PEM MI (A1) & 2.49 & 5.15 & 1.13 & 2.19 & 2.40 & 4.15 \\
Bayesian 5-PEM MI (A2) & 2.88 & 6.16 & 1.44 & 2.80 & 3.20 & 4.75 \\
\midrule
\multicolumn{7}{@{}l}{\textit{Large sample: 4-PEM with delayed TTP effect, alternative}} \\
Weibull MI & 2.28 & 5.01 & 0.97 & 1.96 & 3.26 & 5.79 \\
1-PEM MI & 2.26 & 4.66 & 0.97 & 1.91 & 3.26 & 5.68 \\
Bayesian 5-PEM MI (A1) & 2.14 & 4.51 & 0.97 & 1.83 & 2.27 & 3.99 \\
Bayesian 5-PEM MI (A2) & 2.25 & 5.18 & 1.01 & 2.06 & 2.95 & 4.49 \\
\midrule
\multicolumn{7}{@{}l}{\textit{Small sample: Weibull, null}} \\
Weibull MI & 4.52 & 7.10 & 4.58 & 5.96 & 7.01 & 9.24 \\
1-PEM MI & 2.51 & 4.91 & 1.64 & 3.22 & 4.83 & 7.17 \\
Bayesian 5-PEM MI (A1) & 2.44 & 4.99 & 1.51 & 3.08 & 4.50 & 7.13 \\
Bayesian 5-PEM MI (A2) & 2.45 & 4.98 & 1.53 & 3.09 & 4.80 & 7.65 \\
\midrule
\multicolumn{7}{@{}l}{\textit{Small sample: Weibull, alternative}} \\
Weibull MI & 2.98 & 5.60 & 2.33 & 3.53 & 4.82 & 6.81 \\
1-PEM MI & 2.32 & 4.71 & 1.27 & 2.64 & 4.19 & 6.24 \\
Bayesian 5-PEM MI (A1) & 2.34 & 4.87 & 1.26 & 2.60 & 3.95 & 6.27 \\
Bayesian 5-PEM MI (A2) & 2.35 & 4.85 & 1.28 & 2.61 & 4.26 & 6.75 \\
\midrule
\multicolumn{7}{@{}l}{\textit{Small sample: 4-PEM, null}} \\
Weibull MI & 4.78 & 7.84 & 4.46 & 6.11 & 6.59 & 9.50 \\
1-PEM MI & 2.88 & 5.68 & 1.72 & 3.34 & 4.43 & 7.54 \\
Bayesian 5-PEM MI (A1) & 2.63 & 5.15 & 1.58 & 3.01 & 2.17 & 4.50 \\
Bayesian 5-PEM MI (A2) & 3.06 & 6.12 & 2.06 & 3.77 & 3.84 & 6.34 \\
\midrule
\multicolumn{7}{@{}l}{\textit{Small sample: 4-PEM, alternative}} \\
Weibull MI & 3.14 & 6.26 & 1.94 & 3.17 & 4.00 & 6.57 \\
1-PEM MI & 2.65 & 5.42 & 1.20 & 2.43 & 3.57 & 6.07 \\
Bayesian 5-PEM MI (A1) & 2.53 & 5.04 & 1.22 & 2.30 & 1.84 & 3.65 \\
Bayesian 5-PEM MI (A2) & 2.98 & 6.02 & 1.58 & 2.81 & 3.24 & 5.24 \\
\bottomrule
\end{tabularx}
\par\smallskip
\begin{minipage}{\textwidth}
\fontsize{8}{9.5}\selectfont\raggedright
\textit{Note:} Entries are percentages, calculated as $100\times\widehat{\mathrm{FMI}}$ within each simulation replication and then averaged across replications, where $\widehat{\mathrm{FMI}}=B/(\bar U+B)$.
Regular and irregular refer to the RW source assessment schedule.
Large samples use $n_1=300$, $n_0=600$; small samples use $n_1=50$, $n_0=100$.
The large-sample 4-PEM null results also apply to the delayed-effect scenario. All MI analyses use $M=30$.
\end{minipage}
}
\end{table}

\FloatBarrier

\section{Additional details for Experiment 2}
\label{sec:experiment2-supp}

Sections~\ref{subsec:experiment2-dgm}--\ref{subsec:experiment2-performance}
give the DGM, marginal-HR reference construction, and
analysis and performance evaluation for Experiment 2.
Section~\ref{subsec:conditional-ttp-predictive} details the posterior
predictive distribution used for conditional TTP imputation.

\subsection{DGM and observed data}
\label{subsec:experiment2-dgm}

Let $X=(X_1,X_2,X_3)$ denote baseline covariates, let $A=1$ and $A=0$
denote membership in the CT and RW cohorts, respectively, and let
$e(X)=\Pr(A=1\mid X)$.
The mutually independent baseline covariates followed
$X_1,X_3\sim N(0,1)$ and $X_2\sim\operatorname{Bernoulli}(0.42)$. Source
membership was generated from
\begin{equation}
  \operatorname{logit}\{e(X)\}
  =\alpha_0+0.75X_1+0.65X_2+0.50X_3,
  \label{eq:att-mi-propensity}
\end{equation}
where $\alpha_0\approx-1.0970$ was calibrated to give $\Pr(A=1)=1/3$.

Let $T$ and $W$ denote latent TTP and LOF times, respectively. For
$Z\in\{T,W\}$, let
\[
  H_Z(t)=\sum_{j=1}^{5}h_{Zj}\Delta_j(t),
  \qquad
  \Delta_j(t)=\max\{0,\min(t,\kappa_j)-\kappa_{j-1}\},
\]
with the fixed equal-width A1 cutpoint grid
$(\kappa_0,\ldots,\kappa_5)=(0,13,26,39,52,\infty)$. The weekly baseline
hazards for TTP and LOF were
\[
  h_T=(0.012,0.020,0.010,0.022,0.014),
  \qquad
  h_W=(0.003,0.004,0.003,0.005,0.004).
\]
The covariate predictors were
\[
  \eta_T(x)=0.45x_1+0.55x_2+0.30x_3,
  \qquad
  \eta_W(x)=0.15x_1+0.10x_2+0.10x_3.
\]
For cohort $a\in\{0,1\}$, the conditional survival functions used to generate
the data and calculate the target were
\begin{align*}
  S_{T,a}(t\mid x)
  &=\exp\left[-H_T(t)
    \exp\{\eta_T(x)+a(\beta_0+\beta_1x_2)\}\right],\notag\\
  S_{W,a}(t\mid x)
  &=\exp\left[-H_W(t)\exp\{\eta_W(x)\}\right].
\end{align*}
Thus, the conditional LOF law was identical in the two cohorts. The null used $\beta_0=\beta_1=0$. The heterogeneous alternative used
$\beta_0=\log(0.72)$ and $\beta_1=\log(0.90/0.72)$, giving conditional
CT-versus-RW TTP HRs of 0.72 when $X_2=0$ and 0.90 when $X_2=1$. These are
covariate-specific conditional HRs; neither equals the common-Q6W marginal HR
targeted by the Cox analysis using average treatment effect on the treated
(ATT) weights.

Within each cohort, TTP and LOF were generated independently conditional on
$X$. Death time $O$ was independent of $X$, TTP, and LOF within cohort and
followed the Experiment 1 Weibull specification,
\[
  \Pr(O>t\mid A=a)=\exp\{-(t/c_a)^{1.1}\}.
\]
The RW scale was $c_0=520$ weeks. The CT scale was $c_1=520$ weeks under
the null and $c_1\approx723.0258$ weeks under the alternative.
Thus the alternative combines heterogeneous conditional TTP effects with a
cohort difference in death, while retaining the common conditional LOF law.
The endpoint-only imputation analyses omit the generating covariates from
their component models, whereas the covariate-conditional analysis includes
all three covariates as described in
Section~\ref{subsec:experiment2-performance}. All ATT-weighted analyses use
the same propensity model and fixed weights.

Each replication contained 300 CT and 600 RW participants, with baseline
covariates sampled from the source-specific distributions implied by
Equation~\eqref{eq:att-mi-propensity}. CT and RW participants had nominal
Q6W and Q12W source assessments, respectively, with administrative follow-up
through week 72. Assessment times received independent Gaussian
$N(0,0.5^2)$-week perturbations, while the target schedule was deterministic Q6W.

Observed endpoint records were derived from each participant's source
assessments. Progression and LOF contributed interval- or right-censored
records according to the available assessments, whereas death times were
retained exactly. Observed PFS combined documented progression and death,
with censoring determined by LOF or the administrative limit.

\subsection{Common-Q6W marginal HR target}
\label{subsec:experiment2-target}

\runinhead{\textbf{Common-schedule endpoint.}}
We construct the common endpoint using deterministic Q6W assessments and
administrative follow-up through week 72, retaining exact death times.
The endpoint follows the mapping in main-manuscript Subsection~\ref{sec:Multiple imputation framework},
with the observation conventions described in
Section~\ref{subsec:experiment2-dgm}. The same construction applies to
every completed data set and to the latent reference endpoints.

\runinhead{\textbf{Superpopulation reference.}}
We approximate the marginal target numerically using a large reference
sample generated independently of the Monte Carlo replications, following
Austin~\citep{austin2016variance} and Austin, Thomas, and
Rubin~\citep{austin2020covariate}. Let $F_X$ denote the baseline covariate law
in Section~\ref{subsec:experiment2-dgm}. The CT target population has
\[
 dF_{X\mid A=1}(x)=\frac{e(x)}{\Pr(A=1)}\,dF_X(x),
 \qquad X_i\overset{\mathrm{iid}}{\sim}F_{X\mid A=1},\quad i=1,\ldots,n.
\]
For each sampled $X_i$, we generate potential TTP, LOF, and death times for both
cohorts from the laws in
Section~\ref{subsec:experiment2-dgm}, with $a=1$ for CT and $a=0$ for RW.
The two potential histories share component-specific random numbers;
TTP, LOF, and death use independent streams. Applying the common endpoint
mapping yields $\mathcal D_{\mathrm{CT}}^H(6)$ and
$\mathcal D_{\mathrm{RW}}^H(6)$, each containing one endpoint for every
sampled covariate vector. Both potential cohorts therefore have the CT
covariate distribution.

Let $\ell_{\mathrm{Efron},n}$ denote the unit-weight Cox partial
log-likelihood on these $2n$ records, with the cohort indicator as the sole
covariate and Efron's approximation for tied events.
Specifically, the fitted working model for harmonized PFS is
$h(t\mid a)=h_0(t)\exp(\theta a)$, with $a=1$ for CT and $a=0$ for RW;
the baseline covariates $X$ enter the generation of potential outcomes but
are not included in this Cox regression.
Each reference record receives weight 1 because both potential cohorts
already have the CT covariate distribution, so the sampling design supplies
the ATT standardization.
In the ATT-weighted Monte Carlo analyses below, propensity weights instead
provide this standardization for the original simulated cohorts, which have
different covariate distributions.
The marginal log-HR target is the population limit
\[
 \theta_{\mathrm{ATT,Q6W}}
 =\underset{n\to\infty}{\operatorname{plim}}\;
   \underset{\theta}{\operatorname{arg\,max}}\;
   \ell_{\mathrm{Efron},n}\!\left(
     \theta;\mathcal D_{\mathrm{CT}}^H(6),
     \mathcal D_{\mathrm{RW}}^H(6)\right).
\]
The reference calculation used $n=1{,}000{,}000$ CT target subjects, with two
potential endpoints per subject. Maximizing this partial log-likelihood
and exponentiating the fitted coefficient gave the alternative reference
HR 0.8215 (log HR $-0.1966$); the same-law null has target HR 1 by symmetry.
The target is a marginal
Cox summary under the common schedule and its censoring rules. It need not
equal an average of the conditional TTP HRs, and a constant marginal HR
over time is not imposed.

\FloatBarrier

\subsection{Marginal Cox analysis and performance measures}
\label{subsec:experiment2-performance}

\begin{figure}[!t]
\centering
\resizebox{0.66\linewidth}{!}{%
\begin{tikzpicture}[
  x=1mm,y=1mm,
  every node/.style={font=\fontsize{9}{10.5}\selectfont,align=center},
  box/.style={draw=black!65,line width=0.6pt,rounded corners=1.5mm,
    fill=black!2,inner sep=2.5mm,text width=64mm,minimum height=24mm},
  wide/.style={box,text width=137mm,minimum height=14mm},
  arrow/.style={-{Latex[length=2.2mm,width=1.6mm]},line width=0.7pt,
    draw=black!75}
]
\node[wide] (data) at (0,0) {
  \textbf{Original observed data in one replication}\\[2pt]
  Cohort membership, fully observed baseline covariates,
  source intervals, and exact death times
};

\node[box] (fit) at (-38,-26) {
  \textbf{Step 1: Fit component models}\\[2pt]
  TTP and LOF models fitted within cohort\\
  Endpoint-only or covariate-conditional MI\\
  Posterior draws; no ATT weights
};
\node[box] (ps) at (38,-26) {
  \textbf{Step 3: Fit propensity model once}\\[2pt]
  Cohort model using observed baseline covariates\\
  Calculate ATT weights once\\
  Can run before or alongside Steps 1--2
};

\node[box] (mi) at (-38,-57) {
  \textbf{Step 2: Impute and harmonize}\\[2pt]
  Draw latent TTP and LOF times within source intervals\\
  Retain exact deaths and reconstruct Q6W PFS\\
  Create $M=30$ completed data sets
};
\node[box,fill=white] (weights) at (38,-57) {
  \textbf{One set of estimated ATT weights}\\[2pt]
  CT: weight one; RW: propensity odds\\
  Reuse across all $M$ completed data sets\\
  and the observed-PFS analysis
};

\node[box,text width=118mm,minimum height=20mm] (cox) at (0,-89) {
  \textbf{Step 4: Analyze each completed data set}\\[2pt]
  Cohort-only Cox model using the same ATT weights\\
  Estimate the log HR and its robust variance
};
\node[box,text width=118mm,minimum height=20mm] (pool) at (0,-117) {
  \textbf{Step 5: Pool the log HRs and variances}\\[2pt]
  Apply Rubin's rules across the $M$ completed data sets\\
  Exponentiate the pooled log HR and confidence limits
};

\coordinate (split) at (0,-11);
\draw[arrow] (data.south) -- (split) -| (fit.north);
\draw[arrow] (split) -| (ps.north);
\draw[arrow] (fit.south) -- (mi.north);
\draw[arrow] (ps.south) -- (weights.north);
\draw[arrow] (mi.south) -- ([xshift=-38mm]cox.north);
\draw[arrow] (weights.south) -- ([xshift=38mm]cox.north);
\draw[arrow] (cox.south) -- (pool.north);
\end{tikzpicture}%
}
\caption{Endpoint MI with ATT weighting in one original data set.
Propensity estimation is a separate baseline-data calculation whose weights
are reused across imputations. Arrows indicate computational dependencies.
For the unweighted endpoint-only MI analysis, Step 4 uses unit weights on
the same completed endpoints. Observed-PFS analyses bypass Steps 1--2 and
Step 5 and fit one Cox model, with unit or estimated ATT weights.}
\label{fig:mi-att-workflow}
\end{figure}
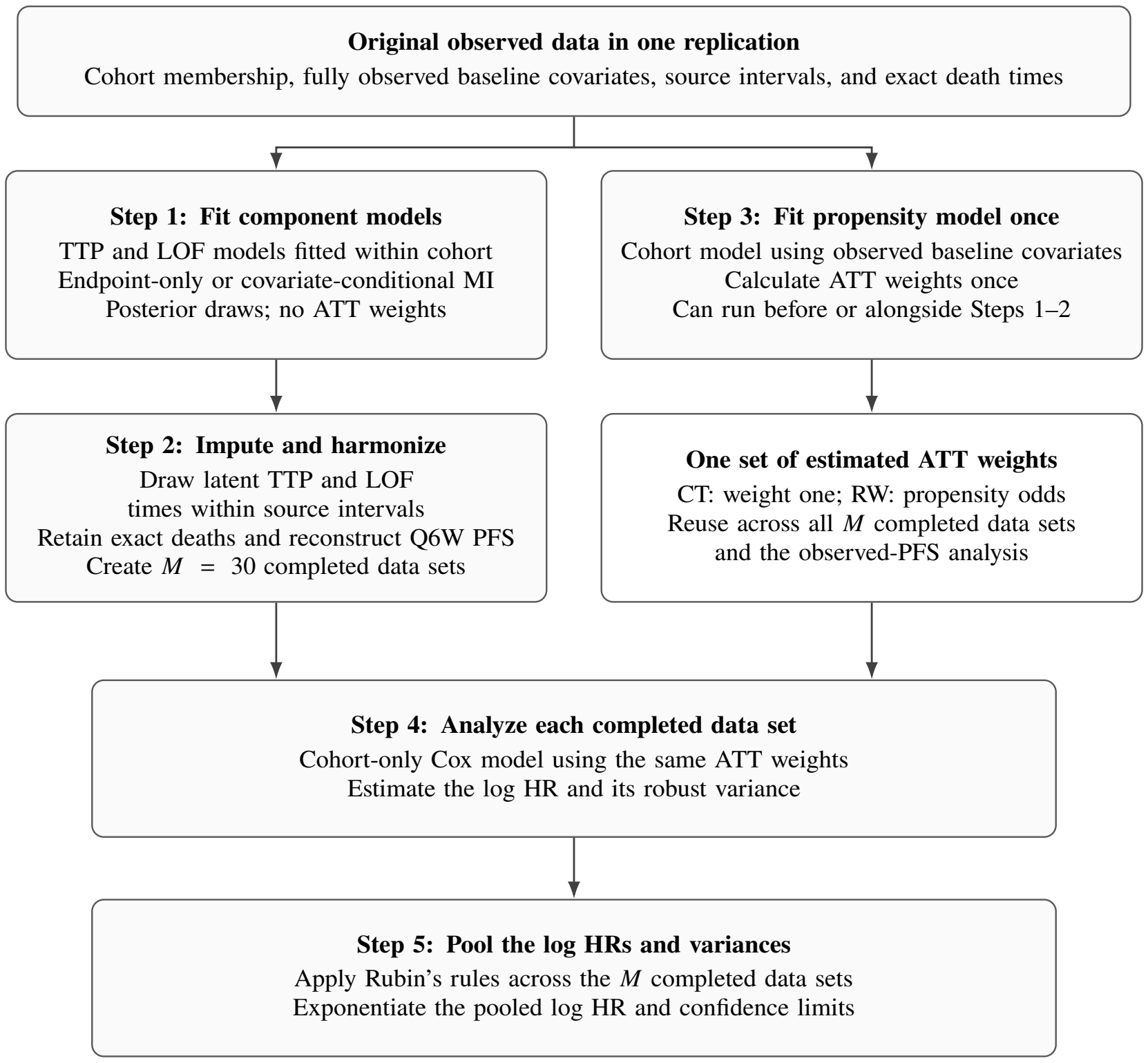

We compare observed PFS with and without ATT weighting, endpoint-only MI
with and without ATT weighting, and conditional MI with ATT weighting.
Figure~\ref{fig:mi-att-workflow} summarizes the shared framework.
Propensity estimation uses the fully observed baseline covariates and can
be performed before or alongside endpoint imputation. This differs from
the MI procedure for partially observed covariates described by
Leyrat et al.~\citep{leyrat2019propensity}, which refits the propensity model
within each covariate-imputed data set before pooling treatment-effect
estimates using Rubin's rules.

Within one original data set, let $i=1,\ldots,n$ index participants,
$A_i=a$ denote cohort membership ($a=1$ for CT and $a=0$ for RW),
$X_i$ denote the fully observed baseline covariates, and $Z\in\{T,W\}$
denote a latent component. Let $m=1,\ldots,M$ index imputations and
$\tau$ denote the target assessment spacing, following the main-manuscript
notation.

\runinhead{\textbf{Step 1: Fit the component models.}}
Fit the models in main-manuscript Subsections~\ref{subsec:flexible-pem-imputation}--\ref{subsec:conditional-mi} separately within
each cohort. With the cohort index $a$ restored, the likelihoods are:
\begin{itemize}[leftmargin=1.5em,itemsep=3pt,topsep=4pt,parsep=0pt]
\item \emph{Endpoint-only MI:}
\[
  L_{Z,a}(\boldsymbol\lambda_{Z,a};\mathbf z_{\mathrm{obs},a})
  =\prod_{i:A_i=a}\left\{
    S_{Z,a}(L_i^Z\mid\boldsymbol\lambda_{Z,a})
    -S_{Z,a}(R_i^Z\mid\boldsymbol\lambda_{Z,a})
  \right\}.
\]
\item \emph{Conditional MI:}
\begin{equation}
  L_{Z,a}(\boldsymbol\lambda_{Z,a},\boldsymbol\beta_{Z,a};
          \mathbf z_{\mathrm{obs},a},\mathbf x_{\mathrm{obs},a})
  =\prod_{i:A_i=a}\left\{
    S_{Z,a}(L_i^Z\mid\boldsymbol\lambda_{Z,a},\boldsymbol\beta_{Z,a},X_i)
    -S_{Z,a}(R_i^Z\mid\boldsymbol\lambda_{Z,a},\boldsymbol\beta_{Z,a},X_i)
  \right\}.
  \label{eq:conditional-component-likelihood}
\end{equation}
\end{itemize}
Here $\mathbf z_{\mathrm{obs},a}$ and $\mathbf x_{\mathrm{obs},a}$
collect the observed component intervals and baseline covariates in cohort
$a$, respectively. The priors follow those subsections. Both the propensity-score
and conditional imputation models use the same unstandardized covariates
$X_1$, $X_2$, and $X_3$ as additive linear terms.

\runinhead{\textbf{Step 2: Impute and assemble the common-schedule endpoints.}}
For each imputation, draw parameters from each cohort--component posterior
and share that draw across its participants. With $F_{Z,a}=1-S_{Z,a}$,
endpoint-only MI draws
\[
  Z_i^{(m)}\sim
  F_{Z,a}\bigl(\,\cdot\mid\boldsymbol\lambda_{Z,a}^{(m)}\bigr)
  \ \big|\ L_i^Z<Z_i^{(m)}\leq R_i^Z.
\]
Conditional MI instead uses
$F_{Z,a}(\,\cdot\mid\boldsymbol\lambda_{Z,a}^{(m)},
\boldsymbol\beta_{Z,a}^{(m)},X_i)$, with baseline hazards and coefficients
drawn jointly. For $a=1$ (CT) and $a=0$ (RW), assemble the cohort-specific
completed data sets $\mathcal D_{\mathrm{CT}}^{H,(m)}(\tau)$ and
$\mathcal D_{\mathrm{RW}}^{H,(m)}(\tau)$, respectively, using the target-DAS
mapping in main-manuscript Subsection~\ref{sec:Multiple imputation framework} and the observation conventions
in Section~\ref{subsec:experiment2-dgm}. The endpoint-only weighted and
unweighted analyses share the same completed data sets.

\runinhead{\textbf{Step 3: Estimate ATT weights separately from MI.}}
Fit the baseline propensity model once using the original $(A_i,X_i)$:
\[
  \widehat e_i=\widehat{\Pr}(A_i=1\mid X_i),
  \qquad
  \widehat w_i=A_i+(1-A_i)\frac{\widehat e_i}{1-\widehat e_i}.
\]
Reuse these weights across all completed data sets and the observed-PFS
analysis.

\runinhead{\textbf{Step 4: Analyze each completed data set.}}
For each imputation, fit the cohort-only Cox model to the combined data
$\left(\mathcal D_{\mathrm{CT}}^{H,(m)}(\tau),
\mathcal D_{\mathrm{RW}}^{H,(m)}(\tau)\right)$:
\[
  h^{(m)}(t\mid A_i)=h_0^{(m)}(t)\exp\{\beta^{(m)}A_i\}.
\]
Use case weights $\widehat w_i$ and obtain the log-HR estimate
$\hat\beta^{(m)}$ and robust variance $U^{(m)}$.
Use unit weights for unweighted analyses. Apply the same Cox analysis
directly to source-specific PFS for the observed-PFS comparators.
In Experiment 2, $\tau=6$ weeks because the MI analyses harmonize both
cohorts to a common Q6W assessment schedule.

In R, this can be implemented as
\texttt{survival::coxph(survival::Surv(time, event) \textasciitilde{} A,
data = d, weights = w, robust = TRUE, ties = "efron")},
where \texttt{d} contains one completed PFS record per participant and
\texttt{w} contains the fixed ATT weights $\widehat w_i$.
This uses Efron's approximation for ties and robust sandwich variance~\cite{lin1989robust,binder1992cox}.

\runinhead{\textbf{Step 5: Pool the estimates.}}
Following Example 1 of main-manuscript Subsection~\ref{sec:Multiple imputation framework}, Rubin's rules give
\[
  \bar\beta=M^{-1}\sum_{m=1}^{M}\hat\beta^{(m)},
  \qquad
  T=\bar U+(1+M^{-1})B,
\]
where $T$ is the total variance, $\bar U$ is the mean of $U^{(m)}$,
and $B$ is the sample variance
of $\hat\beta^{(m)}$ across imputations. Exponentiate
$\bar\beta$ and its log-scale confidence limits, using the finite-$M$
$t$ approximation (or its normal limit when $B=0$). Observed-PFS analyses use normal Wald
limits without pooling. The variance calculation conditions on the
estimated ATT weights and does not add propensity-model estimation
uncertainty.

\runinhead{\textbf{Performance measures.}}
Bias and RMSE compare the final log-HR estimates with the common-Q6W ATT
benchmark in Section~\ref{subsec:experiment2-target}; empirical SD measures
variation around each analysis's Monte Carlo mean. Mean HR is the
exponentiated mean log-HR, or geometric mean HR. Unweighted analyses need
not target the ATT population, so their deviations from this benchmark
can also reflect baseline case-mix differences.

\FloatBarrier

\subsection{Posterior predictive distribution of TTP in conditional MI}
\label{subsec:conditional-ttp-predictive}

We expand the two ingredients of main-manuscript Equation~\eqref{eq:posterior-predictive-decomposition} for the
conditional TTP model in Subsection~\ref{subsec:conditional-mi}, as used for ATT-weighted marginal
HR estimation in Experiment 2. The latent-time reconstruction itself does
not depend on the choice of PFS summary; RMST or landmark contrasts would
require their corresponding completed-data analyses and pooling. Here,
we describe the conditional MI step used in the marginal-HR analysis.
Fix one cohort $a\in\{0,1\}$,
with $n_a$ participants indexed by $i=1,\ldots,n_a$, and suppress the cohort
index on the model parameters and distributions below. The calculation is
performed separately for CT and RW. Following the main-manuscript notation, let
$\mathbf t_{\mathrm{obs}}=\{(L_i^T,R_i^T]\}_{i=1}^{n_a}$,
$\mathbf x_{\mathrm{obs}}=\{X_i\}_{i=1}^{n_a}$, and
$\mathbf t_{\mathrm{mis}}=(T_1,\ldots,T_{n_a})$ denote the observed TTP
intervals, fully observed covariates, and latent TTP times to be imputed.
Here $X_i$ contains the original, unstandardized covariates used in both
the propensity-score and conditional imputation models. Define
$\boldsymbol\theta_T=(\boldsymbol\lambda_T^\top,
\boldsymbol\beta_T^\top)^\top$, where
$\boldsymbol\lambda_T=(\lambda_{T1},\ldots,\lambda_{TK})^\top$ contains
the baseline hazards and $\boldsymbol\beta_T\in\mathbb R^p$ contains the
covariate coefficients. Experiment 2 uses $K=5$ and $p=3$.
These coefficients are distinct from the scalar cohort coefficient
$\beta^{(m)}$ in the completed-data Cox analysis of
Section~\ref{subsec:experiment2-performance}.

Conditioning explicitly on the covariates gives
\begin{equation*}
 f_T(\mathbf t_{\mathrm{mis}}\mid
       \mathbf t_{\mathrm{obs}},\mathbf x_{\mathrm{obs}})
 =\int
 \underbrace{f_T(\mathbf t_{\mathrm{mis}}\mid
       \boldsymbol\theta_T,\mathbf t_{\mathrm{obs}},\mathbf x_{\mathrm{obs}})}_{
       \substack{\text{conditional distribution of}\\
                 \text{the latent TTP times}}}
 \quad
 \underbrace{\pi_T(\boldsymbol\theta_T\mid
       \mathbf t_{\mathrm{obs}},\mathbf x_{\mathrm{obs}})}_{
       \substack{\text{posterior distribution of}\\
                 \text{the imputation-model parameters}}}
 \,d\boldsymbol\theta_T.
\end{equation*}
The first factor describes latent-time uncertainty for fixed parameters;
the second describes parameter uncertainty. The integral averages the
first distribution over the second and is a posterior predictive
distribution, rather than an observed-data likelihood.

\runinhead{\textbf{First ingredient: the interval-restricted TTP distribution.}}
Using the cutpoints and exposure function $e_k(t)$ of main-manuscript
Subsection~\ref{subsec:flexible-pem-imputation}, let
$H_T(t\mid\boldsymbol\lambda_T)=\sum_{k=1}^{K}\lambda_{Tk}e_k(t)$
and $r_i(\boldsymbol\beta_T)=\exp(X_i^\top\boldsymbol\beta_T)$.
For $\kappa_{k-1}\leq t<\kappa_k$, the conditional model has
\begin{equation*}
\begin{aligned}
 h_T(t\mid\boldsymbol\theta_T,X_i)&=\lambda_{Tk}r_i(\boldsymbol\beta_T),
 \\[2pt]
 S_T(t\mid\boldsymbol\theta_T,X_i)
   &=\exp\{-r_i(\boldsymbol\beta_T)H_T(t\mid\boldsymbol\lambda_T)\},
 \\[2pt]
 f_T(t\mid\boldsymbol\theta_T,X_i)
   &=h_T(t\mid\boldsymbol\theta_T,X_i)S_T(t\mid\boldsymbol\theta_T,X_i).
\end{aligned}
\end{equation*}
Under the conditional-independence and ignorable interval-observation
assumptions stated in main-manuscript Subsection~\ref{subsec:conditional-mi}, the first factor is
\begin{equation}
 f_T(\mathbf t_{\mathrm{mis}}\mid
       \boldsymbol\theta_T,\mathbf t_{\mathrm{obs}},\mathbf x_{\mathrm{obs}})
 =\prod_{i=1}^{n_a}
 \frac{f_T(T_i\mid\boldsymbol\theta_T,X_i)
       \ind\{L_i^T<T_i\leq R_i^T\}}
      {S_T(L_i^T\mid\boldsymbol\theta_T,X_i)
       -S_T(R_i^T\mid\boldsymbol\theta_T,X_i)}.
\label{eq:conditional-ttp-truncated}
\end{equation}
Each denominator is the probability of that participant's observed
interval and normalizes the density over that interval. The conventions
$S_T(0\mid\boldsymbol\theta_T,X_i)=1$ and
$S_T(\infty\mid\boldsymbol\theta_T,X_i)=0$ include left and right
censoring. In particular, right censoring gives a denominator
$S_T(L_i^T\mid\boldsymbol\theta_T,X_i)$ and allows draws beyond $L_i^T$.
The coefficient vector $\boldsymbol\beta_T$ enters both the density and
its normalizing probability through $r_i(\boldsymbol\beta_T)$; restricting
the draw to the observed interval does not remove this dependence.

\runinhead{\textbf{Second ingredient: the joint parameter posterior.}}
Specializing Equation~\eqref{eq:conditional-component-likelihood} to
$Z=T$, suppressing the cohort index, and using the within-cohort
indexing defined above gives the observed-data likelihood
\begin{equation*}
 L_T(\boldsymbol\theta_T;
     \mathbf t_{\mathrm{obs}},\mathbf x_{\mathrm{obs}})
 =\prod_{i=1}^{n_a}
 \left\{S_T(L_i^T\mid\boldsymbol\theta_T,X_i)
       -S_T(R_i^T\mid\boldsymbol\theta_T,X_i)\right\}.
\end{equation*}
It does not use the normalized latent-time densities in
Equation~\eqref{eq:conditional-ttp-truncated} as observed-data likelihood
contributions. With the prior density $p_T(\boldsymbol\theta_T)$ used in
main-manuscript Subsections~\ref{subsec:flexible-pem-imputation}--\ref{subsec:conditional-mi}, the posterior is
\begin{equation}
 \pi_T(\boldsymbol\theta_T\mid
       \mathbf t_{\mathrm{obs}},\mathbf x_{\mathrm{obs}})
 =\frac{L_T(\boldsymbol\theta_T;
       \mathbf t_{\mathrm{obs}},\mathbf x_{\mathrm{obs}})
       p_T(\boldsymbol\theta_T)}
      {\displaystyle\int L_T(\boldsymbol\vartheta_T;
       \mathbf t_{\mathrm{obs}},\mathbf x_{\mathrm{obs}})
       p_T(\boldsymbol\vartheta_T)\,d\boldsymbol\vartheta_T}.
 \label{eq:conditional-ttp-parameter-posterior}
\end{equation}
The prior assigns independent
$\lambda_{Tk}\sim\operatorname{Gamma}(a_T,b_T)$, with shape $a_T$ and
rate $b_T$, and $\beta_{Tr}\sim N(0,s_r^2)$. Experiment 2 uses
$a_T=b_T=0.1$ and $s_r=2.5$. Although the priors are independent, the
likelihood generally induces posterior dependence between baseline
hazards and coefficients. Both are therefore retained together in each
joint posterior draw. ATT weights do not enter this likelihood or
posterior; they enter the subsequent marginal Cox analysis via weighted
Cox regression.

\runinhead{\textbf{Posterior predictive sampling.}}
For imputation $m$, draw
$\boldsymbol\theta_T^{(m)}=(\boldsymbol\lambda_T^{(m)\top},
\boldsymbol\beta_T^{(m)\top})^\top$ from
Equation~\eqref{eq:conditional-ttp-parameter-posterior}. Share that draw
across participants in the cohort and independently draw each $T_i^{(m)}$
from its factor in Equation~\eqref{eq:conditional-ttp-truncated}, using
$r_i^{(m)}=\exp\{X_i^\top\boldsymbol\beta_T^{(m)}\}$. Thus the sampled
coefficients determine the distribution of the latent times, while
$X_i$ and the observed interval bounds remain fixed across imputations.
Replacing the coefficient draws by posterior means would omit their
posterior uncertainty from this step. Conditional independence of the
latent-time draws holds given the shared parameters; it need not hold
after the parameters have been integrated out. Restricting
$\boldsymbol\beta_T=\mathbf 0$ throughout the likelihood, parameter
posterior, and latent-time distribution recovers endpoint-only MI.
The analogous construction applies to LOF with $T$ replaced by $W$.
The completed component times then enter the common-schedule PFS mapping
and analysis described in Section~\ref{subsec:experiment2-performance}.

\runinhead{\textbf{Stan implementation.}}
Conditional MI in Experiment 2 and the non-small-cell lung cancer case study extends
Listing~\ref{lst:stan-5pem-consistency} to include covariates within each
cohort and component model. The \texttt{data} block adds the number of
predictors \texttt{P} and the design matrix \texttt{X}; the
\texttt{parameters} block adds the coefficient vector \texttt{beta}.
In the \texttt{model} block, each participant's cumulative hazard is
multiplied by $\exp(X_i^\top\boldsymbol\beta_T)$. Thus, the log-survival
terms at both interval bounds become
$-\exp(X_i^\top\boldsymbol\beta_T)H_T(t\mid\boldsymbol\lambda_T)$,
while the right- and interval-censoring likelihood contributions retain
the forms in Listing~\ref{lst:stan-5pem-consistency}.

The baseline hazards retain independent $\operatorname{Gamma}(0.1,0.1)$ priors.
The statement \texttt{beta \textasciitilde{} normal(0, 2.5)} assigns
independent $N(0,2.5^2)$ priors to the coefficients. For a one-unit increase
in a coded predictor, the implied 95\% prior interval for the conditional
component HR is
$\bigl(\exp(-1.96\times2.5),\exp(1.96\times2.5)\bigr)
\approx(0.0074,134.3)$, giving a broad prior for each covariate effect.
Joint posterior draws of \texttt{lambda} and \texttt{beta} are kept paired
in the subsequent R imputation step, which draws latent times from the
corresponding covariate-conditional distributions restricted to the
observed intervals. The same construction applies to TTP and LOF,
separately within each cohort.

\section{Additional details for the case studies}
\label{sec:case-studies-supp}

Both case studies compared analyses of observed PFS with Weibull MI, 1-PEM MI,
and Bayesian 5-PEM MI under the A1 and A2 cutpoint rules. Separate TTP and LOF
models were fitted within each cohort. The Bayesian models assigned independent
$\operatorname{Gamma}(0.1,0.1)$ priors to the five baseline hazards.
A1 used common boundaries $(0,13,26,39,52,\infty)$; A2 used the cohort-specific
empirical 20th, 40th, 60th, and 80th percentiles of finite TTP interval upper
endpoints. Each cohort's grid was shared by its TTP and LOF models and held
fixed across imputations. Each Bayesian fit used one chain with 500 warm-up
iterations and 500 retained draws. Each MI specification produced $M=30$
completed data sets, and estimates and complete-data variances were combined
using Rubin's rules.

\subsection{Metastatic prostate cancer case study}
\label{sec:prostate-case-supp}

\subsubsection{Dataset, assessment schedules, and interval construction}

The case study used the metastatic prostate cancer dataset distributed by Zhu
and Tang~\citep{zhu2022proper}. The dataset comprises 340 records and no baseline
covariates: 170 external-control records
under a nominal Q12W DAS and 170 trial-treatment records under a nominal Q9W
DAS. Time is measured in weeks. The observed outcomes comprise
163 documented progressions, 20 exact deaths, and 157 censored or LOF records.
The Q9W trial schedule was the target DAS. All analyses were unweighted,
and the imputation models did not include baseline covariates.

Let $(L_i^T,R_i^T]$ and $(L_i^W,R_i^W]$ denote the TTP and LOF intervals for
one record. For a documented progression,
$L_i^T$ was the last non-progressive assessment and $R_i^T$ was the documented
PFS-event time. For an exact-death record without documented progression,
$L_i^T$ was the last non-progressive assessment and $R_i^T$ was death. For other
non-event records, TTP was right-censored at the observed PFS time. For a
non-event LOF record, $L_i^W$ was the last documented progression-free time and
$R_i^W$ was the first missed assessment. LOF was right-censored at the PFS
event time for a documented progression or exact death. Exact death and the
available administrative limit were retained separately when the completed
PFS endpoint was assembled.

Completed PFS endpoints were constructed under the common Q9W target DAS
using the rule in main-manuscript Subsection~\ref{sec:Multiple imputation framework}. Each Bayesian fit in this
case study used one chain with 500 warm-up iterations and 500 retained draws.

\subsubsection{Diagnostic calculations}

\runinhead{\textbf{Weibull probability-plot calculation.}}
Within each cohort, the documented-progression subset comprised records with a
PFS event observed before exact death. A Kaplan--Meier curve was fitted to the
documented progression times. At times for which
$0<\widehat S(t)<1$, the plotted coordinates were
$\log(t)$ and $\log\{-\log \widehat S(t)\}$. Cohort-specific least-squares
lines were fitted and shown as dashed lines. We used this plot to assess whether
the documented progression times in each cohort showed the linear pattern expected
for Weibull-distributed times.

\runinhead{\textbf{Hazard display.}}
For each cohort, a Kaplan--Meier curve was fitted to the full observed-PFS
records. On a one-week grid, the unsmoothed interval-average hazard was
$\widehat h_j=-\log\{\widehat S(j)/\widehat S(j-1)\}$
for intervals with an estimable positive survival probability. These values
were drawn as step functions. A cohort-specific locally estimated scatterplot
smoothing curve with span 0.7 was fitted to the interval hazards.
The hazard peaks can reflect both the underlying event distribution and
assessment-time heaping; the display was used to motivate flexible-model
sensitivity analysis rather than as a formal rejection of the Weibull assumption.

\subsubsection{Estimands and horizon selection}

The analysis reported the trial-minus-external-control RMST difference through
week 45, the ordinary unweighted Efron Cox HR comparing trial treatment with
external control, and the trial-minus-external-control PFS-probability
difference at week 45. The observed numbers at risk in the external-control and
trial-treatment cohorts were 18 and 37 at week 36, 7 and 13 at week 45, and 0
and 2 at week 60. Week 60 was therefore outside external-control support. Week
45 was retained for alignment with the simulation landmark and Q9W target DAS,
although few participants remained at risk. Week 36, which lies on both source
grids and has more participants at risk, was used as a landmark sensitivity analysis.

\begin{center}
\begin{minipage}{\textwidth}
\centering
\captionsetup{hypcap=false}
\captionof{table}{Week-36 landmark sensitivity analysis in the metastatic prostate cancer case study.}
\label{tab:prostate-landmark36}
\fontsize{8.5}{10}\selectfont
\setlength{\tabcolsep}{4pt}
\renewcommand{\arraystretch}{0.92}
\begin{tabularx}{\linewidth}{@{}Xr@{}}
\toprule
Method & PFS difference, percentage points (95\% CI) \\
\midrule
Unadjusted & 16.27 (3.09, 29.44) \\
Weibull MI & 12.39 (0.03, 24.75) \\
1-PEM MI & 11.00 ($-1.96$, 23.96) \\
Bayesian 5-PEM MI (A1) & 13.04 (1.15, 24.92) \\
Bayesian 5-PEM MI (A2) & 11.87 ($-1.25$, 24.99) \\
\bottomrule
\end{tabularx}
\par\smallskip
{\fontsize{8}{9.5}\selectfont\raggedright
\textit{Note:} CI, confidence interval.\par}
\end{minipage}
\end{center}

The harmonized week-36 differences ranged from 11.00 to 13.04 percentage points.
The Weibull and A1 intervals excluded zero, whereas the 1-PEM and A2 intervals
included zero. This sensitivity analysis shows that pointwise inference remains
sensitive to both the reporting horizon and the imputation specification,
despite the broadly similar point estimates. Similarly, RMST analysis
requires a choice of restriction time ($t_R=45$ weeks in this case study),
and both the estimated RMST difference and its inference may depend on
this choice.

\FloatBarrier
\subsection{Advanced squamous non-small-cell lung cancer case study}
\label{sec:nsclc-case-supp}

\subsubsection{Observed trial records and synthetic routine-practice records}

The dataset comprises 548 observed records from the gemcitabine--cisplatin
comparator arm of the SQUIRE trial (NCT00981058)
\citep{thatcher2015squire}, obtained through Project Data Sphere, and 1,096
constructed routine-practice records, all with a 72-week administrative limit.
Trial baseline covariates, assessment visits, and source PFS were retained
from the de-identified trial records after administrative restriction. The
constructed cohort represents routine-care use of the same regimen; no
independent routine-practice patient data were used.

The constructed cohort incorporated differences in baseline characteristics,
progression and death distributions calibrated to the trial data, LOF, and irregular assessments under a nominal Q12W schedule. Both
cohorts were harmonized to a common Q6W schedule for analysis.

\subsubsection{Baseline weighting, endpoint imputation, and uncertainty propagation}

The propensity model was fitted once by logistic regression to source
membership. It included linear terms for age and body mass index on their
original scales, together with sex, Eastern Cooperative Oncology
Group (ECOG) performance status,
smoking history, elevated white blood cell count, low hemoglobin, elevated
platelet count, race, and geographic region. ECOG status and region were
categorical. Trial records received weight one and constructed records received
$\widehat e_i/(1-\widehat e_i)$, where $\widehat e_i$ is the fitted propensity. No trimming, truncation, stabilization, or
cohort-specific rescaling was applied. Absolute standardized mean differences
used the pooled unweighted SD for both pre- and
post-weighting contrasts. The weighted effective sample size (ESS) was
$(\sum_i\widehat w_i)^2/\sum_i\widehat w_i^2$ within each cohort. The ESS was 548 for the CT cohort, since all CT weights were one and $(\sum_{i\in\mathrm{CT}}\widehat w_i)^2/\sum_{i\in\mathrm{CT}}\widehat w_i^2=548^2/548=548$, and 825.6 for the RW cohort.

The case study uses separate unweighted, covariate-conditional TTP and LOF
models within each cohort. The imputation models include age, body mass index,
sex, ECOG status, smoking history, the three laboratory indicators, race,
and region. Both the propensity-score and imputation models use the same
12 predictor columns: unstandardized age and body mass index, with identical
indicator coding for categorical variables. ECOG status uses category 0 as
the reference, and region uses category 1.

Weibull MI and 1-PEM MI use interval-censored
accelerated-failure-time likelihoods conditional on these predictors.
Weibull parameter draws are joint asymptotic normal draws of the regression
coefficients (including the intercept) and log-scale $\log\sigma$.
For covariate row $z_i$, including an intercept, the subject-specific Weibull
scale is $\exp(z_i^\top\gamma)$ and its shape is $1/\sigma$.
The exponential model fixes the shape at one and jointly draws its regression
coefficients.

Bayesian 5-PEM models use the conditional hazard formulation in
main-manuscript Subsection~\ref{subsec:conditional-mi}, with 12 covariate coefficients assigned
independent $N(0,2.5^2)$ priors on the original covariate scales and shared
across the five hazard pieces.
Baseline hazards and coefficients are drawn jointly from their posterior.
A2 used type-1 empirical quantiles.
Truncation, exact-death retention, common-Q6W endpoint assembly, and
fixed-weight Cox pooling follow Steps 2--5 of
Section~\ref{subsec:experiment2-performance}, using the parameter draws
specified here and the case-study propensity model above. Each Bayesian
component model was fitted using multiple independent MCMC chains. Convergence
was assessed using between-chain agreement, ESSs, and
sampler diagnostics.

Within every completed data set, cohort-indicator-only Cox analyses use
Efron ties and participant-level robust sandwich variances, once without
weights and once with the fixed ATT weights. Log HRs and variances are
combined by Step 5 of Section~\ref{subsec:experiment2-performance}, and
the pooled limits are exponentiated to form HR CIs. This calculation
conditions on the fitted weights and does not refit the propensity model
or resample the trial-calibrated data construction.
The 30 Kaplan--Meier curves for 5-PEM A1 display completed-data
variation and are not simultaneous or pointwise confidence bands.
Proportionality of the cohort effect was assessed separately in the 30
ATT-weighted A1 completed-data Cox fits using the Schoenfeld residual test, as implemented in \texttt{cox.zph}. The diagnostic p-values ranged from 0.6283 to 0.9863 (median 0.8179); none of the 30 were at or below 0.10.

\FloatBarrier

\par\bigskip
\phantomsection

\end{document}